\documentclass[preprint,12pt]{elsarticle}

\usepackage[T1]{fontenc}
\usepackage[utf8]{inputenc}
\usepackage{lmodern}
\usepackage{amsmath,amssymb}
\usepackage{graphicx}
\usepackage{booktabs}
\usepackage{longtable}                       %
\usepackage[hidelinks]{hyperref}

\makeatletter
\def\ps@pprintTitle{\let\@oddhead\@empty\let\@evenhead\@empty\def\@oddfoot{\reset@font\hfil\thepage\hfil}\let\@evenfoot\@oddfoot}
\makeatother
\biboptions{sort&compress}                   %
\newcommand{\E}{\mathbb{E}}
\newcommand{\sg}{\mathrm{sg}}                 %
\newcommand{\dep}{\mathrm{dep}}               %
\newcommand{\Lpk}{L_{0.01}}                   %
\newcommand{\Ltot}{L}                         %
\newcommand{\dB}{\delta_B}                    %
\newcommand{\Ups}{\Upsilon}
\newcommand{\Ccube}{C$^3$}
\newcommand{\Ehat}{\hat{\mathcal{E}}}        %
\newcommand{\Rz}{R_0}                         %
\newtheorem{proposition}{Proposition}           %
\newproof{proof}{Proof}

\makeatletter

\newcommand{\supplabel}[2]{\@namedef{supp@#1}{#2}}
\newcommand{\suppnum}[1]{\@ifundefined{supp@#1}{\textbf{??}}{\@nameuse{supp@#1}}}
\makeatother
\supplabel{app:primitives}{S1}
\supplabel{app:sim}{S2}
\supplabel{app:impl}{S3}
\supplabel{app:reference}{S4}
\supplabel{app:rules}{S5}
\supplabel{app:total}{S6}
\supplabel{app:scan}{S7}
\supplabel{app:dynamic}{S8}
\supplabel{app:push}{S9}
\supplabel{app:beyond}{S10}
\supplabel{app:ascent}{S11}
\supplabel{app:sir}{S12}
\supplabel{app:symbols}{S13}
\supplabel{tab:sim}{S1}
\supplabel{tab:step02}{S2}
\supplabel{tab:smoothed}{S3}
\supplabel{tab:total}{S4}
\supplabel{tab:total-eq}{S5}
\supplabel{tab:scan-full}{S6}
\supplabel{tab:fields}{S7}
\supplabel{tab:sir-overflow}{S8}
\supplabel{tab:sir-phi}{S9}
\supplabel{tab:sir-cost}{S10}
\supplabel{tab:sir-scan}{S11}
\supplabel{tab:symbols-collider}{S12}
\supplabel{tab:symbols-estimator}{S13}
\supplabel{tab:symbols-epidemic}{S14}
\supplabel{fig:designs}{S1}
\supplabel{fig:sir-descent}{S2}
\supplabel{fig:sir-near}{S3}
\supplabel{fig:sir-size}{S4}
\newcommand{\supp}[1]{Section~\suppnum{#1}}
\newcommand{\supptab}[1]{Table~\suppnum{#1}}
\newcommand{\fitwidth}[1]{\resizebox{\ifdim\width>\textwidth\textwidth\else\width\fi}{!}{#1}}
\begin{document}

\begin{frontmatter}

\title{Reverse-mode gradients of particle simulations with discrete random events and a shared field:
beam--beam collisions and an agent-based epidemic}

\author{Yi\u{g}itali Karaca}
\address{TOBB University of Economics and Technology, Ankara, T\"urkiye}

\begin{abstract}
Particle simulations combine continuous dynamics, discrete random events and a field made by the
particles. Automatic differentiation holds each event at its sampled outcome; replacing events by
expectations changes the model. In the proposed first-order reverse-mode estimator each particle carries
a phantom with one event inverted, and a coupling term, a zero-valued density added before the field
computation, carries the events' effect on other particles; the estimator's cost does not grow with the number of parameters. In a
beam--beam simulation at seven published linear-collider designs its gradient of the conditioned peak
luminosity agrees with central differences to 0.31\% of the norm, where automatic differentiation and
the expected-value program are up to 35\% and 58\% off and the smoothed derivative of stochastic automatic
differentiation and straight-through, applied to each emission of the unmodified program, are biased. In an agent-based epidemic, where the coupling term is
86--93\% of the gradient, it agrees with central differences on the attack rate at $10^4$ and $10^5$ agents except near the threshold at $10^4$ (2.06\% off). On the peak luminosity its error at equal time is
55\% (95\% interval 40--74\%) of that of central differences with
22 parameters and 38\% (27--53\%) with 64, and on the epidemic's attack rate
10\% with 64, reaching equal accuracy in a fraction of the time. On the epidemic the smoothed derivative, not found biased there, is cheaper still.
\end{abstract}


\end{frontmatter}

\section{Introduction}\label{sec:intro}

Gradients make design by simulation tractable when there are many parameters, and differentiable
simulators now provide them for continuous dynamics, in accelerator physics among other
fields~\citep{kaiser2024cheetah,qiang2022differentiable,wan2024jutrack,huhn2025differentiable}. Many
particle simulations are not continuous. A beam particle emits a photon, an agent is infected, a
molecule reacts. In a simulation such an event is a comparison,
\begin{equation}\label{eq:bernoulli}
  b = \mathbf{1}\big[U < p(\theta)\big],
\end{equation}
of a uniform random number $U$ with a probability that depends on the design $\theta$. At fixed $U$ the
outcome $b$ does not move with $\theta$ until it flips, so its derivative is zero almost everywhere and
says nothing about how $p$ depends on $\theta$~\citep{arya2022automatic}.

Two ways around the event are in common use. The first differentiates the sampled run as it is, with
every event held at its sampled outcome; this is what automatic differentiation of the simulation
returns, and it drops the dependence of the event probabilities on the design. The second replaces each
event by its expectation and differentiates the resulting deterministic program, which is a different
model: where an observable depends on whether an event happened, and not on how much of it happens on
average, the two models differ by a finite amount. Estimators that do differentiate random events exist.
Those that are unbiased for a whole simulation, the score function~\citep{williams1992simple} and
stochastic automatic differentiation with a single alternative path~\citep{arya2022automatic}, re-weight
or re-simulate the entire population for one event, and the event part of their variance does not fall
as particles are added, as shown for the likelihood ratio \citep{wang2016efficiency}; neither is run here. Central finite differences on common random numbers
do average over the particles, but they cost two runs per parameter.

This paper is about simulations in which the particles interact only through a field that the
population makes together: a charge density and its electromagnetic field, the prevalence of an
infection. For this class we give a per-particle alternative. Each particle's own events are handled
against the realized field, by a \emph{phantom} copy of the particle in which one event is inverted,
and a \emph{coupling term} carries the combined effect of all events on the field and through it on
everyone. A contact network, on which each agent meets its own contacts, is not a field of that kind, and the estimator does not apply to it as it stands. The estimator is a surrogate program whose backward pass returns the whole gradient, at a
cost that does not grow with the number of parameters. It replaces the response of the other particles
to one inverted event by their linear response, an approximation whose error we
measure in two full simulators,
with what such simulators bring: event laws that depend on the local field, observables with thresholds
and kinks, populations in which one event can start a cascade, and an independent reference to be
measured against.

The two simulators come from different fields. The main use
case is a strong--strong beam--beam simulation of electron--positron linear colliders with quantum
synchrotron radiation (beamstrahlung), where the quantity that designs are judged by, the luminosity
close to the nominal collision energy, is decided by whether a particle has radiated before it
collides~\citep{yokoya1992beambeam,schulte2017beambeam}. The second is an agent-based epidemic, in which
every change of state is a random event and the field, the prevalence, enters the probability of the
next infection. The contributions are these.
\begin{enumerate}
\item \emph{An estimator, MF-PH-rev} (Sections~\ref{sec:setting}--\ref{sec:surrogate}): a first-order model of the
      effect of one inverted event, and a surrogate program that evaluates it for all events and all
      parameters in one backward pass, the coupling term entering as a zero-valued density added before
      the field computation; and a score-function form of the same model, MF-SF-rev, without phantoms.
\item \emph{Two primitives and the rules that real simulators require} (Sections~\ref{sec:primitives}
      and~\ref{sec:rules}): an emission object and a field wrapper that both simulators share, and rules
      for a threshold, a kink, a cascade, an absorbing state and the resolution of the dynamics.
\item \emph{Validation in two full simulators that test complementary parts of the estimator}
      (Sections~\ref{sec:collider} and~\ref{sec:epidemic}): on the collider the events' direct effect on
      a threshold observable, on the epidemic the feedback through the field, each against central
      differences on common random numbers and against the simpler programs, with up to 64 parameters.
\item \emph{Measured limits} (Section~\ref{sec:discussion}): which gradient to use for which
      observable, number of parameters and size of population, and where the estimator falls short.
\end{enumerate}
\section{Related work}\label{sec:related}

\paragraph{Gradients through discrete randomness} \citet{mohamed2020monte} review the three families
of Monte Carlo gradient estimators, score-function (likelihood-ratio)~\citep{williams1992simple},
pathwise and measure-valued; \citet{schulman2015gradient} turn a stochastic computation graph into a
surrogate loss whose derivative is the estimate, which \citet{foerster2018dice} extend to derivatives of any
order and \citet{vankrieken2021storchastic} to estimators other than the score function.
Relaxations~\citep{jang2017categorical,maddison2017concrete} and straight-through
estimators~\citep{bengio2013estimating} trade bias for simplicity. Perturbation
analysis~\citep{glasserman1991gradient} takes derivatives of discrete-event systems on one sample path;
smoothed perturbation analysis~\citep{gong1987smoothed,fu1997conditional} adds conditional expectations
and perturbed copies of the path. We use the name phantom for such a copy, following the phantom method
of rare perturbation analysis~\citep{bremaud1992pathwise}. Measure-valued
differentiation~\citep{pflug1996optimization,heidergott2008measure} writes the derivative of a
Bernoulli event as the difference of its two outcomes times the derivative of its probability, and
simulates both. Stochastic automatic differentiation~\citep{arya2022automatic} automates the phantom
form for programs with discrete randomness; its pruning keeps one alternative path for the whole
program, and its \emph{smoothed} derivative, which propagates a conditional expectation of the
perturbation in place of an alternative path, is one of the baselines of Sections~\ref{sec:collider} and~\ref{sec:epidemic}.
ADEV~\citep{lew2023adev} automates forward-mode estimators soundly, and \citet{arya2026gradinf} cast
gradient estimation as probabilistic inference. The per-event devices used in this paper are these
classical ones. What is specific to it is their use particle by particle against a frozen field,
together with a term for the field's response, in reverse mode.

\paragraph{Sensitivities of stochastic particle and reaction systems} For stochastic chemical kinetics
there are differentiable variants of the Gillespie
algorithm~\citep{rijal2025differentiable,burger2026gradient,mottes2026gradient}, and
pathwise~\citep{sheppard2012pathwise}, coupled finite-difference~\citep{anderson2012efficient} and
auxiliary-path~\citep{gupta2013unbiased} estimators; apart from an exclusion process on a
lattice in~\citep{mottes2026gradient}, all are for well-mixed systems. Applied to a whole
population, unbiased likelihood-ratio estimators do not average over the
particles~\citep{wang2016efficiency}. For Smoluchowski coagulation, \citet{bailleul2010stochastic} add
signed sensitivity particles to the particle system, and the difference of the two signs converges to
the tangent of the mean-field limit; coupled central differences for the same problem have a variance
that falls with the number of particles~\citep{man2010coupling}. Like the estimator used here, the
former has a frozen-field part and an interaction part, but it differentiates the deterministic limit
of a pure-jump system with pair events. The adjoint direct-simulation Monte Carlo methods for the
Boltzmann equation~\citep{caflisch2021adjoint,yang2022adjoint,caflisch2024adjoint,caflisch2026adjoint}
differentiate the particles along the collision history that was realized, with score-function terms
where collisions are sampled by rejection~\citep{yang2022adjoint,caflisch2024adjoint} or wall crossings are
randomized~\citep{caflisch2026adjoint}, and with an adjoint of the ensemble at inflow
boundaries~\citep{caflisch2026adjoint}; their interaction is a binary collision with a sampled
partner, not a field. The adjoint of \citet{antonsen2019adjoint} for beam optics with self-fields is
deterministic.

\paragraph{Mean-field derivatives} \citet{meunier2026modelfree} decompose the policy gradient of
mean-field control in discrete time into a term with the flow of measures frozen, a measure-derivative
term and a mean-field-derivative term, and estimate the latter two model-free by perturbing the flow;
\citet{jamal2026randomized} extend this to continuous state spaces, and \citet{soner2025learning} learn
mean-field controls from particle simulations. The three parts into which Section~\ref{sec:split}
divides the effect of an event are the event parts of those three terms, evaluated with the model on
one particle run. On the theory side, there are propagation-of-chaos results for
diffusions~\citep{sznitman1991topics}, for smooth coefficients also in quantitative weak
form~\citep{chassagneux2022weak}; for particle
approximations of filter derivatives a bias of order $1/N$ is known under mixing
conditions~\citep{tadic2021bias}; and for synchronous discrete-time population models with finitely
many states expected observables are within order $1/N$ of the mean-field
recursion~\citep{gast2018refined}. None of these results covers a continuous state that moves in
the field while the rates of its events depend on the field, so none gives a bound for our estimator.

\paragraph{Differentiable simulators in the two domains} Differentiable codes for single-particle and
space-charge beam dynamics give gradients of continuous
dynamics~\citep{kaiser2024cheetah,qiang2022differentiable,wan2024jutrack,huhn2025differentiable}, and
the memory of their reverse mode has been studied~\citep{dhamrait2026memory}. For beam--beam
collisions, GuineaGrad reimplements GUINEA-PIG for automatic differentiation of luminosity and
beamstrahlung observables; to our reading it differentiates a deterministic, expected-value form of the
collision~\citep{ntounis2026guineagrad}. Beam--beam codes with a full treatment of the emission, such as
GUINEA-PIG, CAIN and a recent particle-in-cell
implementation~\citep{schulte1996guineapig,chen1995cain,formenti2026modern}, and particle-in-cell models
of the beam--beam interaction in ring colliders~\citep{qiang2004beambeam3d}, are not differentiable.
Pathwise derivatives of electromagnetic shower simulations for detectors were found to have a very
high variance when multiple scattering is simulated~\citep{aehle2024optimization} and to explode at material
boundaries, where stopping the gradient leaves a bias~\citep{krupa2026exploring}. Existing
differentiable agent-based epidemic models rely on relaxations or on straight-through
estimators~\citep{chopra2023differentiable,gao2026depiabs}; \citet{querabofarull2025automatic} tested
straight-through, Gumbel-softmax and stochastic automatic differentiation, with and without smoothing, on
an agent-based epidemic: where every agent can meet every other all four followed finite differences, and
on a sparse contact graph only the unsmoothed derivative did, the smoothed one departing after about ten
steps;
\citet{wu2026sensitivity} give unbiased estimators for a stochastic epidemic model at the level of
compartment counts. Our measurements say when the simpler programs are adequate in the two simulators
studied here and when they are not.
\section{Setting and the exact derivative}\label{sec:setting}

\paragraph{The class of simulations} A simulation advances $N$ particles with states $s_i^t$ through
steps $t = 0, \dots, T-1$. The particles do not interact directly. In each step every particle makes a
\emph{deposit} $\dep(s_i^t)$, and the population's density is the sum of the deposits,
\begin{equation}\label{eq:density}
  \rho^t = \sum_i w_i\,\dep(s_i^t),
\end{equation}
with weights $w_i$; a field $\Phi^t = \mathcal{G}[\rho^t]$ is computed from it, and each particle reads
the field at its own state. In a beam--beam code $\rho$ is a charge density on a mesh and $\mathcal{G}$
a Poisson solve; in the epidemic of Section~\ref{sec:epidemic} $\rho$ is a weighted sum over the agents
and $\mathcal{G}$ the identity. With several populations each has its own density. A particle then has
at most one random event in the step: with a probability that depends on its state, on the field it
reads and on the design $\theta \in \mathbb{R}^d$,
\begin{equation}\label{eq:step}
\begin{gathered}
  p_i^t = p\big(s_i^t, \Phi^t, \theta\big), \qquad b_i^t = \mathbf{1}\big[U_i^t < p_i^t\big], \\
  s_i^{t+1} = \begin{cases} \mathrm{jump}\big(s_i^t, \Phi^t, \theta, V_i^t\big) & b_i^t = 1, \\[2pt]
  \mathrm{move}\big(s_i^t, \Phi^t, \theta\big) & b_i^t = 0, \end{cases}
\end{gathered}
\end{equation}
where $U_i^t$ and $V_i^t$ are random numbers attached to the particle and the step, and $\mathrm{move}$
and $\mathrm{jump}$ are differentiable. The observable is built from per-particle \emph{readings},
\begin{equation}\label{eq:observable}
  F = \sum_t \sum_i r\big(s_i^t, \rho^t\big) \qquad \text{or a function of such sums over a population,}
\end{equation}
where a reading may depend on the population's density, as the luminosity of a collision does. The
estimator of Section~\ref{sec:method} is written for the sum; the one other form that the experiments
use, a kink in a population's count, has a rule of its own (Section~\ref{sec:rules}). We want
$\nabla_\theta\,\E[F]$, the expectation being over the initial particles and all the random numbers.
The design may also enter the initial states, the weights and the field map, as it does on the collider;
these dependences are smooth, and they enter both derivatives of~\eqref{eq:exact} that are taken along the
run with the events held, that of the observable and that of each event's probability.

Three assumptions are used below: the density is linear in the weights of the deposits, so that a signed
combination of deposits is again a density; the field map and the event probabilities are differentiable
in the density, the state and the design; and a copy of a particle can be advanced through a step in a
given field with given random numbers. All three hold for particle-in-cell codes and for agent-based
models whose agents meet through population averages.

\paragraph{The exact derivative} Fix the random numbers and move $\theta$ along one direction. The run
changes smoothly, except that now and then an event flips. The derivative of the expectation is the
smooth part plus what the flips
contribute~\citep{fu1997conditional,arya2022automatic}:
\begin{equation}\label{eq:exact}
  \partial_\theta\,\E[F] \;=\; \E\Big[\,\partial_\theta F\big|_{b}
  \;+\; \sum_{i,t} \partial_\theta p_i^t\,\big(F^{(i,t) \to 1} - F^{(i,t) \to 0}\big)\Big].
\end{equation}
The first term is the derivative with every event held at its sampled outcome. In the second, the sum
runs over every particle and step; $\partial_\theta p_i^t$ is the derivative of that event's probability
along the run with the events held, and the bracket is the difference between the observable with that one event forced to
occur and forced not to occur, \emph{with the whole simulation re-run after it}: the particle whose
event is inverted deposits differently, which changes the field, hence every other particle. Sampling
one term of the sum and re-running the simulation for it is unbiased but very noisy, because one
particle among $N$ carries the estimate.

\paragraph{What the baselines compute} Five programs appear in the experiments beside the estimator of
Section~\ref{sec:method}. We run the first four in both simulators, except the fixed-event derivative on
the epidemic, where it is identically zero; central differences are the reference on both.
Three of them carry the labels E1 to E3 in the tables.
\begin{itemize}
\item The \emph{fixed-event derivative} (E2) is the first
      term of~\eqref{eq:exact}: what automatic differentiation of the simulation returns.
\item The \emph{expected-value program} (E1) replaces each event by its expectation, so that a particle
      carries the mean effect of the event, or the probabilities of its discrete states, and
      differentiates the deterministic result. It is the derivative of a different model, and on the
      collider's peak luminosity it also lacks the pairs that cross the energy threshold
      (Section~\ref{sec:collider-method}).
\item The \emph{smoothed derivative} of stochastic automatic differentiation~\citep{arya2022automatic}
      keeps the sampled events and replaces the derivative of each by a conditional expectation, given
      the sample, of the change that a change of $p$ causes in it. For a Bernoulli event the right and
      the left smoothed derivatives are $(1-b)/(1-p)$ and $b/p$, and any affine combination of the two
      is again a smoothed derivative~\citep{arya2022automatic}. The baseline that we call the smoothed
      derivative is their mean,
      $\partial b := \tfrac12\big[(1-b)/(1-p) + b/p\big]\,\partial p$. It takes one backward pass
      through the unmodified simulation. In expectation it gives the mean of the derivatives of the rest of
      the program at the event's two outcomes, which is exact where the rest of the program, as a function of
      $b$ between 0 and 1, is linear or quadratic, and in general biased otherwise. The implementation used here is our own: a rule on
      the derivative of each sampled event, set where the simulator draws its events, in both simulators.
\item \emph{Straight-through} (E3) keeps the sampled events and gives each the derivative of its
      probability, $\partial b := \partial p$~\citep{arya2022automatic,jang2017categorical,bengio2013estimating}. It is the combination of
      the two one-sided smoothed derivatives that is constant~\citep{arya2022automatic}: in expectation it
      weights the derivatives at the two outcomes by their probabilities, which is exact where the rest of the
      program is linear in $b$.
\item \emph{Central differences on common random numbers} are the reference: two runs per parameter at
      $\theta \pm h e_j$ with every random number shared. Their expectation is the derivative we want,
      up to a truncation error in $h$. Because the random numbers are attached to the particle and the
      step, an event flips between the two runs only when its probability crosses its random number,
      which keeps the noise of the difference low. They cost $2d$ runs for $d$ parameters.
\end{itemize}

\paragraph{Notation} Sections~\ref{sec:collider} and~\ref{sec:epidemic} use the symbols of their
fields, defined where they appear: $\gamma$ and $\beta$ are the Lorentz factor and the focusing
($\beta^*$) in the first and the recovery and transmission rates in the second. On the collider $N$ is
the number of particles in a bunch, a design parameter, which the simulation represents by a fixed
number of weighted macro-particles; on the epidemic a population is one set of $N$ agents, and a run
holds many independent populations. A state $s_i^t$ always carries a particle and a step, which tells
it from a standard error $s_j$. \ref{sec:symbols} lists the symbols of Sections~\ref{sec:setting} and~\ref{sec:method}, and \supp{app:symbols} of the supplement those of Sections~\ref{sec:collider} and~\ref{sec:epidemic}.
\section{The estimator}\label{sec:method}

\subsection{The mean-field split}\label{sec:split}

To first order in one particle's weight, the estimator splits the bracket of~\eqref{eq:exact} into three
parts, by what the inverted event affects:
\begin{itemize}
\item the particle itself, in fields held as realized: its own later path and events change, and with
      them its own readings (the \emph{own-event term});
\item what other particles \emph{read}: where a reading depends on the population's density, the
      particle's changed deposit alters it (the \emph{readout part} of the coupling term);
\item how other particles \emph{move}: the changed deposit alters the field, and through it the other
      particles' motion and event probabilities (the \emph{dynamic part} of the coupling term).
\end{itemize}
In symbols, let $e = (i, t)$ be an event and $\Delta_e F = F^{e \to 1} - F^{e \to 0}$ its bracket.
Follow particle $i$ alone through the rest of the run with the event forced each way, in the fields of
the realized run and on its own random numbers; let $\Delta_e R$ be the difference of its readings
between the two paths, taken against the realized densities, and $d_e^\tau$ the difference of its
weighted deposits at a later step $\tau$. The estimator rests on the model
\begin{equation}\label{eq:model}
  \Delta_e F \;\approx\; \Delta_e R
  \;+\; \sum_{\tau > t} \Big\langle \frac{\partial F}{\partial \rho^\tau}\Big|_{b},\, d_e^\tau \Big\rangle
  \;+\; \sum_{e'} \sum_{\tau > t} \Big\langle \frac{\partial p_{e'}}{\partial \rho^\tau}\Big|_{b},\,
  d_e^\tau \Big\rangle\,\Delta_{e'} F ,
\end{equation}
in which a derivative with the index $b$ is taken along the realized run with every event held, the
angle brackets apply it to a change of the density of step $\tau$, and $e'$ runs over the events
of all particles at the steps $t' \ge \tau$, the only ones whose probabilities the density of step $\tau$ can change. The first term is the own-event term. The second is the response of the observable to
the changed density with the events held: it holds the readings' direct dependence on the density (the
readout part) and the changed motion of the other particles in the changed field. The third is the
change of the other particles' event probabilities, each weighted by the bracket of its own event; with
the changed motion it makes the dynamic part. The model is a recursion, because the brackets of later
events stand on its right, and it closes at the last step.

In the mean-field policy-gradient decomposition of \citet{meunier2026modelfree} the three parts are the
event parts of the particle's own derivative with the population's law frozen, of the measure
derivative, and of the mean-field derivative. The first is computed per particle, so its noise averages
over the population. The other two are linear in the density and can be carried by the simulation's own
deposition and field computation.

The model replaces the response of all other particles to one inverted event by their linear response
about the realized run. The estimator is therefore not unbiased at finite $N$. What it neglects is
formally one order higher in one particle's weight than what it keeps: the curvature of the others'
response between the two outcomes of the event, the joint effect of several events that one inversion
flips, and the difference between the inverted particle's own reaction to the changed field and that
of its realized path, which the sums of~\eqref{eq:model} take in its place. Sections~\ref{sec:collider} and~\ref{sec:epidemic} measure this remainder.

\subsection{The surrogate program}\label{sec:surrogate}

We write the estimator as a program $\mathcal{S}(\theta)$, in the manner of the surrogate losses of
stochastic computation graphs~\citep{schulman2015gradient}: its value is the simulated observable, as in
\citet{foerster2018dice}, and its gradient, taken by reverse-mode automatic differentiation, is the estimate. Two devices build it:
the stop-gradient $\sg[\cdot]$, which returns its argument and has no derivative, and factors
$(p - \sg\,p)$, which are zero in value and carry the derivative of $p$. Every random choice in the
program is made by rules that do not depend on the direction of differentiation, which is what lets a
single backward pass serve all parameters.

\paragraph{Phantoms} Each particle carries one \emph{phantom}: a copy in which one event has the
opposite outcome. Every step at which the particle can have an event is a \emph{candidate}. In the basic
form a phantom that inverts a sampled non-event has the weight $c = +1$ and one that inverts a sampled event $c = -1$. Whichever outcome was sampled, $c$ times the difference between phantom and particle is then the difference between the event forced to occur and forced not to occur: the measure-valued derivative of a Bernoulli variable,
$\delta_1 - \delta_0$, with the sampled run as one of its two
outcomes~\citep{pflug1996optimization,heidergott2008measure}. Which candidate a particle keeps is
decided by uniform reservoir sampling with a stream of uniform numbers of its own: the particle's $Q$-th
candidate replaces the kept one with probability $1/Q$, and the kept candidate carries the count $Q$ as
its importance factor. A step to which the rule in use gives the weight zero
(Section~\ref{sec:rules}) is not a candidate and is not counted. A new phantom starts from the
particle's state with that event inverted and is then advanced like a particle, on the same later
random numbers, in the realized field of each step, without derivatives. It needs an evaluation of the
step's field at its own state and nothing else. With $k > 1$ phantoms per particle the steps of the run
are divided into $k$ consecutive blocks, and each block has its own reservoir and phantom.

\paragraph{The augmented density} The coupling term enters as a density $\Ehat$ (a calligraphic
letter, to keep it apart from an energy):
\begin{equation}\label{eq:aug}
  \hat\rho^t = \rho^t + \Ehat^t, \qquad
  \Ehat^t = \sum_{i} \sg\!\Big[c_i^t\,Q_i^t\,w_i\,\big(\dep(\tilde s_i^t) - \dep(s_i^t)\big)\Big]
  \big(p(\tilde e_i^t) - \sg\,p(\tilde e_i^t)\big),
\end{equation}
where $\tilde s_i^t$ is the phantom of particle $i$ and $s_i^t$ the particle; $c_i^t$ is the weight of
the candidate $\tilde e_i^t$ that particle $i$ holds at step $t$, $Q_i^t$ the number of its candidates before that step,
and $p(\tilde e_i^t)$ the probability of that candidate's event, carried through the run as a differentiable scalar.
$\Ehat$ is zero in value: the simulation is unchanged. Its gradient is the signed difference between
the population with and without each kept event, weighted by how the event probabilities move. The
field of every step is computed from $\hat\rho$, and readings that depend on the density are taken on
it. Nothing else in the simulation changes: the coupling term is one extra signed deposition per
population and step, placed before the field computation.

\paragraph{The program} Let $\Delta R_i$ be the phantom's readings minus the particle's, accumulated
from the inverted event to the end of the run against the realized density. Then
\begin{equation}\label{eq:surrogate}
  \mathcal{S}(\theta) \;=\; F\big(\hat\rho\big)
  \;+\; \sum_{i} \sg\!\big[c_i\,Q_i\,\Delta R_i\big]\,\big(p_i - \sg\,p_i\big),
\end{equation}
where $F(\hat\rho)$ is the observable~\eqref{eq:observable} of the simulation in which every field and
every reading is computed from the augmented densities, and $c_i$, $Q_i$ and $p_i$ are those of the
candidate that the particle holds at the end of the run. Its value is the simulated $F$. In its
gradient, the derivative of $F$ along the run with the events held is the first term
of~\eqref{eq:exact}, and the sum gives the own-event term $\Delta_e R$ of~\eqref{eq:model}. The
gradient of $\Ehat$ is a change of the density of the form $d_e^\tau\,\nabla p_e$, so that $\Ehat$
gives the second term of~\eqref{eq:model}: through the readings taken on $\hat\rho$ (the readout part)
and through the field and the motion of the other particles (the dynamic part). The third term is
carried by the probabilities themselves. In~\eqref{eq:exact} $\partial_\theta p$ is taken with the
events held; in the program $p_i$ is differentiated through the whole run, the augmented densities
included, so that $\nabla p_i$ also holds the effect of earlier kept events on the field at
particle $i$. The backward pass thereby multiplies the change of an event's probability by
that event's own phantom, which is the recursion of~\eqref{eq:model}, for chains of events of any
length. We call the estimator MF-PH-rev (mean field, phantoms, reverse mode).

\paragraph{Why one kept candidate is enough}
\begin{proposition}\label{prop:reservoirs}
Let the reservoirs of different particles draw from independent streams, independent also of the
simulation's random numbers, let no choice of the program use the readings or the direction of
differentiation, and let $\Ehat^t$ be formed before the candidates of step~$t$ enter the reservoirs.
Then, with the basic weights and given the realized run, the expectation of $\nabla\mathcal{S}$ over the
reservoirs is $\nabla_\theta F|_b + \sum_e \nabla_\theta p_e|_b\,\Delta_e F$, where $\Delta_e F$ stands
for the solution of the recursion~\eqref{eq:model}, the model's value of the bracket.
\end{proposition}
\begin{proof}
For a quantity $X$ without a derivative, $\nabla\big(\sg[X]\,(p - \sg\,p)\big) = X\,\nabla p$. Because
$\Ehat$ is zero in value, the run, every density, field, path and reading of it, and every derivative
along it are those of the realized run whatever the reservoirs hold. The reservoirs enter
$\nabla\mathcal{S}$ only through the coefficients of the held candidates in~\eqref{eq:aug}
and~\eqref{eq:surrogate}, each a sum over the particle's candidates of the indicator that the candidate
is held, times the particle's count $Q$, times quantities of the candidate and its phantom that the
reservoir does not change. By the chain rule $\nabla\mathcal{S}$ is therefore $\nabla_\theta F|_b$ plus
a sum over chains $\theta \to p(e_1) \to \Ehat^{\tau_1} \to p(e_2) \to \Ehat^{\tau_2} \to \cdots \to F$
of such indicators and of derivatives along the realized run, with
$t_1 < \tau_1 \le t_2 < \tau_2 \le \cdots$: an event $e_m = (i_m, t_m)$ enters $\Ehat$ only from the
step after its own, and the $\Ehat$ of step~$\tau$ changes the probabilities of the events of
step~$\tau$ and later. Whether $e_m$ is held at $\tau_m$ depends only on the uniform numbers of particle
$i_m$'s reservoir at the steps $t_m$ to $\tau_m - 1$, and the probability $1/Q$ with which a candidate
replaces the held one depends only on the count $Q$, which the realized run fixes. These windows are
disjoint along a chain, also where one particle recurs, and different particles draw from independent
streams; the indicators of a chain are therefore independent, the expectation of their product is the
product of their expectations, and each factor has the expectation
$\E\big[Q\,\mathbf{1}\{e_m \text{ held at } \tau_m\}\big] = Q \cdot 1/Q = 1$. The expectation of
$\nabla\mathcal{S}$ is then the sum over all chains of all events, which is the expansion
of~\eqref{eq:model}.\qed
\end{proof}
With the other weights of Section~\ref{sec:rules} the same holds after an average over the event's own
outcome as well, the linear terms of~\eqref{eq:model} being taken about the realized run, which is then
one end of the event's difference. One phantom per particle thus stands for all of the particle's
possible inversions: the reservoirs add variance, which the average over the particles reduces, and no
bias beyond that of the model. With $k$ phantoms per particle the
proposition holds for each block's reservoir.

\paragraph{Two ablations} The experiments measure the parts of the coupling term with two ablations of
the program. The \emph{no-coupling} ablation leaves out $\Ehat$ everywhere and keeps the fixed-event
derivative and the own-event term. The \emph{readout-only} ablation keeps $\Ehat$ in the densities on
which the readings are taken and withholds it from the field computation: it lacks the dynamic part
alone. On the same seeds, the estimator less an ablation is the part that the ablation lacks.

\paragraph{The score form} A second estimator, MF-SF-rev (mean field, score function, reverse mode),
needs no phantoms. With $\ell_i^t = \log P(b_i^t \mid p_i^t)$ the log-probability of the sampled outcome
and $L_i^t = \sum_{\tau < t} \ell_i^\tau$, it replaces the sum in~\eqref{eq:surrogate} and the density
$\Ehat^t$ by
\begin{equation}\label{eq:score}
\begin{gathered}
  \sum_{t}\sum_{i} \ell_i^t\;\sg\!\big[G_i^t - \bar G_{-i}^t\big]
  \qquad\text{and} \\
  \Ehat^t_{\mathrm{SF}} = \sum_{i} w_i\,\sg\!\big[\dep(s_i^t) - \overline{\dep}_{-i}^{\,t}\big]\,
  \big(L_i^t - \sg\,L_i^t\big),
\end{gathered}
\end{equation}
where $G_i^t$ is the sum of particle $i$'s readings after step $t$ and a bar with the index $-i$ is the
mean over the other particles, a baseline that lowers the variance (in the epidemic: over the other
agents of the same population, and for $\bar G$ only over those that, before the step, were susceptible if the agent was and not susceptible if it was not). In the epidemic the field
that an agent reads leaves out the agent's own summand of $\Ehat_{\mathrm{SF}}$: the score form drops
a particle's reaction to its own changed deposit, which the phantom form takes along the realized path. The score form is the likelihood-ratio form of the same model. In fields held as realized, the derivative of the expectation
of a function $f$ of a particle's path with respect to its own event probabilities is
$\E[f\,\nabla L]$; the first expression of~\eqref{eq:score} therefore estimates what the phantoms' sum
in~\eqref{eq:surrogate} does, and the gradient of $\Ehat_{\mathrm{SF}}$ the same change of the expected
density as that of $\Ehat$, without following an inverted event. The baselines subtract quantities
that, in such fields, do not depend on the particle's own events, and change the variance alone. The
rules of Section~\ref{sec:rules} for a threshold, for a kink and for events that cannot occur apply to
MF-SF-rev as they do to MF-PH-rev; it has no inverted event, but its baseline does the work of the side: averaged over an infection's outcome, its summand at step $t+1$, for an event at step $t$, takes the share $\dep(s_i^{t+1}) - \overline{\dep}_{-i}^{\,t+1}$ of the event's derivative from the run in which the event happened and the share $\overline{\dep}_{-i}^{\,t+1}$ from the run in which it did not, so that with the small baselines of the epidemic it takes the others' response mostly from the run with the event (Section~\ref{sec:sir-side}). We run it beside
MF-PH-rev in the accuracy and cost experiments of both simulators, as a second program with the same
model and without phantoms.

\subsection{Two primitives}\label{sec:primitives}

\begin{figure}[t]
\centering
\includegraphics[width=\textwidth]{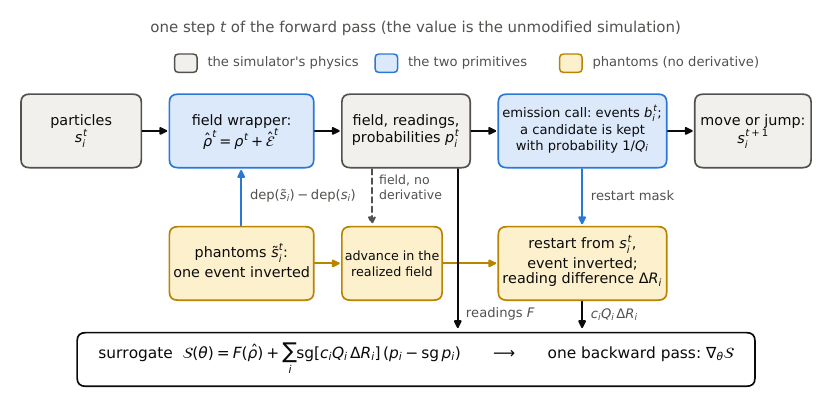}
\caption{One step of the surrogate program. The simulator's own operations are unchanged in value. The
field wrapper adds the zero-valued density $\Ehat$, whose gradient is the phantoms' signed deposit
difference, ahead of the field computation; the emission call decides the events, keeps one inverted
event per particle by reservoir sampling ($Q_i$ candidates so far) and says which phantoms restart. The
phantoms are advanced in the realized field without derivatives (dashed arrow). One backward pass through the
surrogate $\mathcal{S}$ returns the gradient with respect to all parameters; the two-sided rule of
Section~\ref{sec:rules} runs the program twice.}
\label{fig:method}
\end{figure}

The bookkeeping of~\eqref{eq:aug} and~\eqref{eq:surrogate} is the same in every simulator, and our
implementation puts it into two primitives that both simulators of this paper share
(Figure~\ref{fig:method}). The \emph{emission object} is called wherever the simulator draws its events,
with the event probabilities as differentiable quantities, the step's uniform numbers and, optionally, a
mask of the particles that can have an event. It returns the events and the phantoms that restart, keeps
for every particle the number of candidates, the weight and probability of the kept one and its phantom's
reading difference, and at the end returns the sum in~\eqref{eq:surrogate}; set for MF-SF-rev it
accumulates the log-probabilities instead. The \emph{field wrapper} is called before each field
computation with the simulator's own deposition routine and returns $\Ehat^t$ of~\eqref{eq:aug}. The
epidemic's MF-SF-rev does not use it: there the simulator forms the corresponding term
of~\eqref{eq:score} itself. What
the simulator has to contain beyond the plain simulation is the phantoms' states, their advance in the
realized field and their readings; the conditioned tally of the collider and the weight for a kinked
count belong to the observable (Section~\ref{sec:rules}). \supp{app:primitives} gives the step in full
and how each simulator is joined to the primitives.

\paragraph{Cost and memory} A gradient is the simulation with one phantom per particle, advanced without
derivatives, and one more deposition per step, followed by the backward pass of the simulation: in time a
fixed multiple of a plain run (the simulation alone, without any derivative) whatever the number of
parameters $d$, where central differences take $2d$ plain runs. In memory, reverse mode through a
particle code stores what the backward pass needs of every step~\citep{dhamrait2026memory}; the
beam--beam code runs the crossing in segments under checkpointing~\citep{griewank2000revolve}, so that
the memory is that of one segment and of the states at the segment boundaries.

\subsection{Rules that real simulators require}\label{sec:rules}

Five rules complete the estimator in a real simulator. The first two follow from the form of the
observable. The effect of the third and of the rule for absorbed populations is measured on
the epidemic (Sections~\ref{sec:sir-side} and~\ref{sec:sir-near}), and that of the last on the collider
(Section~\ref{sec:limits}).

\paragraph{A threshold in the observable} An observable that counts the particles above a threshold of
their state is, at fixed random numbers, piecewise constant in that state, and the part of its gradient
that comes from particles crossing the threshold is lost. Where the crossing is decided by a jump whose
size is random, the indicator can be replaced by its conditional expectation given everything but the
size of the particle's last jump, which is the smoothing of conditional Monte Carlo and of smoothed
perturbation analysis~\citep{fu1997conditional,gong1987smoothed}. The peak luminosity of the collider is
treated in this way (Section~\ref{sec:collider-method}); we call the result its \emph{conditioned
tally}, and the count with the indicator its hard-threshold tally.

\paragraph{A kink in a population count} An observable such as $(A - \kappa)_+$, with $A$ a
population's mean of per-particle readings and $\kappa$ a fixed level, is not a sum of readings, and one inverted event moves the
count by a whole unit. For particle $i$ with reading $r_i \in \{0, 1\}$ and the others' count $n_{-i}$, and with $\kappa N$ a whole number, as it is in our runs, the exact effect of the reading on
the excess is $r_i\,\mathbf{1}[n_{-i} \ge \kappa N]/N$. In the surrogate each particle's reading
difference $\Delta R_i$ is therefore multiplied by the indicator of the \emph{others'} count in the
realized run; for independent particles this is exact. The coupling term reaches such an observable
through the probabilities $p_i$ of the kept events. The expected-value program has no such device: it
puts the expected count through the kink (Section~\ref{sec:sir-accuracy}). The smoothed derivative and
straight-through are run with the derivative of the kinked count itself, which is one where a population's
count is above $\kappa N$ and zero otherwise. For independent particles, the populations in which the others'
count is exactly $\kappa N$ then give the smoothed derivative only half of their part of the gradient, and
straight-through next to nothing.

\paragraph{The side of an inverted event} For any $\lambda \in [0, 1]$ the weights
\begin{equation}\label{eq:side}
  c = \frac{\lambda}{1 - p} \ \ \text{on a sampled non-event}, \qquad
  c = -\,\frac{1 - \lambda}{p} \ \ \text{on a sampled event}
\end{equation}
give the bracket of~\eqref{eq:exact} in expectation when the inverted event is followed exactly. The
basic form above is $\lambda = 1 - p$ (the \emph{unit-weight rule}); with $\lambda = 1$ only non-events
are candidates and with $\lambda = 0$ only events. Under the mean-field split the choices are no longer
equivalent. The response of the other particles to an inverted event is linearized about the realized
run, and the realized run is one end of the difference $F^{\to 1} - F^{\to 0}$: the end where the event
did not happen for $\lambda = 1$, the end where it did for $\lambda = 0$. Where the response is not
linear between the two ends, we expect either choice to carry the curvature term of
Section~\ref{sec:split} in full, with opposite signs, and their mean to cancel its leading part.
The \emph{two-sided rule} takes the mean of the programs with $\lambda = 1$ and with $\lambda = 0$,
each with its own reservoirs and phantoms; it needs two forward and two backward passes. For
the derivative with respect to an event's probability, $\lambda = 1$ and $\lambda = 0$ give the right-hand and
the left-hand estimator of perturbation analysis; the one called two-sided there is our unit-weight
rule~\citep{fu1997conditional}. The unit-weight
rule gives the two outcomes of an event the weights that straight-through gives them, and the two-sided
rule those of the smoothed derivative of Section~\ref{sec:setting}. A single program with
$\lambda = \tfrac12$ has the weights of the two-sided rule at half its cost; it differs in that one
reservoir chooses among candidates of both kinds and that along a chain of events it combines
inversions of the two kinds. On the epidemic its difference from the two-sided rule is not resolved, but it is noisier, so that in the same computing time it is mostly the less accurate of the two (Section~\ref{sec:sir-side}). All collider results use the
unit-weight rule and all epidemic results the two-sided rule unless stated;
Section~\ref{sec:sir-side} measures the difference on the epidemic, where an infection can start a
cascade, and Section~\ref{sec:limits} bounds it on the collider.

\paragraph{Particles without a possible event} A particle whose event probability is zero whatever the
parameters, such as a recovered agent, should not propose a candidate. A void candidate carries no
derivative and causes no bias, but it fills the reservoir and is counted in the importance factor of
the kept one, which can only add variance. The emission call therefore takes a mask of the particles
that can have an event; the epidemic runs use it and the collider runs do not. The same holds for a
whole population that has reached an absorbing state, such as an epidemic without an infective.
Whether the particles of such a population should keep the derivative of their zero probability through
the augmented field is a separate question. The \emph{absorption rule}, used in every epidemic result
unless stated, answers it in the negative: an event that cannot occur in the realized run proposes no
candidate, and its probability is given no derivative. Under the two-sided rule this concerns the program
with $\lambda = 1$ alone: the program with $\lambda = 0$ proposes candidates on sampled events only, and so
has none at a zero probability, with the rule or without it. The rule is part of the two surrogate programs,
MF-PH-rev and MF-SF-rev; the smoothed derivative, straight-through and the expected-value program are
run as they are defined, without it. The smoothed derivative and straight-through were
also drawn with the rule, which matters for them near the threshold and at small populations
(Sections~\ref{sec:sir-near} and~\ref{sec:sir-small}); in the expected-value program no population is ever
absorbed.

\paragraph{The dynamics must be resolved for every particle} A gradient that differentiates sampled
paths inherits the stability of the step for each particle. A kick followed by a drift is a stable map
for a particle only while the step times the gradient of the kick stays below a bound, and a step that
is fine for the population can pass it for a few particles
(\supp{app:push} gives the collider's criterion). Where that happens the forward values hardly
change, but the derivatives of those paths grow without bound and a few particles outweigh the
population. This is not specific to the estimator \citep{metz2021gradients}: the fixed-event derivative shows the
same (\supp{app:push}).

\subsection{The reference and the statistics}\label{sec:reference}

In both simulators every estimator and the central differences are drawn on the same seeds; a seed
fixes the initial particles and every random number, so all estimators of a seed see the same run, and
the $2d$ runs of a central difference share it. The step $h$ is chosen from a sweep on separate seeds:
a central difference's truncation error grows as $h^2$ and its noise grows as $h$ shrinks, so we take
the largest step whose truncation, estimated by Richardson extrapolation from the next smaller step, is
not resolved above 1\% of the gradient's norm on any parameter (\supp{app:reference}).

For an estimator and the reference on the same $S$ seeds, the paired difference on component $j$ has
mean $m_j$ and standard error $s_j$ over the seeds. We quote $\max_j |m_j|$ as a fraction of the norm of
the reference's mean gradient, with the standard error of that component. A comparison is given one of
three labels. An estimator \emph{agrees} with the reference when for every component $|m_j| + t_{S-1}\,s_j$ is
below 2\% of that norm, $t_{S-1}$ being the 97.5\% Student quantile with $S - 1$ degrees of freedom; it is
\emph{biased} when for some component $|m_j|$ exceeds both $3 s_j$ and 2\% of the norm; otherwise the
comparison is \emph{unresolved}, which covers a difference that is not resolved and one that is resolved and inside the margin while its interval reaches across it. The label is decided over all components, so it does not always follow
from the one component that a table shows. The margin of 2\% is a convention of this paper, and we give
the differences and their standard errors so that another margin can be applied. An estimator that
agrees may still differ from the reference by a resolved amount inside the margin; the standard errors in
the tables show where it does.

Seconds per gradient do not settle which of two estimators is better, because they differ in noise. The
\emph{error at equal time} of an estimator, relative to the central differences, is
\begin{equation}\label{eq:equaltime}
  \bigg[\Big(\sum_j m_j^2 \;+\; \frac{C}{C_{\mathrm{fd}}}\sum_j v_j\Big)
  \bigg/ \sum_j v^{\mathrm{fd}}_j\bigg]^{1/2},
\end{equation}
with $C$ and $C_{\mathrm{fd}}$ the seconds of one draw of each and $v_j$, $v_j^{\mathrm{fd}}$ the
variances of one draw over the seeds: the root-mean-square error that the estimator reaches in the time
of one finite-difference gradient, with its bias against the reference included, over that of the
central differences. The square of a noisy mean difference overstates a bias, always to the estimator's
disadvantage. In the collider's comparison at ten parameters (Section~\ref{sec:cost}) $\sum_j m_j^2$ is
used as measured. On the epidemic and in the collider's scan in the number of parameters
(Section~\ref{sec:collider-scaling}) the sampling variance of the mean differences, $\sum_j s_j^2$, is
subtracted from it, floored at zero, and the ratio is given with a 95\% interval: on the epidemic from a
paired bootstrap, widened for the finite number of seeds, on the collider from a
jackknife over the seeds (\supp{app:reference}). Where the subtraction leaves no bias, both errors are
noise, which falls as the inverse square root of the computing time, and the square of the ratio is the
estimator's computing time over the differences' at any common error (we quote its inverse, computed
from the unrounded ratio); a bias, the differences' truncation included, does not average away. The unit of cost is the plain run. All runs behind the tables and figures are in double precision on
one NVIDIA RTX~5090, with implementations that were not tuned against each other.
\section{Beam--beam collisions}\label{sec:collider}

\subsection{The collision and the simulator}\label{sec:collider-setting}

\paragraph{The collision} At an electron--positron linear collider two bunches of $N$ particles, with
rms sizes $\sigma_x \gg \sigma_y$ at the interaction point and length $\sigma_z$, pass through each
other once. Each particle is deflected by the transverse field of the opposing bunch; for a disruption
parameter $D_y = 2 N r_e \sigma_z / (\gamma\,\sigma_y(\sigma_x + \sigma_y)) \gtrsim 1$, with $r_e$ the classical electron radius, the particles
oscillate in the opposing bunch during the crossing, the bunches pinch, and the luminosity rises above
its geometric value by the enhancement factor $H_D$. While it is bent, a particle of energy
$E = \gamma m c^2$, with $m$ the electron mass, radiates. The emission is governed by the beamstrahlung parameter $\Ups$,
proportional to $\gamma$ times the local field in units of the critical field; a photon takes the
fraction $x$ of the particle's energy with the quantum synchrotron (Sokolov--Ternov) spectrum, whose
rate and shape depend on $\Ups$~\citep{yokoya1992beambeam,schulte2017beambeam}. Table~\ref{tab:designs}
gives its average over a crossing of rigid Gaussian bunches,
$\Ups = (5/6)\,N r_e^2 \gamma / (\alpha\,\sigma_z (\sigma_x + \sigma_y))$, with $\alpha$ the fine-structure
constant. Averaged over a crossing, a particle emits
$n_\gamma$ photons and loses the fraction $\dB$ of its energy. A particle that has radiated collides
below the nominal energy, so precision measurements need the luminosity delivered close to the nominal
energy, not only the total, and the design of the interaction point is a trade-off between the
two~\citep{schulte2017beambeam,ntounis2024luminosity}. In the simulation at the size of the gradient runs ($10^5$ macro-particles per bunch) the published designs give $n_\gamma \approx 1.3$--$2.2$, with $\dB$ from 2\% at 250\,GeV to 30\% at 3\,TeV
(Table~\ref{tab:designs}). They are designs of the International Linear Collider (ILC), the Compact Linear
Collider (CLIC) and the Cool Copper Collider (\Ccube); the number in a name, and every energy by which the
text calls a design, is the centre-of-mass energy, twice the beam energy.

\paragraph{The simulator} We use AloHEPy, the PyTorch successor, in development, of the AloHEP
luminosity code~\citep{alohep}. It steps the two bunches through each other on a grid of longitudinal
cells, solving each bunch's transverse field with an integrated Green's function~\citep{qiang2004beambeam3d,qiang2006quasistatic} on a mesh sized to the larger of the two beams' nominal
envelopes, which depend on the design and not on the sampled particles, and kicks
the particles in inverse proportion to their current energy (\supp{app:sim} gives the scheme). The emission runs in sub-steps of each step: in a sub-step of
duration $\Delta t$ a particle with photon rate $\dot N(\Ups, E)$ emits with probability
\begin{equation}\label{eq:event}
\begin{gathered}
  p = 1 - e^{-\dot N \Delta t}, \qquad b = \mathbf{1}[U < p], \\
  E \leftarrow E\,(1 - x\,b), \qquad x = G^{-1}(V; \Ups),
\end{gathered}
\end{equation}
with $U$ and $V$ uniform random numbers drawn per particle and sub-step from a generator that depends
only on the seed, and $G^{-1}$ the inverse of the spectrum's cumulative distribution $G$, tabulated and
interpolated smoothly so that $x$ is differentiable in $\Ups$. In the terms of
Section~\ref{sec:setting}, a sub-step is a step of~\eqref{eq:step}, the event is the emission, and the
two bunches are two populations, each moving in the other's field. The sub-steps are short enough that at most about 0.03 photons are expected in one (\supp{app:sim}). The whole simulation runs in
double precision on a GPU and is differentiable by automatic differentiation in everything but $b$.
Against published GUINEA-PIG values for five of the designs, in runs with 30 times as many macro-particles as the gradient runs and on a finer mesh, its photon number, energy loss,
enhancement factor and peak fraction are within 14\%, most within 5\%; at the size of the gradient runs the energy loss and the enhancement factor are 4--12\% lower than in those runs (\supp{app:sim}); its gradients
are compared with no other code's, since none provides them for the sampled collision.

\paragraph{Observables} The luminosity per crossing is the overlap of the two bunch densities,
integrated over the crossing; $\Lpk$ is the part of it from pairs with $s'/s = e_1 e_2 > 0.99^2$, where
$s'$ is the squared centre-of-mass energy of the pair, $s$ its nominal value, and $e = E/E_0$ a
particle's energy at the collision in units of the nominal one. We write $\Ltot$ for the total and call
$\Lpk$ the peak luminosity.

\paragraph{Design parameters} The design $\theta \in \mathbb{R}^{10}$ holds, for each beam, the
logarithms of the bunch population $N$, the focusing $\beta^*$ (both planes together), the two
emittances $\varepsilon_x$ and $\varepsilon_y$, and the bunch length $\sigma_z$, relative to a published
parameter set, so that $\theta = 0$ is that set and a step of 0.1 is a change of about 10\%. The transverse
sizes follow as $\sigma_u = \sqrt{\varepsilon_u \beta^*_u}$. Here $\beta^*_u$ stands for the focusing of plane $u$, which the parameter $\beta^*$ scales in both planes together, and $\varepsilon_u$ for the geometric emittance, the normalized one divided by $\gamma$. The mesh follows the beams, so its geometry
is differentiated too.

\begin{table}[t]
\centering
\caption{The seven design points, ordered by the energy lost to beamstrahlung. Left: published
parameters (beam energy, bunch population, bunch length, sizes at the interaction point) with the
disruption $D_y$ and the average $\Ups$ that we compute from them, so that a source can print another last
digit; ILC 250 from the Review of Particle Physics~\citep{pdg2020}, its sizes computed from the focusing and
the emittances given there, ILC 500 and 1000 from~\citet{adolphsen2013ilc}, the latter with its set of high
beamstrahlung (B), \Ccube\ 250 and 550 and CLIC 380 from~\citet{ntounis2024luminosity},
CLIC 3000 from~\citet{schulte2017beambeam}. Right: what the simulation gives at the size of the gradient
runs ($10^5$ macro-particles per bunch): photons per particle, energy loss, enhancement factor and the
peak fraction $\Lpk/\Ltot$.}
\label{tab:designs}
\small
\setlength{\tabcolsep}{4pt}
\fitwidth{%
\begin{tabular}{lrrrrrr@{\hspace{1.5em}}rrrr}
\toprule
 & $E_0$ & $N$ & $\sigma_z$ & $\sigma_x/\sigma_y$ & $D_y$ & $\Ups$ & $n_\gamma$ & $\dB$ & $H_D$ & $\Lpk/\Ltot$ \\
 & [GeV] & [$10^9$] & [$\mu$m] & [nm] & & & & [\%] & & \\
\midrule
ILC 250      &  125 & 20.0 & 300 & 515 / 7.7 & 34.5 & 0.03 & 1.79 &  2.3 & 2.12 & 0.72 \\
\Ccube\ 250  &  125 & 6.24 & 100 & 210 / 3.1 & 21.5 & 0.06 & 1.26 &  3.0 & 1.74 & 0.71 \\
ILC 500      &  250 & 20.0 & 300 & 474 / 5.9 & 24.6 & 0.06 & 1.79 &  4.0 & 2.02 & 0.63 \\
CLIC 380     &  190 & 5.18 &  70 & 145 / 2.8 & 13.1 & 0.17 & 1.41 &  6.2 & 1.73 & 0.59 \\
\Ccube\ 550  &  275 & 6.24 & 100 & 142 / 2.1 & 21.5 & 0.21 & 1.74 &  8.7 & 1.76 & 0.51 \\
ILC 1000     &  500 & 17.4 & 225 & 335 / 2.7 & 25.1 & 0.20 & 2.01 &  9.5 & 1.60 & 0.47 \\
CLIC 3000    & 1500 & 3.72 &  44 & 40 / 1.0  &  7.7 & 5.5  & 2.22 & 30.3 & 2.12 & 0.30 \\
\bottomrule
\end{tabular}}
\end{table}

\subsection{The estimator in the beam--beam code}\label{sec:collider-method}

\paragraph{Emission with a field-dependent law} Both the rate and the photon spectrum depend on the
local $\Ups$. With the events of~\eqref{eq:event}, the photon fraction $x = G^{-1}(V; \Ups)$ is a smooth
function of the field and the energy, so the dependence of the jump size on the design is part of the
fixed-event derivative and automatic differentiation carries it; only $b$ needs the phantoms. Sub-steps
short enough that two photons in one are negligible make each sub-step a single Bernoulli event. A
phantom that has been made to emit draws its photon from the same $V$ as the particle would have. The
emission call of Section~\ref{sec:primitives} is made in every emission sub-step and the field wrapper
once per step, before the field solve. The expected-value program (E1) replaces
$E \leftarrow E(1 - x b)$ by $E \leftarrow E(1 - p\,\bar x(\Ups))$, with $\bar x$ the mean photon
fraction.

\paragraph{The luminosity as per-particle readings} The step's luminosity is the overlap of the two
deposited densities. The same number is obtained by letting every particle of one bunch gather the
other bunch's density at its position, and we use the mean of the two one-sided counts,
\begin{equation}\label{eq:lumi}
  \Ltot = \frac12 \sum_t \Big[\sum_{i \in 1} w_i\,\hat\rho_2^t(\mathbf{r}_i^t) + \sum_{j \in 2} w_j\,\hat\rho_1^t(\mathbf{r}_j^t)\Big],
\end{equation}
with $w$ the macro-particle weights and $\hat\rho_a(\mathbf{r})$ the augmented mesh density of bunch $a$
gathered at a particle's position $\mathbf{r}$, per unit area. This is the form~\eqref{eq:observable}
that the estimator needs, a sum of per-particle readings of a density: a phantom's reading against the
realized opposing density gives $\Delta R$.

For the peak luminosity the opposing density is deposited in bins of energy, $\rho_{a,k}$ with mean
energy $\bar e_k$, and particle $i$ weights bin $k$ by whether the pair is in the peak:
\begin{equation}\label{eq:peak}
\begin{gathered}
  \Lpk = \frac12 \sum_t \Big[\sum_{i \in 1} w_i \sum_k \hat\rho_{2,k}^t(\mathbf{r}_i^t)\,\chi_i(k)
  + (1 \leftrightarrow 2)\Big], \\
  \chi_i(k) = \mathbf{1}\big[e_i\,\bar e_k > 0.99^2\big].
\end{gathered}
\end{equation}
At fixed random numbers the indicator has zero derivative with respect to the particle's energy. Yet
pairs do cross the threshold as the design moves, when a photon fraction passes
$x^* = 1 - 0.99^2/(e_i^{\mathrm{before}}\,\bar e_k)$, with $e_i^{\mathrm{before}}$ the particle's energy before its last photon, and that contribution to the gradient would be
lost. For a particle that has radiated we therefore replace $\chi_i(k)$ by the probability that its
\emph{last} photon leaves the pair in the peak, $\chi_i(k) = G(x^*; \Ups_{\mathrm{last}})$, the
spectrum's cumulative distribution at the threshold for $\Upsilon_{\mathrm{last}}$, the value of $\Upsilon$ at that photon, keeping the rest of the run as sampled: the first
rule of Section~\ref{sec:rules}. It is differentiable in everything the last photon's law depends on.
Its derivative with respect to the threshold is unbounded where the threshold falls at a vanishing photon
energy, since the spectrum's cumulative distribution rises there as the cube root of the energy: the
gradient of the conditioned tally is unbiased but has, in principle, no finite variance. No heavy tail
shows in the seeds of our runs. A
particle that has not radiated keeps the indicator, and a phantom's readings use the same weights with
the phantom's own energy and last photon. The \emph{conditioned} tally is not exactly the
hard-threshold tally: the sampled photon still sets the particle's later path, and the energy bins enter
differently. In our runs the two differ by at most 0.43\% in value, and their finite-difference
gradients by 0.04--0.48\% of the gradient's norm. Finite differences could use either tally. A gradient taken backward
through the program could not: with the hard threshold it lacks the pairs that cross it,
2.3--8.8\% of the norm in its largest component at the seven designs. All gradients
below are therefore of the conditioned tally, the reference's and the fixed-event derivative's included, so
that they are compared on the same quantity; the expected-value program, which has no photon to condition
on, uses the hard threshold. That threshold has no derivative, so the program's gradient of the peak
luminosity also lacks the pairs that cross it: column E1 of Table~\ref{tab:accuracy} is what automatic
differentiation of the program returns, not the derivative of its own tally. The reference differences the conditioned tally with the code
that the estimator's readings use, so that an error in that code would be common to both; beyond the
simulator and that tally the two share no code.

\paragraph{The symmetric count and what the coupling term carries} With the symmetric
count~\eqref{eq:lumi}--\eqref{eq:peak}, a particle's own reading is half of the luminosity it takes
part in; the other half is in the readings of the opposing bunch's particles, which see it only as part
of a density. Half of an inverted emission's direct effect on the luminosity is therefore in the
own-event term, and the other half reaches the gradient through $\Ehat$ in the other bunch's count: a
property of how we count pairs, not a physical finding. What does not depend on the bookkeeping is the
sum of the two, the events' direct effect, and the dynamic part. The no-coupling ablation lacks the
whole coupling term, and the readout-only ablation, which keeps $\Ehat$ in the luminosity count and
withholds it from the field solve, the dynamic part alone. \supp{app:impl} gives two details of the
count that matter for a correct implementation.

\subsection{Protocol}\label{sec:collider-protocol}

Table~\ref{tab:collider-settings} gives the settings of the runs. The bunches are drawn from a scrambled
Sobol sequence (a quiet start), because the sampling noise of a random start lowers the enhancement factor at ILC 250 by 1.7\%, and
by 2.3\% in the larger runs of \supp{app:sim}, and is most of the reference's noise on the total luminosity
(\supp{app:reference}). At CLIC 3000 the particles that have radiated most of their energy are pushed
through each step in sub-steps of their own (not the emission sub-steps; Section~\ref{sec:limits}). The
step sweeps, the checks of the dynamic part, the runs beyond the published designs and the design
exercise used a random start and, at CLIC 3000, one kick and one drift per step, unless stated.

All gradients are taken at $\theta = 0$ on seeds shared as Section~\ref{sec:reference} describes. The
step $h = 0.1$ of the central differences is the largest of the sweep, which its rule chose at every
design (\supp{app:reference}); for a component proportional to $e^{\theta}$ that step is too large by
$h^2/6 = 0.17\%$ of the component, so that differences of that size between an estimator and the
reference are the reference's own. At ILC 1000 the second ten seeds were drawn after the first ten were
read, because the reference's components for the two equal beams' bunch lengths differed by 5.2 standard
errors, the one design where twin components differed by more than four. On the twenty seeds, the first
ten among them, the two components differ by 0.38\% of the gradient's norm, 2.2
standard errors. A plain run yields the total luminosity and a hard-threshold tally of the peak.

\begin{table}[t]
\centering
\caption{The settings of the collider's gradient runs. \Ccube\ 250 is repeated on the finer mesh;
Section~\ref{sec:collider-scaling} draws ILC~250 on thirty seeds, and the runs with a random start are
named in the text.}
\label{tab:collider-settings}
\small
\fitwidth{%
\begin{tabular}{ll}
\toprule
macro-particles per bunch & $10^5$ (finer mesh: $3 \cdot 10^5$) \\
cells, longitudinal $\times$ transverse & $32 \times 32 \times 64$ (finer: $64 \times 64 \times 128$) \\
steps; emission sub-steps per step & 64 (finer mesh: 128); 18--28, by the design (finer mesh: 10) \\
energy bins of the peak tally & 64 \\
collision & head-on, hourglass effect, energy spread (none at ILC 500 and ILC 1000) \\
coherent pairs & not included (the real machine makes them at 3\,TeV) \\
initial-state radiation & off \\
initial bunches & scrambled Sobol sequence (quiet start) \\
push at CLIC 3000 & own sub-steps for strongly radiated particles \\
seeds & 20 at \Ccube\ 250 and ILC 1000, 80 at CLIC 3000, 10 elsewhere \\
reference & central differences, $2d$ runs, $h = 0.1$ \\
\bottomrule
\end{tabular}}
\end{table}

\subsection{Accuracy at seven designs}\label{sec:accuracy}

On the peak luminosity (Table~\ref{tab:accuracy}; Figure~\suppnum{fig:designs} plots the differences) MF-PH-rev and MF-SF-rev
agree with the reference at every design, every component within 0.05--0.31\% and 0.13--0.42\% of the
gradient's norm. One component of MF-PH-rev's is resolved, at ILC 500, by $0.29 \pm 0.05\%$, where
the same component of the other beam differs by $-0.01 \pm 0.08\%$; every other
difference is within three standard errors. The truncation error of the reference is smaller on this
observable, about 0.1\% of the norm at most. On the total luminosity, whose noise is lower, the
differences are resolved and have the sign and the size of that error (\supp{app:total}). The fixed-event derivative (E2), the expected-value program (E1) and MF-PH-rev
without the coupling term are biased at every design, by amounts that broadly grow with the beamstrahlung;
without the coupling term the estimator lacks, by the way we count pairs, half of what E2 lacks
(Section~\ref{sec:anatomy}). At CLIC 3000 the fixed-event derivative has the wrong sign on the two
bunch-length components, $+3.1\%$ and $+3.2\%$ of the norm (standard errors
0.02\%) where the reference has $-7.8\%$ and $-7.7\%$: it says
that a longer bunch raises the peak luminosity, when in fact a longer bunch lowers it (Section~\ref{sec:ascent}). On the finer
mesh at \Ccube\ 250 the picture is the same: 0.06\% for MF-PH-rev, 12.6\% for E2, 18.0\% for E1. For the
total luminosity the events matter little: at the six designs up to 1\,TeV every estimator agrees with
the reference, the fixed-event derivative within 0.28--0.61\%, so that plain automatic differentiation is
enough there; at CLIC 3000 the expected-value program is biased, by 2.85\% of the norm (\supp{app:total}).

\begin{table}[t]
\centering
\caption{Gradient of the peak luminosity $\Lpk$ with respect to ten beam parameters: the largest
component of each estimator's mean difference to central differences on common random numbers, in \% of the norm of the reference gradient, with its standard error (10 seeds; 20 at \Ccube\
250 and ILC 1000; 80 at CLIC 3000). MF-PH-rev and MF-SF-rev agree with the reference at every design;
the other three are biased at every design. Right: the mean gradient of the two baselines against the reference's,
as the angle between them and the ratio of their lengths.}
\label{tab:accuracy}
\small
\setlength{\tabcolsep}{4pt}
\fitwidth{%
\begin{tabular}{lrrrrr@{\hspace{1.2em}}rr}
\toprule
 & MF-PH-rev & MF-SF- & no coupl. & fixed & expected & \multicolumn{2}{c}{angle, length ratio} \\
 & & rev & term & events (E2) & value (E1) & E2 & E1 \\
\midrule
ILC 250 & $0.31 \pm 0.20$ & $0.18 \pm 0.19$ & $7.16 \pm 0.09$ & $14.01 \pm 0.07$ & $5.75 \pm 0.06$ & 5.6$^\circ$, 1.23 & 7.2$^\circ$, 1.08 \\
\Ccube\ 250 & $0.05 \pm 0.03$ & $0.14 \pm 0.06$ & $6.03 \pm 0.03$ & $11.99 \pm 0.03$ & $15.47 \pm 0.05$ & 4.8$^\circ$, 1.19 & 5.9$^\circ$, 0.76 \\
ILC 500 & $0.29 \pm 0.05$ & $0.39 \pm 0.20$ & $9.12 \pm 0.10$ & $17.77 \pm 0.11$ & $19.02 \pm 0.11$ & 6.5$^\circ$, 1.29 & 8.7$^\circ$, 0.70 \\
CLIC 380 & $0.19 \pm 0.06$ & $0.15 \pm 0.11$ & $8.98 \pm 0.06$ & $17.98 \pm 0.05$ & $40.69 \pm 0.08$ & 6.7$^\circ$, 1.29 & 7.6$^\circ$, 0.36 \\
\Ccube\ 550 & $0.14 \pm 0.15$ & $0.21 \pm 0.16$ & $12.28 \pm 0.11$ & $24.34 \pm 0.10$ & $45.55 \pm 0.14$ & 9.9$^\circ$, 1.38 & 11.0$^\circ$, 0.28 \\
ILC 1000 & $0.30 \pm 0.17$ & $0.42 \pm 0.14$ & $14.03 \pm 0.14$ & $27.75 \pm 0.11$ & $45.52 \pm 0.11$ & 11.8$^\circ$, 1.42 & 14.4$^\circ$, 0.28 \\
CLIC 3000 & $0.14 \pm 0.06$ & $0.13 \pm 0.06$ & $17.75 \pm 0.06$ & $35.34 \pm 0.05$ & $58.29 \pm 0.06$ & 13.6$^\circ$, 1.57 & 13.4$^\circ$, 0.02 \\
\bottomrule
\end{tabular}}
\end{table}

\paragraph{The smoothed derivative and straight-through} The two rules of Section~\ref{sec:setting}
change only the derivative of each sampled event and need no phantoms. We applied them to every emission of
the unmodified program, on the stored seeds of every design. On the total luminosity they agree with the
reference at every design, as the fixed-event derivative does. On the peak luminosity they are biased at every design, their largest
component off by 3.4--19\% of the norm (\supptab{tab:smoothed}), and their mean difference to the reference lies within
1.1$^\circ$ (the smoothed derivative) and 2.3$^\circ$
(straight-through) of the fixed-event derivative's, except straight-through's at CLIC 3000,
12.6$^\circ$ from it. On the finer mesh at \Ccube\ 250 they are biased as well,
by 9.88\% and 8.43\%. At CLIC 3000 both have the reference's signs on the four
parameters that the design exercise of Section~\ref{sec:ascent} climbs, in which they were not run. In the conditioned
tally~\eqref{eq:peak} the sampled outcome selects each particle's last photon, and the rules see neither
that photon nor, in a particle that has not radiated, any of its sub-steps, other than through the
particle's later path; \supp{app:rules} reads how much of the events' part of the gradient each rule
carries. A phantom has a last photon of its own and is read by the tally as it stands; for the rules the selection would have to be rewritten as arithmetic in the outcomes, in every observable that makes one, and the rewritten tally would still not be linear, so it would not guarantee that they are exact (\supp{app:rules}). A tally rewritten for the rules was not tried, so that their bias is that of the rules as
applied here, by our own implementation of the published rules, not the least such rules could reach.

\subsection{Cost}\label{sec:cost}

An MF-PH-rev gradient of $\Lpk$ costs 12.9--15.4 plain runs (Table~\ref{tab:cost}), at a peak memory of
5.9--6.4\,GiB under checkpointing, and MF-SF-rev, which carries no phantoms, less; neither depends on the
number of parameters. The cheapest finite-difference gradient differences the plain run's own tally of
the peak in $2d$ plain runs, so that per gradient the estimator costs what central differences cost for
6.5--7.7 parameters. At equal time~\eqref{eq:equaltime}, with ten parameters,
MF-PH-rev reaches 0.46--1.16 of their error and MF-SF-rev 0.47--1.33: the estimators and finite
differences are on a par. These ratios are against differences with $h = 0.1$; drawn again with
$h = 0.2$, a step that serves them better, the differences gain on the estimators, which stay on a par
with them (\supptab{tab:step02}). On the finer mesh at \Ccube\ 250 (the table's last row; 20\,GiB) the
central differences are ahead at ten parameters. The estimator's cost is fixed and that of finite
differences is proportional to the number of parameters; Section~\ref{sec:collider-scaling} measures
what that gives on the collider with up to 64 parameters, and Section~\ref{sec:sir-scaling} on the
epidemic.

For the total luminosity at the seven designs MF-PH-rev takes 18--24\,s a gradient (8.4--8.9 plain runs,
against 20 for the reference) and its error at equal time, read as above, is 1.91--3.33 of the
reference's (at CLIC 3000 with the sub-cycled push of Section~\ref{sec:limits}). This reading charges
the differences' truncation, most of their error on this nearly noiseless tally, to the estimator;
counted on both sides, against differences drawn again with $h = 0.05$, a step that serves them better
here, the two are on a par at every design (\supp{app:total}).

\begin{table}[t]
\centering
\caption{Cost of one gradient of $\Lpk$, in seconds on one GPU: a plain run, MF-PH-rev (in
parentheses: in plain runs), MF-SF-rev, and central differences of the plain run's tally for ten
parameters (20 plain runs). Right: the root-mean-square error each estimator reaches in the time of
one such finite-difference gradient, relative to that of the central differences, and the number of
parameters at which a finite-difference gradient costs as much as an MF-PH-rev gradient. Last row:
\Ccube\ 250 on the finer mesh.}
\label{tab:cost}
\small
\setlength{\tabcolsep}{4pt}
\fitwidth{%
\begin{tabular}{lrrrr@{\hspace{1.2em}}rrr}
\toprule
 & plain & MF-PH-rev & MF-SF- & central & \multicolumn{2}{c}{error at equal time} & parameters \\
 & run & & rev & differences & MF-PH-rev & MF-SF-rev & at equal cost \\
\midrule
ILC 250     & 2.71 & 35.9 (13.3) & 28.7 & 54.1 & 1.16 & 1.33 & 6.6 \\
\Ccube\ 250 & 1.99 & 30.6 (15.4) & 24.8 & 39.8 & 0.65 & 0.90 & 7.7 \\
ILC 500     & 2.68 & 35.6 (13.3) & 28.1 & 53.6 & 0.77 & 0.90 & 6.6 \\
CLIC 380    & 2.15 & 31.7 (14.7) & 25.3 & 43.0 & 0.79 & 0.61 & 7.4 \\
\Ccube\ 550 & 2.48 & 34.2 (13.8) & 27.0 & 49.7 & 0.46 & 0.53 & 6.9 \\
ILC 1000    & 2.86 & 37.0 (12.9) & 29.1 & 57.2 & 0.71 & 0.78 & 6.5 \\
CLIC 3000   & 2.61 & 34.8 (13.4) & 27.7 & 52.1 & 0.55 & 0.47 & 6.7 \\
finer mesh  & 3.70 & 125.2 (33.8) & 102.1 & 74.0 & 1.25 & 1.36 & 16.9 \\
\bottomrule
\end{tabular}}
\end{table}

\subsection{Many parameters}\label{sec:collider-scaling}

To raise the number of parameters on the collider without changing its physics, each bunch's charge is
made a profile. A bunch's macro-particles are ranked by their longitudinal standard-normal draw and cut
into $K$ slices of equal number, from the tail to the head, and the charge of slice~$k$ is multiplied by
$e^{\theta_k}$: the parameters are each beam's four shape parameters and its $K$ logarithmic charges,
$d = 8 + 2K$, and at $K = 1$ they are the ten parameters of the previous sections. A slice's factor
weights its macro-particles' deposits, from which the field is solved and the luminosity counted, and
their readings, but not the motion of the particles that carry it, which depends on the factors only through the field of
the opposing bunch. Because the slices are cut on the
draw and not on the longitudinal position $z$, no particle changes slice when the bunch length changes, and the profiles with
$K = 1$, 7 and 28 nest. At ILC~250 every gradient was drawn at $d = 10$, 22 and 64 on 30
seeds. On the first ten, the case $d = 10$ is the record of Section~\ref{sec:accuracy} drawn
again; \supp{app:scan} checks the nesting and the record. The error at equal time is computed as in Section~\ref{sec:reference}, with the bias's sampling variance subtracted, and its 95\% interval is a jackknife over the
seeds (\supp{app:reference}).
It is given against central differences with $h = 0.2$ on every parameter, their truncation counted:
the least favourable of the steps drawn on the same seeds (\supp{app:scan}), and the one the abstract
quotes. An estimator's bias is measured against the conditioned tally's differences at $h = 0.1$, whose
own truncation is thus charged to the estimator.

\begin{figure}[t]
\centering
\includegraphics[width=\textwidth]{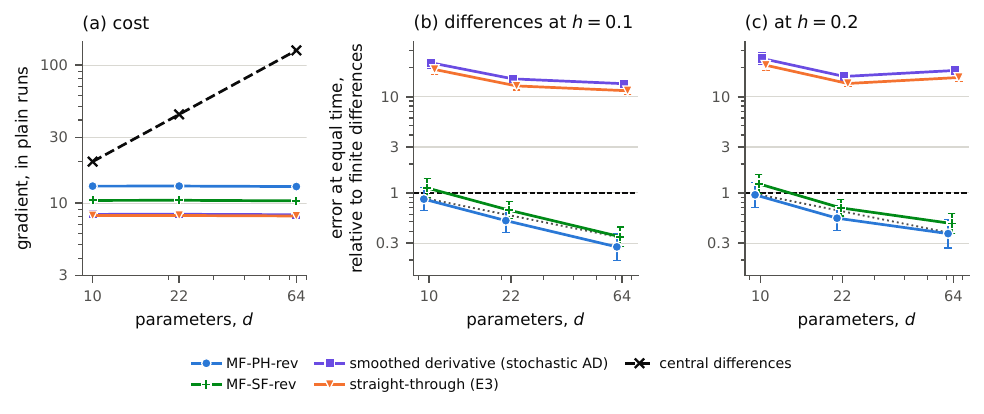}
\caption{The collider with each bunch's charge in $K = 1$, 7 and 28 slices as parameters ($d = 10$, 22
and 64; ILC~250). (a) The cost of one gradient of $\Lpk$ in plain runs. (b) The error each estimator
reaches in the time of one gradient by central differences of the plain run's tally with $h = 0.1$,
relative to that of the central differences, with 95\% intervals (\supptab{tab:scan-full}). (c) The same against central
differences with $h = 0.2$ on every parameter, the error column of Table~\ref{tab:collider-scaling}. The dotted line falls as
$d^{-1/2}$ from MF-PH-rev's error at $d = 10$.}
\label{fig:collider-scaling}
\end{figure}

Table~\ref{tab:collider-scaling} and Figure~\ref{fig:collider-scaling} give the results. The
estimators' cost does not change with $d$, and both agree with the reference at every $d$, their largest
component within 0.18, 0.20 and 0.24\% of the
norm at $d = 10$, 22 and 64, a norm that shrinks as the charge is cut (at $d = 64$ to
0.48 of its value at 10). The profile along a bunch, one beam's slice components, is off
by at most 0.4\% of the reference profile's length, the sampling variance subtracted,
and by 0.2$^\circ$ in direction for MF-PH-rev, and by 0.5\% and
0.4$^\circ$ for MF-SF-rev. On the total luminosity all four gradients agree with the
reference at every $d$. The smoothed derivative and straight-through are biased at every $d$, their
profile off by 15.6--16.5\% and
13.3--14.1\% of its length; their error at equal time is nearly all
bias, which a larger budget raises rather than lowers, and is lower at $d = 64$ than at 10 only because a
bias on a beam's charge, divided among its slices, has a smaller length.

At $d = 10$ neither estimator is resolved from the central differences at equal time. At $d = 22$ and
64 both reach less, and their intervals stay below one in every column of \supptab{tab:scan-full}, in
the first also with the bias as measured. From $d = 10$ to 64 their error falls, the intervals at the two
ends apart; against the $d^{-1/2}$ that Figure~\ref{fig:collider-scaling} draws, a faster fall is not
shown (\supp{app:scan}). At $d = 64$ the subtraction leaves MF-PH-rev no bias in the least favourable
column, so it reaches the error of one gradient by central differences, their truncation included, in
less computing time by a factor of 7.0 [3.5,
14], the inverse square of its ratio (Section~\ref{sec:reference}). The fixed
cost alone, with the noise as at ten parameters, would give MF-PH-rev 0.64 at $d = 22$ and
0.38 at $d = 64$; we measure 0.55 and 0.38. At $d = 22$
the slices help it: their components add up to the charge's and are positively correlated, so that its
variance summed over them falls as they narrow, at $d = 64$ to 0.27 of its value at $d = 10$.
At $d = 64$ the differences gain as much, since a narrow slice leaves them less error at $h = 0.2$. At $d = 64$, moreover, 24 of the 28 slices are narrower than a
longitudinal cell of the mesh, a quarter of the bunch length, so that the 64 parameters are those of the
program as discretized, not 64 charges that the field resolves apart. At $d = 22$ every slice is wider than a cell, the narrowest 0.36 bunch lengths wide, so that the point about sub-cell slices does not apply there (the slicing gain does; \supp{app:scan}), and the estimators' errors at equal time are already 0.55 [0.40, 0.74] (MF-PH-rev) and 0.70 [0.57, 0.85] (MF-SF-rev) of those of the central differences (Table~\ref{tab:collider-scaling}).

On the total luminosity the estimator brings no gain at any $d$: as read, MF-PH-rev's error at equal
time, the bias's sampling variance subtracted, is 2.47, 1.78 and
1.56 [1.26, 1.94] of theirs at $d = 10$, 22
and 64, and with their truncation counted on both sides the two are on a par (\supp{app:scan}).

\begin{table}[t]
\centering
\caption{The collider with each bunch's charge in $K$ slices as parameters (ILC~250, $d = 8 + 2K$,
30 seeds at each $d$). The seconds of one gradient of $\Lpk$ and their multiple of a plain
run's; the error that each estimator reaches in the time of one gradient by central differences of the
plain run's tally with $h = 0.2$ on every parameter, relative to that of the central differences, their
truncation counted and the bias's sampling variance subtracted, with its 95\% jackknife interval
(\supptab{tab:scan-full} gives the other steps). $\dagger$: biased against the reference;
unmarked: agrees.}
\label{tab:collider-scaling}
\small
\begin{tabular}{rlrrrl}
\toprule
$d$ & & seconds & plain runs & \multicolumn{2}{c}{error at equal time} \\
\midrule
10 & MF-PH-rev & 35.6 & 13.3 & $0.95$ & [0.70, 1.29] \\
 & MF-SF-rev & 28.0 & 10.5 & $1.24$ & [0.99, 1.56] \\
 & smoothed & 22.2 & 8.3 & $24.93^{\dagger}$ & [21.87, 28.42] \\
 & str.-through (E3) & 21.8 & 8.1 & $21.24^{\dagger}$ & [18.63, 24.22] \\
 & central differences & 53 & 20 & 1 & \\
\midrule
22 & MF-PH-rev & 35.5 & 13.3 & $0.55$ & [0.40, 0.74] \\
 & MF-SF-rev & 28.0 & 10.5 & $0.70$ & [0.57, 0.85] \\
 & smoothed & 22.2 & 8.3 & $16.22^{\dagger}$ & [15.10, 17.43] \\
 & str.-through (E3) & 21.7 & 8.2 & $13.71^{\dagger}$ & [12.77, 14.72] \\
 & central differences & 117 & 44 & 1 & \\
\midrule
64 & MF-PH-rev & 35.6 & 13.2 & $0.38$ & [0.27, 0.53] \\
 & MF-SF-rev & 28.0 & 10.4 & $0.48$ & [0.38, 0.61] \\
 & smoothed & 22.2 & 8.3 & $18.74^{\dagger}$ & [17.07, 20.56] \\
 & str.-through (E3) & 21.8 & 8.1 & $15.83^{\dagger}$ & [14.41, 17.38] \\
 & central differences & 345 & 128 & 1 & \\
\bottomrule
\end{tabular}
\end{table}

\subsection{A design consequence}\label{sec:ascent}

Does the difference between the gradients matter for a design? We let each estimator climb the peak
luminosity at CLIC 3000 by its own gradient in the focusing $\beta^*$ and the bunch length $\sigma_z$ of
both beams, which the final focus and the bunch compressor set, each within $\pm 0.3$ in its logarithm.
An iteration takes one gradient at the current design, on a seed shared by all estimators, and a projected
step of fixed length in its direction, so that what differs is where the gradient points; every design is valued
by plain runs on four seeds shared by all designs (\supp{app:ascent}).

\begin{figure}[t]
\centering
\includegraphics[width=\textwidth]{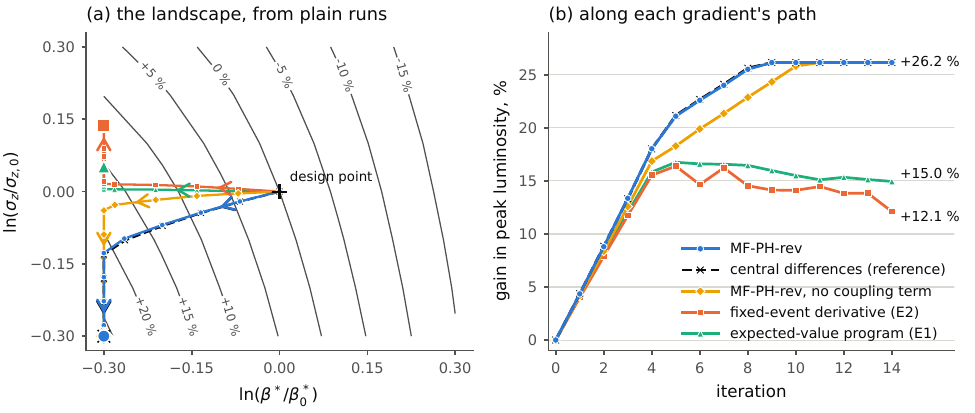}
\caption{Climbing the peak luminosity at CLIC 3000 in the focusing $\beta^*$ and the bunch length
$\sigma_z$ of both beams. (a) A map of the peak luminosity over the box, from plain runs on a $7 \times 7$ grid with
both beams moved together: each grey line joins designs of equal peak luminosity, labelled by its gain
over the published design (the cross). Left is stronger focusing and down a shorter bunch; the best
design in the box is the lower-left corner. Lines with markers: each estimator's climb, starting at the
cross, with the two beams' parameters averaged and the last design marked larger; a step that would
leave the box ends on its edge (the expected-value program's two bunch lengths end apart, at $+0.20$
and $-0.10$). (b) The peak luminosity of each path's designs, valued by plain runs on
shared seeds. MF-PH-rev and the central differences coincide.}
\label{fig:ascent}
\end{figure}

Plain runs on a $7 \times 7$ grid of the box (Figure~\ref{fig:ascent}(a)) show the peak luminosity
rising towards stronger focusing and \emph{shorter} bunches, by 26\% at that corner, the lower left of the map. MF-PH-rev and the central differences
follow the same path and are at the best corner from the ninth iteration on, with a gain of
$26.16 \pm 0.09\%$ (Figure~\ref{fig:ascent}(b)). The fixed-event derivative and the expected-value
program get the focusing right and the bunch length wrong: their bunch-length components stay small and
take either sign, so that their paths run left and then drift up the box's left edge, and after 14 iterations they stand $11.1 \pm 0.1\%$ and $8.9 \pm 0.1\%$ below the
design that the correct gradient reaches (the $\pm$ is the valuation's alone). Three more climbs on other
gradient seeds end the same way (\supp{app:ascent}). The estimator without its coupling term reaches the same corner, two iterations
later, since in a box the end point is decided by the signs of the gradient; and with four free
parameters the fourteen finite-difference gradients, each of eight runs with the conditioned tally, took
425\,s against 460\,s for MF-PH-rev's; by the costs of Table~\ref{tab:cost}, eight plain runs take about
0.6 of one MF-PH-rev gradient. On the epidemic a descent in the intervention's timing, on the attack rate plus a price of the intervention, ends the same for every gradient but
the one without the coupling term (\supp{app:ascent}).

\subsection{Where an emission's effect goes}\label{sec:anatomy}

\paragraph{The events' part and the coupling term} The bias of the fixed-event derivative is the
events' part of the gradient: its largest component is 12--14\% of the gradient's norm at the 250\,GeV designs, 35\% at CLIC 3000. This
number does not depend on how the estimator is organized. By the symmetric count of
Section~\ref{sec:collider-method} the coupling term carries half of it, a largest component of $6.00 \pm 0.02\%$ of the gradient's
norm at \Ccube\ 250 and $17.84 \pm 0.02\%$ at CLIC 3000, measured between the estimator and its
no-coupling ablation on the same seeds; leaving it out turns the gradient by 2.6$^\circ$ and
8.4$^\circ$. The term is needed for the estimator as built to be right; it is not a measure of how
strongly the two bunches influence each other.

\paragraph{The dynamic part is small} That measure is the dynamic part, the feedback of an emission on
the other particles' motion through the fields. Measured between the estimator and its readout-only
ablation, its largest component is 0.015--0.020\% of the gradient's norm at the 250 GeV designs and rises with the
beamstrahlung to 0.51\% at CLIC 3000 (\supptab{tab:fields}). A term this small could be one that the
implementation loses, so we checked it in four ways that do not rely on the estimator's own bookkeeping
(\supp{app:dynamic}): against an exact re-simulation of every inverted emission in a small system; in a
control where the kick ignores the energy loss, in which it must vanish and does; against what the same
switch changes in plain runs; and against the reference at CLIC 3000, where the term is largest and the
reference sees it in two of three draws of 80 seeds.

The smallness has a physical reason. Beamstrahlung changes a particle's energy, not its charge, and the
fields are sourced by charge: an emission reaches the fields only because the particle, having lost energy, is bent
more and deposits its charge elsewhere. These shares are those of our resolution: the mesh
under-resolves the horizontal field (\supp{app:sim}), and the dynamic part grows as the mesh is refined
(\supp{app:beyond}); the comparison with the reference, on the same discretized collision, is not moved
by it.

\subsection{The push and the side of an inverted emission}\label{sec:limits}

\paragraph{The push at strong beamstrahlung} A particle that has radiated most of its energy is bent
by the opposing bunch in inverse proportion to its energy, and at CLIC 3000 some pass the stability
bound of one kick and one drift per step: the derivatives of their paths grow over the crossing until a
few of them outweigh the bunch in every gradient that differentiates sampled paths, the fixed-event
derivative included, while finite differences see a particle only through its own share of the
luminosity. The CLIC 3000 runs of Tables~\ref{tab:accuracy} and~\ref{tab:cost} therefore push such
particles through the step in sub-steps of their own (the rule of Section~\ref{sec:rules}), which brings
the spread of MF-PH-rev's difference to the reference on the total luminosity down to that at the other
designs (\supp{app:push}). At CLIC 3000 the total luminosity and its gradient still move with the push's
tolerance. Beyond the published designs, where one kick and one drift per step is too coarse for the particles, pathwise
gradients, ours included, stop being usable; with the sub-steps the estimator is usable again, at twice CLIC 3000's population and at a proposed 10 TeV wakefield collider, where at equal time it is ahead of central differences on the peak luminosity and behind them on the total. Where the bunch itself, not only its low-energy tail, is beyond the stability of the step, a finer push does not mend it, but on four times as many longitudinal cells the paths' derivatives stay bounded (\supp{app:beyond}).

\paragraph{The side of an inverted emission} All collider gradients above were drawn with the
unit-weight rule of Section~\ref{sec:rules}, which matters near the epidemic's threshold
(Section~\ref{sec:sir-side}); at CLIC 3000 a comparison with the two-sided rule on the same seeds
resolves nothing, which bounds the rule's effect on the collider's gradients below the size of the dynamic
part, but does not exclude one in the epidemic's proportion, 2--12\% of that
part (\supp{app:dynamic}).
\section{An agent-based epidemic}\label{sec:epidemic}

The second simulator was chosen for what the collider does not test. In the collider the events change
a particle's energy and reach the other particles' motion only weakly; in an epidemic an event changes
the field itself, and the field sets the probability of the next event.

\subsection{The model}\label{sec:sir-model}

A population has $N$ agents, each susceptible (S), infective (I) or recovered (R), and each with a
contact activity $a_i > 0$ that is drawn once and does not change: lognormal with mean one and squared
coefficient of variation $\mathrm{CV}^2 = 1$ unless stated. The field is the activity-weighted
prevalence,
\begin{equation}\label{eq:sir-field}
  \Phi^t = \frac{1}{N}\sum_j a_j\,\mathbf{1}\big[h_j^t = \mathrm{I}\big],
\end{equation}
with $h_j^t$ the health of agent $j$ at step $t$. In one step of length $\Delta t = 0.2$, from the state
before the step, a susceptible agent is infected and an infective agent recovers with the probabilities
\begin{equation}\label{eq:sir-event}
  p_i^t = 1 - \exp\!\big(-\Delta t\,\beta\,(1 - u_t)\,a_i\,\Phi^t\big), \qquad
  q = 1 - \exp(-\Delta t\,\gamma),
\end{equation}
where $u_t \in [0, 1)$ is a reduction of contacts at step $t$ and $\gamma$ the recovery rate. The
transmission rate $\beta$ is fixed by the basic reproduction number $\Rz$ at the base point $u_t = u_{\mathrm{base}} = 0.2$ at every step, $\gamma = \gamma_0 = 1$, as $\beta = \Rz\,q_0 / \big((1 - u_{\mathrm{base}})\,\E[a^2]\,\Delta t\big)$ with $q_0$ the recovery probability at $\gamma_0$. Initially 1\% of the agents are infective, drawn
without replacement with probability proportional to their activity. In the terms of
Section~\ref{sec:setting} an agent's deposit is $a_i$ if it is infective and zero otherwise, with
weight $1/N$, the field map is the identity, and every agent has one possible event per step: the
infection if it is susceptible, the recovery if it is infective. All random numbers of a population are
drawn before the run from its seed, those of the reservoirs from a second seed of its own, one array per
kind (activities, initial infectives, the events'
uniform numbers and the reservoirs' uniform numbers), so that an agent's numbers do not depend on the
parameters or on the estimator.

\paragraph{Parameters and observables} The design $\theta \in \mathbb{R}^{10}$ holds nine offsets of
the contact reduction, $u_t = u_{\mathrm{base}} + \theta_k$ for the steps of the $k$-th of nine equal segments of the
horizon (when to intervene), and the offset of $\log\gamma$. Three observables are differentiated, each
a mean over independent populations: the \emph{attack rate} $A$, the fraction of a population that is no
longer susceptible at the end; the \emph{overflow} $(A - \kappa)_+$, its excess over a capacity $\kappa$,
which has a kink in a population's count; and $\Phi_2 = \Delta t \sum_t (\Phi^t)^2$, a smooth functional
of the field. The capacity is set for each setting, before any gradient is drawn, from separately seeded
plain runs: the smallest attained attack rate that at least 90\% of the populations do not exceed, so
that about one population in ten is above it.

\paragraph{What this model asks of an estimator} Every change of state is an event, and nothing else
depends on the parameters. With the events held the run does not move at all: the fixed-event
derivative is identically zero, and the whole gradient is in the event terms of~\eqref{eq:exact}. The
attack rate and the overflow do not read the field, so for them the coupling term is entirely dynamic:
it is the infections that one inverted event causes or prevents in other agents, through $\Phi$ in the
infection probabilities~\eqref{eq:sir-event}. $\Phi_2$ reads the field, and its coupling term has a
readout part as well. The overflow is differentiated with the weight of Section~\ref{sec:rules} for a
kink in a count. The expected-value program (E1) lets each agent carry its probabilities of being
susceptible and infective; straight-through (E3) and the smoothed derivative keep the sampled events.
MF-PH-rev's costs include both passes of its two-sided rule.

\subsection{Settings and protocol}\label{sec:sir-protocol}

Table~\ref{tab:sir-settings} lists the eight settings with ten parameters: three reproduction numbers at
$10^4$ agents, of which $\Rz = 1.1$ is close to the epidemic threshold; two variants of the activity law
at $\Rz = 2.5$, equal activities and a wider lognormal; and three settings at other population sizes. We
call $\Rz = 2.5$ with $10^4$ agents the main setting. Three further settings have a single segment and
$\log\gamma$ as their two parameters over a horizon of 250 steps: $\Rz = 2.5$ and $\Rz = 1.1$ at
$10^4$ agents, and $\Rz = 2.5$ at $10^3$. For these a second reference, central differences with
Richardson extrapolation drawn on other populations with a separate implementation of the model, is in
\supp{app:sir}.

One draw of an estimator is a \emph{batch} of several independent populations, each with its own seed
(128, 100 and 32 populations at $10^3$, $10^4$ and $10^5$ agents), and
its gradient is the mean over them. A plain run simulates one batch, and the reference is the central
difference of plain runs of the same populations, with its step from the sweep of
Section~\ref{sec:reference}; near the threshold at $10^4$ agents the sweep left the step for $\Phi_2$
undecided, so that the reference for $\Phi_2$ there has a step that was not confirmed. For the overflow
the truncation error of a central difference is set by the step relative to the populations' spread,
because the step carries populations across the kink. Its reference is Richardson's combination of
central differences at a step $h_{\mathrm{ov}}$ and at $h_{\mathrm{ov}}/2$, with $h_{\mathrm{ov}}$ the
largest of $h, h/2, h/4, \dots$ at which no parameter moves the attack rate by more than half of its
standard deviation over the populations; under a normal model of the attack rates, a central difference
with a step at that bound is 9\% too large and the combination 0.04\%. The
comparison and its three labels are those of Section~\ref{sec:reference}, with batches in the place of
seeds.

\begin{table}[t]
\centering
\caption{The settings of the epidemic model with ten parameters: reproduction number $\Rz$, activity
law, agents per population $N$, steps, populations drawn in all, the mean attack rate, the capacity
$\kappa$ of the overflow, the share of the populations above it, and the share of the populations in
which no infective is left by the horizon (of 20\,000 plain populations).}
\label{tab:sir-settings}
\small
\fitwidth{%
\begin{tabular}{llrrrrrrr}
\toprule
$\Rz$ & activities & $N$ & steps & populations & attack rate [\%] & $\kappa$ [\%] & above $\kappa$ [\%] & absorbed [\%] \\
\midrule
$2.5$ & lognormal & $10^4$ & 63 & 50\,000 & 47.9 & 49.71 & 9.9 & 0.02 \\
$1.5$ & lognormal & $10^4$ & 108 & 45\,000 & 23.2 & 25.72 & 10.2 & 37.4 \\
$1.1$ & lognormal & $10^4$ & 144 & 45\,000 & 9.7 & 12.37 & 10.1 & 86.8 \\
$2.5$ & equal & $10^4$ & 54 & 45\,000 & 89.2 & 89.91 & 9.4 & 0 \\
$2.5$ & lognormal, $\mathrm{CV}^2 = 4$ & $10^4$ & 63 & 45\,000 & 17.2 & 19.05 & 10.1 & 4.5 \\
$2.5$ & lognormal & $10^5$ & 63 & 3\,200 & 48.0 & 48.53 & 10.4 & 0 \\
$1.1$ & lognormal & $10^5$ & 144 & 6\,400 & 9.9 & 10.76 & 9.6 & 19.9 \\
$2.5$ & lognormal & $10^3$ & 63 & 51\,200 & 47.4 & 53.10 & 9.6 & 33.6 \\
\bottomrule
\end{tabular}}
\end{table}

\subsection{Accuracy and the coupling term}\label{sec:sir-accuracy}

\paragraph{The coupling term is most of the gradient} For the attack rate and the overflow the
coupling term is the difference between MF-PH-rev and its no-coupling ablation on the same batches. At
the eight settings of Table~\ref{tab:sir-settings} its length is 86--93\%
of the length of the estimator's gradient, and without it the attack rate's gradient is
82.3--85.6\% off. $\Phi_2$ reads nothing but the field, so its whole
gradient is coupling term; the readout-only ablation splits it into the dynamic part, with
45--72\% of the gradient's length, and the readout part, with
28--59\%.

\paragraph{The attack rate} Apart from $\Rz = 1.1$ at $10^4$ agents, at the six other settings with $10^4$ or $10^5$ agents,
every estimator but the ablation without the coupling term agrees with the reference (Table~\ref{tab:sir-attack}), MF-PH-rev within
0.05--0.17\% of the gradient's norm. The expected-value program's small
differences are resolved at five of the six, and MF-SF-rev's and straight-through's at three. All of them
are small. The two remaining rows are those of Sections~\ref{sec:sir-near} and~\ref{sec:sir-small}.

\begin{table}[t]
\centering
\caption{Gradient of the attack rate with respect to ten parameters: the largest component of each
estimator's mean difference to the reference, in \% of the norm of the reference gradient, with its standard error. $\dagger$: biased; $\ddagger$: unresolved; unmarked: agrees
(Section~\ref{sec:reference}). At $10^3$ agents straight-through diverges
(Section~\ref{sec:sir-small}). Columns: MF-PH-rev (two-sided rule), MF-SF-rev, the smoothed derivative
of stochastic automatic differentiation, the expected-value program, straight-through, and MF-PH-rev
without the coupling term. The smoothed derivative and straight-through are run as they are defined,
without the absorption rule (with it: Sections~\ref{sec:sir-near} and~\ref{sec:sir-small}). The fixed-event
derivative is identically zero in this model.}
\label{tab:sir-attack}
\small
\setlength{\tabcolsep}{4pt}
\fitwidth{%
\begin{tabular}{llrrrrrr}
\toprule
$\Rz$ & $N$ & MF-PH-rev & MF-SF-rev & smoothed & exp.\ value (E1) & str.-through (E3) & no coupling \\
\midrule
$2.5$ & $10^4$ & $0.06 \pm 0.05$ & $0.16 \pm 0.05$ & $0.06 \pm 0.05$ & $0.19 \pm 0.05$ & $0.16 \pm 0.05$ & $84.91 \pm 0.05^{\dagger}$ \\
$1.5$ & $10^4$ & $0.12 \pm 0.08$ & $0.50 \pm 0.10$ & $0.14 \pm 0.10$ & $0.64 \pm 0.10$ & $1.00 \pm 0.11$ & $85.10 \pm 0.10^{\dagger}$ \\
$1.1$ & $10^4$ & $2.06 \pm 0.33^{\dagger}$ & $2.41 \pm 0.33^{\dagger}$ & $1.06 \pm 0.33$ & $2.05 \pm 0.28^{\dagger}$ & $2.94 \pm 0.34^{\dagger}$ & $82.28 \pm 0.33^{\dagger}$ \\
$2.5$, equal & $10^4$ & $0.05 \pm 0.03$ & $0.07 \pm 0.04$ & $0.04 \pm 0.03$ & $0.14 \pm 0.04$ & $0.08 \pm 0.03$ & $84.79 \pm 0.04^{\dagger}$ \\
$2.5$, $\mathrm{CV}^2 = 4$ & $10^4$ & $0.12 \pm 0.07$ & $0.60 \pm 0.11$ & $0.12 \pm 0.11$ & $0.42 \pm 0.11$ & $0.37 \pm 0.09$ & $84.71 \pm 0.11^{\dagger}$ \\
$2.5$ & $10^5$ & $0.11 \pm 0.08$ & $0.15 \pm 0.08$ & $0.11 \pm 0.08$ & $0.12 \pm 0.08$ & $0.11 \pm 0.08$ & $84.85 \pm 0.08^{\dagger}$ \\
$1.1$ & $10^5$ & $0.17 \pm 0.14$ & $0.18 \pm 0.18$ & $0.13 \pm 0.13$ & $0.25 \pm 0.06$ & $0.36 \pm 0.19$ & $82.84 \pm 0.18^{\dagger}$ \\
$2.5$ & $10^3$ & $10.8 \pm 4.9^{\ddagger}$ & $2.74 \pm 0.24^{\dagger}$ & $0.67 \pm 0.40$ & $2.94 \pm 0.23^{\dagger}$ & ${(1.4 \pm 1.2) \cdot 10^{5}}^{\ddagger}$ & $85.58 \pm 0.23^{\dagger}$ \\
\bottomrule
\end{tabular}}
\end{table}

\paragraph{The overflow} On the kinked observable (\supptab{tab:sir-overflow}) the expected-value
program is 53--85\% off at every setting: it puts each
population's expected attack rate through the kink, whereas the observable comes from the sampled attack
rates of the populations above the capacity. Straight-through is biased at every setting with $10^4$
agents and MF-SF-rev at four of the five. MF-PH-rev and the smoothed derivative are never labelled
biased, but the reference is noisy on this observable: MF-PH-rev's comparison agrees at two settings, the
main one among them, and is unresolved at the others. On the same batches the two can be compared far
more sharply than either with the reference. At the five settings with $10^4$ agents they differ by
0.32--1.56\% of the norm, resolved at each
($0.61 \pm 0.08\%$ at the main setting), so that at least
one of the two carries a bias of at least half that size there. Our reference is too noisy to say which,
but the difference lies along the gradient and has about the size of what the smoothed derivative loses in
populations exactly at their capacity (Section~\ref{sec:rules}). At $10^5$ agents
their difference, 0.09--0.11\%, is not resolved.

\paragraph{The functional of the field} For $\Phi_2$ (\supptab{tab:sir-phi}) MF-PH-rev agrees with the
reference at all seven settings with $10^4$ or $10^5$ agents, within
0.04--0.46\%, near the threshold against a reference whose step was not
confirmed. At $\Rz = 1.5$ and at $\Rz = 2.5$ with $10^5$ agents the difference,
$0.37 \pm 0.10\%$ and $0.25 \pm 0.07\%$, is
resolved; it has the sign and the size of the reference's own truncation error, which the step sweeps put at
$0.44 \pm 0.13\%$ and $0.24 \pm 0.11\%$.

\subsection{Near the threshold}\label{sec:sir-near}

At $\Rz = 1.1$ and $10^4$ agents MF-PH-rev is biased on the attack rate (Table~\ref{tab:sir-near};
\supp{app:sir} shows it): on $\log\gamma$ it stands $2.06 \pm
0.33\%$ of the norm from the reference, and on the third to fifth segments by
resolved amounts of about half a per cent. The expected-value program, MF-SF-rev and straight-through
are biased there as well (Table~\ref{tab:sir-attack}). The smoothed derivative, $1.06
\pm 0.33\%$ off, resolved but inside the margin, agrees. Run with the absorption rule
(Section~\ref{sec:rules}), straight-through is
$1.88 \pm 0.28\%$ off, which is unresolved, and the
smoothed derivative $1.30 \pm 0.33\%$, which still
agrees. At $10^5$ agents and the
same reproduction number every estimator agrees with the reference again (MF-PH-rev
$0.17 \pm 0.14\%$).

\paragraph{Absorbed populations} The bias comes from one rule. A population whose last infective has
recovered is absorbed: no event is possible in it at any later step, whatever the parameters. Under the
absorption rule of Section~\ref{sec:rules}, used in every result above, the susceptible agents of an
absorbed population propose no candidates, and their infection probability, which is zero, carries no
derivative; at this setting 86.8\% of the populations are absorbed by the horizon, at the main
setting 0.02\%. Without the rule the coupling term propagates the tangent of the disease-free
state, in the program with $\lambda = 1$; the program with $\lambda = 0$ has no candidate in an absorbed
population in either case (Section~\ref{sec:rules}). That state is an unstable equilibrium of the mean-field dynamics whenever the remaining
susceptibles could still sustain an epidemic, so that the tangent can grow for the rest of the horizon
while the true response of such a run is finite. What the rule leaves out is real, however: the
continuation, after the realized epidemic has ended, of the infection chains that an inverted event
would have fed.

The ablation without the rule shows both sides. At the main setting the two programs give identical
gradients, and on $\Phi_2$ they are identical wherever both were drawn. Near the threshold at $10^4$ agents it removes the bias:
every component is within 0.19\% of the reference. Over the long horizon at the
same reproduction number, against the second reference, the estimator with the rule is
$1.66 \pm 0.10\%$ off on one side and the estimator
without it $0.74 \pm 0.13\%$ off on the other,
and at $10^3$ agents and $\Rz = 2.5$ the estimator without the rule diverges, one batch differing from the reference by
8100 times the gradient's norm. Neither choice is unbiased. We keep the rule
because, unlike the alternative, it did not diverge in any of our runs. The ablation was drawn at four
settings; at the others, $\Rz = 1.5$ with 37.4\% of its populations absorbed among them, the
rule's effect was not measured.

\begin{table}[t]
\centering
\caption{Near the threshold ($\Rz = 1.1$, $10^4$ agents, 450 batches of 100
populations): the reference gradient of the attack rate, and each estimator less the reference,
parameter by parameter, in \% of the reference's norm. Columns: MF-PH-rev with the two-sided rule and
the absorption rule (the estimator of the other tables), without the absorption rule, with the
unit-weight rule,
the smoothed derivative, and the expected-value program. An asterisk marks a difference beyond three
standard errors; the last column is the standard error of the first difference, and those of the others
are close to it.}
\label{tab:sir-near}
\small
\setlength{\tabcolsep}{4pt}
\fitwidth{%
\begin{tabular}{lrrrrrrr}
\toprule
 & reference & MF-PH-rev & no absorption & unit-weight & smoothed & expected & standard \\
 & & & rule & rule & & value (E1) & error \\
\midrule
$\theta_1$ & $-39.9$ & $+0.06$ & $-0.19$ & $-1.87^{*}$ & $+0.06$ & $+2.05^{*}$ & 0.28 \\
$\theta_2$ & $-32.2$ & $+0.37$ & $-0.15$ & $-0.42$ & $+0.13$ & $-0.11$ & 0.22 \\
$\theta_3$ & $-20.6$ & $+0.55^{*}$ & $-0.01$ & $+0.45$ & $+0.26$ & $-0.93^{*}$ & 0.15 \\
$\theta_4$ & $-11.5$ & $+0.57^{*}$ & $+0.10$ & $+0.73^{*}$ & $+0.34^{*}$ & $-0.79^{*}$ & 0.10 \\
$\theta_5$ & $-5.9$ & $+0.42^{*}$ & $+0.09$ & $+0.62^{*}$ & $+0.27^{*}$ & $-0.50^{*}$ & 0.08 \\
$\theta_6$ & $-2.7$ & $+0.14^{*}$ & $-0.04$ & $+0.27^{*}$ & $+0.06$ & $-0.39^{*}$ & 0.04 \\
$\theta_7$ & $-1.2$ & $+0.02$ & $-0.05$ & $+0.09^{*}$ & $-0.01$ & $-0.23^{*}$ & 0.02 \\
$\theta_8$ & $-0.5$ & $+0.01$ & $-0.01$ & $+0.03$ & $0.00$ & $-0.09^{*}$ & 0.01 \\
$\theta_9$ & $-0.2$ & $0.00$ & $0.00$ & $0.00$ & $0.00$ & $-0.02^{*}$ & 0.004 \\
$\log\gamma$ & $-82.3$ & $+2.06^{*}$ & $-0.04$ & $+1.43^{*}$ & $+1.06^{*}$ & $-0.85$ & 0.33 \\
\bottomrule
\end{tabular}}
\end{table}

\subsection{The side of an inverted event}\label{sec:sir-side}

With the unit-weight rule of Section~\ref{sec:rules} in place of the two-sided rule, MF-PH-rev changes by
$0.11 \pm 0.02\%$ of the norm on the attack rate at the main
setting. Near the threshold the unit-weight rule is biased on the overflow
($7.70 \pm 1.51\%$) and on $\Phi_2$
($3.11 \pm 0.27\%$), where the two-sided rule is not; on the
attack rate its largest difference (Table~\ref{tab:sir-near}) is itself resolved, but its interval
reaches across the margin. As fractions of the length of the coupling term the two rules differ there by
2.4\% on the attack rate and 11.8\% on the overflow. This is the
argument of Section~\ref{sec:rules}: most of an agent's candidate steps are steps at which nothing
happened to it, so that the unit-weight rule takes the others' response mostly from the run in which the
infection did not happen, and near the threshold, and on the kink, that response need not be linear
between the two ends. MF-SF-rev leans the other way: averaged over an infection's outcome, its summand at
the step after it takes the response mostly from the run in which the infection happened, the baseline
of~\eqref{eq:score} being small. Near the threshold, where both are biased, their differences from the
reference point in nearly opposite directions, the cosine between them being $-$0.95
on the overflow and $-$0.94 on $\Phi_2$. On the attack rate, whose bias near the
threshold is the absorption rule's (Section~\ref{sec:sir-near}), they are not opposed (cosine
0.18). The two one-sided programs, $\lambda = 1$ and $\lambda = 0$, were not
recorded separately. The single program with $\lambda = 1/2$ (Section~\ref{sec:rules}) was drawn on
the same populations at both settings. It takes one pass where the two-sided rule takes two
(8.3--9.3 plain runs against
16.7--18.4, over both settings and the three observables), and its
difference from the two-sided rule is not resolved on any observable: at most 0.13\% of
the norm at the main setting, and 0.9--3.0\% near the threshold, with
standard errors of the same size. It is noisier, however. At equal time its error is smaller than the
two-sided rule's only on the overflow at the main setting (0.40 times the
central differences' against 0.56), about the same on the overflow near the threshold
(0.44 against 0.38), and larger on the attack rate and on
$\Phi_2$ at both settings, most on the attack rate near the threshold (4.8
times, 95\% interval 1.6--8.8, against
0.27). The epidemic results keep the two-sided rule.

\subsection{Small populations}\label{sec:sir-small}

With $10^3$ agents a population starts from ten infectives, and for a while one event decides its
course. There the estimator's linear account of the others' response to an inverted event is
heavy-tailed. On the attack rate its mean difference to the reference is
$10.8 \pm 4.9\%$ of the norm, carried by a few batches (the
largest single batch is 15.1 norms off, against 0.04 at
$10^4$ agents); a $t$-interval is not reliable for so heavy a tail, so that this is neither agreement
nor an estimate of a bias. At equal time its error is 12.3 times that of the central
differences (95\% interval 2.93--20.5; \supp{app:sir} shows the three population sizes), and more phantoms per agent do not help: with 4 and 16 phantoms the
difference is $10.7 \pm 3.5\%$ and
$12.5 \pm 4.0\%$, both just beyond three standard errors,
so that the rule of Section~\ref{sec:reference} calls them biased. The overflow and $\Phi_2$ are affected less (\supptab{tab:sir-overflow} and \supptab{tab:sir-phi}).

The smoothed derivative is the quiet estimator at this size over the 63 steps of the main horizon: it
agrees with the reference on the attack rate, with an error at equal time of 0.63 of that of the central differences,
while MF-SF-rev and the expected-value program are biased and straight-through diverges. Over the longer
horizon of 250 steps the smoothed derivative, as it is defined, diverges too (one batch
17\,000 norms off). The absorption rule removes both divergences. With it the smoothed
derivative agrees with the reference over 250 steps as well
($1.21 \pm 0.30\%$), its largest single batch
0.27 norms off, at 0.91 times the error of the
central differences at equal time (95\% interval
0.55--1.33), where MF-PH-rev's largest single
batch is 3.39 norms off and its error 19.7 times theirs.
Straight-through stays far off but bounded: its largest single batch is
24 norms off over 63 steps and 7.5 over 250.

\subsection{Cost}\label{sec:sir-cost}

Per gradient of the attack rate (\supptab{tab:sir-cost}) MF-PH-rev costs what central differences cost
for 8.9--9.2 parameters at $10^4$ agents and for 4.7 at $10^5$, and at
equal time it reaches 0.39 of their error at the main setting and 0.28
at $\Rz = 2.5$ with $10^5$ agents: at ten parameters and $10^4$ or more agents it is ahead of finite differences on this
model. The smoothed derivative, a single backward pass through the unmodified simulation, is further
ahead: its error at equal time is 1.6--2.5 times smaller than MF-PH-rev's
over the seven settings with $10^4$ or $10^5$ agents and the three observables. What the estimator adds here is a check that neither has by itself: the two
rest on different approximations, and on the attack rate they agree to 0.02\% of the
norm at the main setting. With 4 phantoms per agent the error at equal time at the main setting is
0.61 instead of 0.39: one phantom is the efficient choice (16 were drawn in
smaller runs, for memory, so that their time does not compare).

\subsection{More parameters}\label{sec:sir-scaling}

\begin{figure}[t]
\centering
\includegraphics[width=\textwidth]{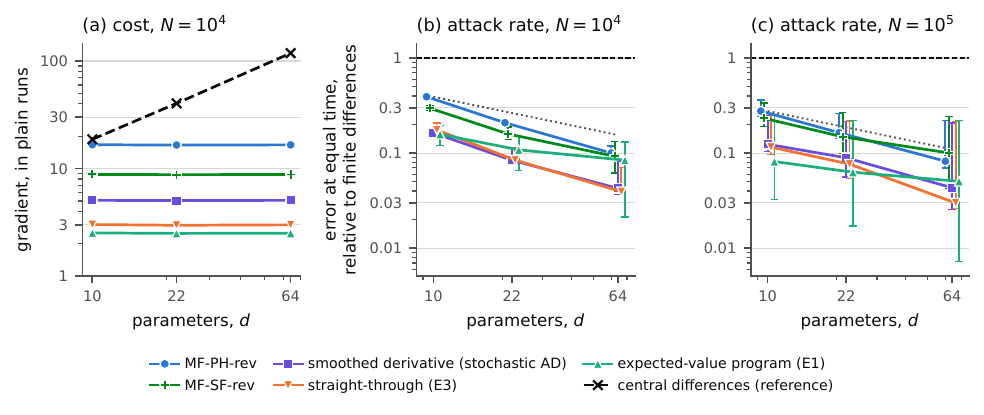}
\caption{The epidemic at $\Rz = 2.5$ with the contact reduction on 9, 21 and 63 segments ($d$ parameters
with $\log\gamma$), at $10^4$ agents (the main setting) and $10^5$. (a) The cost of one gradient of the attack
rate at $10^4$ agents, in plain runs. (b), (c) The error on the attack rate that each estimator reaches in the
time of one finite-difference gradient, relative to that of the central differences~\eqref{eq:equaltime}, with
95\% intervals, at $10^4$ and $10^5$ agents; the points of a $d$ are spread horizontally to keep the
intervals apart. The dotted line falls as $d^{-1/2}$ from MF-PH-rev's value at $d = 10$ in its panel: the
gain of a fixed cost against $2d$ plain runs if the noise of each component of the gradient did not depend
on $d$.}
\label{fig:sir-scaling}
\end{figure}

To measure what a fixed cost gives, we drew the main setting again with the contact reduction on
21 and 63 segments of the horizon instead of nine, so that $d = 22$
and $64$, on the same 500 batches of populations and each with its own step sweep, and
the same two reductions at $10^5$ agents, on the 100 batches of the setting with
$\Rz = 2.5$ there (Figure~\ref{fig:sir-scaling}; every estimator and observable in
\supptab{tab:sir-scan}). At $10^4$ agents MF-PH-rev agrees with the reference on the three observables at
every $d$ and its gradient takes 16.5--16.7 plain
runs, where the central differences take 118.5 (the measured time of their 128 simulations) at $d = 64$. MF-PH-rev's error at equal time on the attack rate falls from 0.39 of theirs at $d = 10$ to 0.100 (0.096--0.119), by a factor of 3.9: more than
the $d^{-1/2}$ of the dotted line in the figure would give, even at the ends of the 95\% intervals.
Of the factor of 3.9 the computing time gives 2.5 and the
variances 1.55: as the segments narrow, the estimator's variance summed over all
parameters falls to 0.46 of its value, while that of the differences rises to 1.10. The fixed cost alone, with the noise as at ten parameters, would give
0.16 at $d = 64$. At $d = 64$ the subtraction leaves it no bias, so the central differences need
100 (70--108) times its computing time
for the same error (Section~\ref{sec:reference}), against differences with $h = 0.05$, the largest
step that the sweep offered (\supp{app:reference}). The smoothed derivative's error falls as well and stays below MF-PH-rev's at every $d$, its intervals apart from MF-PH-rev's. On the overflow MF-SF-rev, straight-through and the expected-value program are biased at every
$d$.

At $10^5$ agents MF-PH-rev agrees with the reference on the attack rate and on $\Phi_2$ at every $d$,
and on the overflow it is unresolved at every $d$, as are the other estimators of \supptab{tab:sir-scan}
except the expected-value program, which is biased. MF-PH-rev's error at equal time on the attack rate
falls from 0.28 to 0.08
(0.07--0.22), by a factor of
3.4, and on the overflow by a factor of 2.6, the
intervals at the two ends apart. On 100 batches the intervals do not separate this fall
from the $d^{-1/2}$ of the dotted line, nor, on the attack rate, the
smoothed derivative from MF-PH-rev.

\section{Discussion}\label{sec:discussion}

\subsection{What each simulator tests}

The two simulators test different parts of the estimator, which is why we report both. On the collider
the events' part of the peak luminosity's gradient is nearly all direct: the test is the own-event term
on a threshold observable, with the conditioning that makes the threshold differentiable, in a code with
a mesh, a field solve and an emission law that depends on the local field, while the part of the
coupling term that acts through the fields stays under one per cent of the gradient. On the epidemic
nothing but the events depends on the parameters, and most of the gradient is coupling term, which for the attack rate and the overflow is all feedback through the field. An implementation that had one of the two parts wrong could pass one of the
two tests, but not both. Each simulator also required rules of its own (Section~\ref{sec:rules}):
the collider the conditioned tally and a push that resolves the particles that have radiated most of
their energy; the epidemic the weight for a kink in a count, the two-sided rule and the absorption rule.

\subsection{Which gradient to use}

The measurements support the following, for simulations of this class and of this size.
\begin{itemize}
\item \emph{Few parameters.} Central differences on common random numbers, with a quiet start where the
      simulator allows one, are the method to beat: per gradient they are the cheaper method below six to
      eight parameters on the collider (17 on the finer mesh) and below 4.7--9.2 on the epidemic
      (Sections~\ref{sec:cost} and~\ref{sec:sir-cost}).
\item \emph{An observable that the events hardly move.} For the total luminosity automatic
      differentiation with the events held is enough at the designs up to 1\,TeV (Section~\ref{sec:accuracy}).
\item \emph{An observable with a threshold or a kink.} Here the simple programs fail: on the
      collider's peak luminosity the fixed-event derivative, the expected-value program, and the smoothed
      derivative and straight-through as applied here; on the epidemic's overflow the expected-value
      program at every setting and straight-through at every setting with fewer than $10^5$ agents. On the
      first the estimator agrees with the reference at every design, in its phantom form and in its score
      form, and is the gradient of fixed cost to use there. On the second neither the smoothed derivative nor
      MF-PH-rev is found biased at any setting, though most of their comparisons with the reference are
      unresolved (Section~\ref{sec:sir-accuracy}).
\item \emph{Phantoms or the score function.} The two forms carry the same coupling term. Where its
  dynamic part is small, as on the collider, below 1\% of the norm, the score form agrees with the
  reference as the phantom form does, on the thresholded peak luminosity too, and is about a fifth
  cheaper (Sections~\ref{sec:accuracy}, \ref{sec:cost} and~\ref{sec:anatomy}). Where the others'
  response to an event need not be linear, near the epidemic's threshold and on its kinked overflow, the
  phantom form with the two-sided rule is the better of the two forms: on the overflow the score form is
  biased at five of eight settings and the phantom form at none, though mostly unresolved
  (\supptab{tab:sir-overflow}), and near the threshold, on the overflow and on $\Phi_2$, the score form
  and the unit-weight rule are biased in nearly opposite directions, taking the others' response mostly
  from opposite ends of an event, which the two-sided rule weights alike (Section~\ref{sec:sir-side}).
\item \emph{Large populations away from a critical point.} On the epidemic the smoothed derivative of
      stochastic automatic differentiation agrees with the reference as the estimator does, at a smaller
      error at equal time, and for the attack rate the expected-value program is adequate and cheaper
      still (Sections~\ref{sec:sir-accuracy} and~\ref{sec:sir-cost}). The estimator's use there is as a second gradient that rests on
      a different approximation.
\item \emph{Near a critical point, and small populations.} On the attack rate the smoothed derivative with the
      absorption rule agreed with the reference in all of our runs near the epidemic threshold and at $10^3$
      agents (Sections~\ref{sec:sir-near} and~\ref{sec:sir-small}); finite differences are the gradient to
      check it against.
\item \emph{Many parameters.} A gradient of fixed cost gains computing time on finite differences as
      parameters are added: with the most parameters drawn the estimator reaches their accuracy in a
      fraction of their time on the collider's peak luminosity and on the epidemic
      (Sections~\ref{sec:collider-scaling} and~\ref{sec:sir-scaling}).
      Which gradient of fixed cost to use follows from the bullets above.
\end{itemize}

\subsection{Limitations}\label{sec:evidence}

We have no bound on the estimator's error at finite $N$, and no rate: the bias of
2.06\% near the epidemic threshold at $10^4$ agents is not seen at $10^5$, and two
sizes do not make a rate. The theoretical results of Section~\ref{sec:related} do not cover simulations of this class. A bound would say in advance where the first-order account of the others' response fails. The evidence is empirical, at the settings of Tables~\ref{tab:designs}
and~\ref{tab:sir-settings}, and agreement means agreement within the margin of Section~\ref{sec:reference}.

Where the estimator falls short is measured. Near the epidemic threshold the bias comes from the rule for
absorbed populations, without which the estimator is off by a resolved amount on the other side over 250
steps and diverges at $10^3$ agents; where the rule was not ablated its effect was not measured
(Section~\ref{sec:sir-near}). At $10^3$ agents the estimate is heavy-tailed
(Section~\ref{sec:sir-small}). On a kinked observable its comparison with the reference is mostly
unresolved, the score form is biased at five of the eight settings, and the phantom form differs from the
smoothed derivative by a resolved amount, about the size of what the latter loses in populations exactly at
their capacity (Section~\ref{sec:sir-accuracy}). At ten parameters it is on a par with finite differences at equal time on the peak luminosity and behind them on the finer mesh, where a gradient costs 33.8 plain runs instead of 12.9--15.4 (Table~\ref{tab:cost}), and on
the total luminosity it brings no gain at any number of parameters (Sections~\ref{sec:cost}
and~\ref{sec:collider-scaling}). In both scans the parameters were added by cutting one into pieces, a bunch's charge into slices and the epidemic's contact reduction into more segments; in both, part of
the fall of the estimator's error at equal time comes from that, already from 10 to 22 parameters
(Sections~\ref{sec:sir-scaling} and~\suppnum{app:scan}), and parameters that are not pieces of one were not scanned.

\section{Conclusion}\label{sec:conclusion}

We have given a reverse-mode estimator for particle simulations with discrete random events and a shared
field: a phantom for each particle's own events, and a coupling term for the events' effect on the other particles through the field, organized around two primitives that a simulator calls. On a beam--beam code it gives
the gradient of the conditioned peak luminosity to the accuracy of finite differences at seven published
designs, where automatic differentiation with the events held, the expected-value program, and the
smoothed derivative and straight-through applied to each emission of the unmodified program are biased.
On an agent-based epidemic, where the coupling term is most of the gradient, it agrees with finite differences on the attack rate at $10^4$ and $10^5$ agents except near the threshold at $10^4$. Against finite differences its advantage is computing time: its cost does not
grow with the number of parameters, and in both scans its error at equal time relative to theirs falls
as parameters are added, so that with the most parameters drawn it reaches their accuracy in a fraction
of their computing time. Section~\ref{sec:discussion} says which gradient to use where,
and where the estimator falls short.

Two questions are open. The first is a treatment of absorbed
populations that serves the estimator both near the threshold and at small populations. The second is
the collider with parameters that are not pieces of one, such as the magnets of a chain of optics ahead
of the collision, where a cost that stays fixed as parameters are added, as it did in both scans, would
pay most.

\appendix
\section{List of symbols}\label{sec:symbols}
\setcounter{table}{0}   %
\renewcommand{\theHtable}{appendix.\Alph{section}.\arabic{table}}   %

Tables~\ref{tab:symbols-setting} to~\ref{tab:symbols-rules} list the symbols of the method, Sections~\ref{sec:setting} and~\ref{sec:method}, each with the section, or in parentheses the equation, in which it is defined. \supp{app:symbols} of the supplement lists those of the two applications, Sections~\ref{sec:collider} and~\ref{sec:epidemic}, which use the symbols of their fields, so that a letter can have a different meaning there.

\begingroup\small
\begin{longtable}{@{}l p{0.58\textwidth} l@{}}
\caption{The symbols of Section~\ref{sec:setting}: the class of simulations, the exact derivative and the baselines.}\label{tab:symbols-setting}\\
\toprule
Symbol & Meaning & Defined in \\
\midrule
\endfirsthead
\multicolumn{3}{@{}l}{Table~\thetable\ (continued)} \\
\toprule
Symbol & Meaning & Defined in \\
\midrule
\endhead
\bottomrule
\endlastfoot
$N$ & number of particles & \ref{sec:setting} \\
$s_i^t$ & state of particle $i$ at step $t$ & \ref{sec:setting} \\
$t,\ T$ & step, $t = 0, \dots, T-1$, and the number of steps & \ref{sec:setting} \\
$\mathrm{dep}(s)$ & deposit of a state & \eqref{eq:density} \\
$w_i$ & weight of particle $i$'s deposit & \eqref{eq:density} \\
$\rho^t$ & density: the weighted sum of the deposits & \eqref{eq:density} \\
$\Phi^t,\ \mathcal{G}$ & field, $\Phi^t = \mathcal{G}[\rho^t]$, and the field map & \ref{sec:setting} \\
$\theta \in \mathbb{R}^d$ & design, with its $d$ parameters & \ref{sec:setting} \\
$p_i^t,\ b_i^t$ & probability of an event, and its outcome: 1 if the event occurs & \eqref{eq:step} \\
$\mathbf{1}[\cdot]$ & 1 if its condition holds, 0 otherwise & \eqref{eq:bernoulli} \\
$U_i^t,\ V_i^t$ & random numbers: $U$ decides the event, $V$ enters the jump & \eqref{eq:step} \\
$\mathrm{move},\ \mathrm{jump}$ & update without and with the event & \eqref{eq:step} \\
$F$ & observable: a sum of readings, or a function of such sums over a population & \eqref{eq:observable} \\
$r(s_i^t, \rho^t)$ & reading of a particle & \eqref{eq:observable} \\
$\mathbb{E}[\cdot]$ & expectation over the initial particles and all the random numbers & \ref{sec:setting} \\
$\nabla_\theta,\ \partial_\theta$ & gradient; derivative along one direction & \ref{sec:setting} \\
$\partial_\theta F|_b$ & fixed-event derivative: every event held at its sampled outcome & \eqref{eq:exact} \\
$F^{(i,t) \to 1},\ F^{(i,t) \to 0}$ & observable with event $(i, t)$ forced to occur, and forced not to, the rest of the run simulated again & \eqref{eq:exact} \\
E1, E2, E3 & the expected-value program, the fixed-event derivative, straight-through & \ref{sec:setting} \\
$h,\ e_j$ & step of the central differences, and the unit vector of parameter $j$ & \ref{sec:setting} \\
\end{longtable}
\endgroup

\begingroup\small
\begin{longtable}{@{}l p{0.58\textwidth} l@{}}
\caption{The symbols of Sections~\ref{sec:split} and~\ref{sec:surrogate}: the mean-field split and the surrogate program.}\label{tab:symbols-method}\\
\toprule
Symbol & Meaning & Defined in \\
\midrule
\endfirsthead
\multicolumn{3}{@{}l}{Table~\thetable\ (continued)} \\
\toprule
Symbol & Meaning & Defined in \\
\midrule
\endhead
\bottomrule
\endlastfoot
$e = (i, t),\ e'$ & an event, and a later event of any particle & \ref{sec:split} \\
$\Delta_e F$ & bracket of event $e$ in \eqref{eq:exact}, $F^{e \to 1} - F^{e \to 0}$ & \ref{sec:split} \\
$\Delta_e R$ & own-event term: the difference of the particle's readings between its two paths, in the realized fields & \ref{sec:split} \\
$d_e^\tau$ & difference of the particle's weighted deposits between its two paths at a later step $\tau$ & \ref{sec:split} \\
$\mathcal{S}(\theta)$ & surrogate program: its value is the simulated $F$, its gradient the estimate & \ref{sec:surrogate} \\
$\mathrm{sg}[\cdot]$ & stop-gradient: returns its argument and has no derivative & \ref{sec:surrogate} \\
$c,\ c_i^t$ & weight of an inverted event; $c_i^t$ that of the candidate that particle $i$ holds at step $t$ & \ref{sec:surrogate} \\
$Q,\ Q_i^t$ & number of a particle's candidates so far: the kept one's importance factor & \ref{sec:surrogate} \\
$k$ & phantoms per particle & \ref{sec:surrogate} \\
$\tilde s_i^t$ & phantom of particle $i$ & \eqref{eq:aug} \\
$\tilde e_i^t,\ p(\tilde e_i^t)$ & the candidate that particle $i$ holds at step $t$, the event that its phantom inverts, and the probability of that event & \eqref{eq:aug} \\
$\hat{\mathcal{E}}^t$ & density of the coupling term, zero in value & \eqref{eq:aug} \\
$\hat\rho^t$ & augmented density & \eqref{eq:aug} \\
$\Delta R_i$ & the phantom's readings less the particle's, from the inverted event to the end of the run & \eqref{eq:surrogate} \\
MF-PH-rev & the estimator: mean field, phantoms, reverse mode & \ref{sec:surrogate} \\
MF-SF-rev & its score form: mean field, score function, reverse mode & \ref{sec:surrogate} \\
$\ell_i^t,\ L_i^t$ & log-probability of a sampled outcome, and its sum over the earlier steps & \ref{sec:surrogate} \\
$G_i^t,\ \bar G_{-i}^t$ & sum of particle $i$'s readings after step $t$, and its mean over the other particles & \eqref{eq:score} \\
$\overline{\mathrm{dep}}_{-i}^{\,t}$ & mean deposit of the other particles at step $t$ & \eqref{eq:score} \\
$\hat{\mathcal{E}}_{\mathrm{SF}}^t$ & density of the score form's coupling term & \eqref{eq:score} \\
\end{longtable}
\endgroup

\begingroup\small
\begin{longtable}{@{}l p{0.58\textwidth} l@{}}
\caption{The symbols of Sections~\ref{sec:rules} and~\ref{sec:reference}: the rules, the reference and the statistics.}\label{tab:symbols-rules}\\
\toprule
Symbol & Meaning & Defined in \\
\midrule
\endfirsthead
\multicolumn{3}{@{}l}{Table~\thetable\ (continued)} \\
\toprule
Symbol & Meaning & Defined in \\
\midrule
\endhead
\bottomrule
\endlastfoot
$A,\ (A - \kappa)_+$ & a population's mean of per-particle readings, and its excess over $\kappa$, $\max(A - \kappa, 0)$ & \ref{sec:rules} \\
$r_i,\ n_{-i}$ & particle $i$'s reading, 0 or 1, and the others' count & \ref{sec:rules} \\
$\lambda$ & side of an inverted event: $\lambda = 1 - p$ is the unit-weight rule, and the two-sided rule is the mean of the one-sided programs $\lambda = 1$ and $\lambda = 0$ & \eqref{eq:side} \\
$S$ & number of seeds & \ref{sec:reference} \\
$m_j,\ s_j$ & mean paired difference to the reference on component $j$, and its standard error & \ref{sec:reference} \\
$t_{S-1}$ & 97.5\% Student quantile with $S - 1$ degrees of freedom & \ref{sec:reference} \\
$C,\ C_{\mathrm{fd}}$ & seconds of one draw of an estimator and of the central differences & \eqref{eq:equaltime} \\
$v_j,\ v_j^{\mathrm{fd}}$ & their variances of one draw over the seeds, on component $j$ & \eqref{eq:equaltime} \\
\end{longtable}
\endgroup

\section*{CRediT authorship contribution statement}
\textbf{Yi\u{g}itali Karaca:} Conceptualization, Methodology, Software, Validation, Formal analysis,
Investigation, Data curation, Visualization, Writing -- original draft, Writing -- review \& editing.

\section*{Declaration of competing interest}
The author declares no known competing financial interests or personal relationships that could have
appeared to influence the work reported in this paper.

\section*{Acknowledgements}
The author thanks Burak Da\u{g}l\i{} for his help in developing AloHEPy, the beam--beam simulator used in
this work, and Prof.~Saleh Sultansoy for useful discussions, guidance and support. The
author also thanks Prof.~Michael C.~Fu for sharing a preprint of the book~\citep{fu1997conditional},
together with its corrections.

\section*{Funding}
This work was supported by the Scientific and Technological Research Council of T\"urkiye
(T\"UB\.{I}TAK) under grant number 125F120.

\section*{Declaration of generative AI and AI-assisted technologies in the manuscript preparation process}
During preparation of this work, the author used Claude (Anthropic; Claude Opus 5.5, Claude Fable 5.1 and Claude Fable 5.2) to assist with experiment scripting and analysis, and drafting and editing the manuscript, writing portions of the code where manual troubleshooting was insufficient, and setting up scripts to run competing baselines under shared configuration settings. Scripts generated all numbers, tables, and figures directly from run records. After using these tools, the author reviewed and edited the content as needed and takes full responsibility for the published article.

\bibliographystyle{elsarticle-num-names}
\bibliography{references}

\end{document}


\begin{frontmatter}
\title{Supplementary Material for: Reverse-mode gradients of particle simulations with discrete random events and a
shared field: beam--beam collisions and an agent-based epidemic}
\author{Yi\u{g}itali Karaca}
\address{TOBB University of Economics and Technology, Ankara, T\"urkiye}
\end{frontmatter}

\noindent Section, equation, table and figure numbers without the prefix S refer to the article.

\section{The two primitives}\label{app:primitives}

\paragraph{The emission object} At every step of~\textup{(3)}, which on the collider is every
emission sub-step, the simulator hands the event probabilities $p_i^t$, as differentiable quantities,
the step's uniform numbers and, optionally, a mask of the particles that can have an event to the
object's \emph{emission call}. The call returns the events $b_i^t$ and, for the phantoms, a mask of
those that restart at this step. It keeps for every particle the number of candidates so far, the
weight and the probability of the kept one, and the accumulated reading difference of its phantom, and
it decides the replacement of the kept candidate. A second method gives the phantoms' events of the
step: the inverted event where a phantom restarts, and otherwise the comparison of the particle's
uniform number with the phantom's own probability, so that the two paths stay as close as their
probabilities allow. A third takes the step's readings of the particles and of the phantoms. At the end
the object returns the sum in~\textup{(8)}. Set for MF-SF-rev, the same object accumulates the
log-probabilities instead, and without a setting it only draws the events.

\paragraph{One step} With the two primitives, a step of the surrogate program is the following. On the
collider items 1 and 2 are done once per step and items 3 to 5 in every emission sub-step; half of the
sub-steps run before the step's readings and its kick, half after them.
\begin{enumerate}
\item Deposit the particles and add the field wrapper's term: $\hat\rho^t = \rho^t + \Ehat^t$.
\item Compute the field and the step's readings from $\hat\rho^t$; hand the readings of the particles
      and of the phantoms, both against the realized density, to the emission object.
\item Compute the event probabilities $p_i^t$ in the field of $\hat\rho^t$.
\item Make the emission call: it returns the events $b_i^t$ and the mask of the phantoms that restart.
\item Restart those phantoms from the particles' states with the event inverted; advance the other
      phantoms in the realized field, without derivatives, with the particles' random numbers and with their
      events from the emission object's second method.
\item Advance the particles: $\mathrm{jump}$ where $b_i^t = 1$, $\mathrm{move}$ elsewhere.
\end{enumerate}
After the last step the surrogate is the observable on the augmented densities plus the emission
object's sum, and one backward pass gives the gradient.

\paragraph{The two simulators} The two simulators are joined to the primitives in different ways. In
the epidemic simulator one step function serves the two estimators and the ablations of the coupling term, and
selects among them by the setting of the emission object; the plain program, the central differences and
the baselines that differentiate the unmodified simulation use a second one, which gives the same
populations. The beam--beam
simulator's step has hooks, for the events, for the densities before the field computation and for the
densities of the luminosity count, and a separate module attaches the primitives to them, with one
class for each estimator; the advance of the phantoms is a routine of the simulator. In both, the
baseline of the readings' sum in~\textup{(9)} is accumulated beside the primitives and not inside
them, while the baseline of the deposit is part of the primitive.

\section{The beam--beam simulator against published values}\label{app:sim}

\paragraph{The scheme} The simulator steps the two bunches through each other on a grid of longitudinal
cells, each with its own transverse mesh sized to the beams' nominal envelopes at that cell. The bunches
are Gaussian and cut at four standard deviations; the grid covers four bunch lengths on either side, and
each mesh four local standard deviations on either side and one cell more. In every
step it deposits each bunch's macro-particles on the mesh (cloud-in-cell), solves for each bunch's
transverse field with an integrated Green's function and open boundaries, lets each bunch's particles
read the \emph{other} bunch's field, counts the step's luminosity from the overlap of the two densities,
kicks the particles in inverse proportion to their current energy (their rigidity), and lets them drift
(a leapfrog, second order in the step). The number of emission sub-steps per step is fixed by the
published parameter set, so that at most about 0.03 photons are expected per sub-step (the largest
emission probability met in the gradient runs was 0.014--0.033, depending on the design).

\paragraph{Against published values} Table~\ref{tab:sim} compares the simulator with GUINEA-PIG values published for five of the designs.
These runs are larger than the gradient runs: $3 \cdot 10^6$ macro-particles per bunch on $128$
longitudinal by $64 \times 128$ transverse cells, from the quiet start of the gradient runs. The photon
number, the energy loss and the peak fraction are 2--13\% below the published values. The enhancement
factor is at most 3\% above the published one for the \Ccube\ and CLIC designs and 9--11\% below it for
the two ILC designs. The runs of the table have the vertical waist (the focal point) at the interaction
point; the ILC design foresees it ahead of the interaction point, which these runs do not include, and
we do not attribute the difference at the ILC designs here. GUINEA-PIG run by us on the same parameters but without the
beams' energy spread, which at a coarser time step moves its peak fraction by at most 0.003
($10^6$ macro-particles, its time step converged, from a random start,
its default) agrees with the simulator on the peak fraction to within 0.003--0.006 and stands
0.02--0.06 below the published peak fractions as well: that difference lies in the configuration of the
published runs, not in the simulator. Against GUINEA-PIG the simulator radiates 1--4\% fewer photons
and loses 2--8\% less energy. The simulator spreads each node's charge uniformly over its cell, which
leaves the horizontal field of a flat beam too weak; with the charge
joined linearly between the nodes the two codes agree on both to within one per cent. From a random start the simulator's enhancement factor
is 2.3\% lower at ILC 250 and within 0.3\% elsewhere. At the size of the gradient runs the horizontal
field
is less well resolved: there the energy loss is 6--12\% and the enhancement factor 4--11\% below the
values of Table~\ref{tab:sim} (Table~1), and at \Ccube\ 250 the photon number and the
energy loss are 4\% and 7\% below those of a mesh with twice the resolution in every direction.

\begin{table}[htbp]
\centering
\caption{The simulator (first number) against GUINEA-PIG values published by
\citet{ntounis2024luminosity} (second number): photons per particle, energy loss, luminosity
enhancement and peak fraction.}
\label{tab:sim}
\small
\begin{tabular}{lcccc}
\toprule
 & $n_\gamma$ & $\dB$ [\%] & $H_D$ & $\Lpk/\Ltot$ \\
\midrule
ILC 250     & 1.92 / 2.1 & 2.6 / 3.0 & 2.37 / 2.6 & 0.686 / 0.74 \\
ILC 500     & 1.86 / 1.9 & 4.3 / 4.5 & 2.14 / 2.4 & 0.608 / 0.64 \\
CLIC 380    & 1.46 / 1.5 & 6.6 / 6.9 & 1.80 / 1.8 & 0.571 / 0.59 \\
\Ccube\ 250 & 1.31 / 1.4 & 3.2 / 3.3 & 1.83 / 1.8 & 0.694 / 0.73 \\
\Ccube\ 550 & 1.81 / 1.9 & 9.2 / 9.6 & 1.86 / 1.8 & 0.492 / 0.52 \\
\bottomrule
\end{tabular}
\end{table}

For CLIC 3000 the parameter set of \citet{schulte2017beambeam} quotes a spot of $40 \times 1$\,nm, normalized emittances of 660 and 20\,nm, 2.1 photons per particle and photons of 13\% of the beam
energy on average. We derive the focusing ($\beta^* = 7.12$ and $0.147$\,mm) from the quoted spot and
emittances; the simulation gives 2.2 photons per particle and an energy loss of 30\%.

\section{Implementation notes for the beam--beam code}\label{app:impl}

\paragraph{The mean of two one-sided tallies} In~\textup{(14)} each one-sided tally is
differentiable in the energies of its own bunch, through the conditioned weights, while the opposing
bunch enters through energy bins whose index is a step function of its energies. The derivative of
either tally therefore carries the geometry and \emph{its own} bunch's energy dependence only. The
derivative of the peak luminosity is the average of the two tallies' geometric parts plus the
\emph{sum} of their energy parts. Averaging the two tallies' derivatives instead loses half of each
bunch's energy part, which we measured as a 4--5\% excess of the gradient in a setting without kicks.

\paragraph{Counting each event once} The own-event term and the readout part of the coupling term both
describe an inverted emission's direct effect on the luminosity. With every particle given its full
per-particle luminosity as its reading and $\Ehat$ present in both densities of the overlap, that effect
is counted twice. The symmetric form of Section~5.2, half readings and one-sided
counts, is the consistent one; against an inversion of every emission in turn in a prescribed field the
event term of the total luminosity is then reproduced to nine digits.

\paragraph{Checks of the parts} Before the experiments each part was set against an independent
computation: the fixed-event part against central differences with the emissions replayed; the event
term of the total luminosity against the inversion of every emission in a prescribed field; every
estimator against central differences in settings where a part must vanish (without kicks an emission
moves no particle, and the dynamic part vanishes); and the dynamic part against the coupled re-simulation of
Section~\ref{app:dynamic}.

\paragraph{The smoothed derivative and straight-through} Both rules act on the emission event of every
sub-step: the sampled outcome $b$ keeps its value and receives the derivative $w\,\partial p$, with $w$ the
smoothed weight $\tfrac12[(1-b)/(1-p) + b/p]$ or one, through $b + w\,(p - \bar p)$ with $\bar p$ the
probability without its derivative ($\sg\,p$ in Section~4.2). Nothing else in the program changes: the photon's energy, the kick and
the later emission probabilities receive the derivative through $b$ as they would through any other value, and
the choices that the tally makes by the sampled outcome, of each particle's last photon and of whether it has
radiated, pass none. With the weight set to zero the rules return the fixed-event derivative exactly, and with
the computation checkpointed or not they return the same gradient. The rules were drawn on the stored seeds of
the records, after the simulation of a stored seed had been drawn again at CLIC 3000 and at \Ccube\ 250: the
plain run gave the stored luminosity to the last digit, and the fixed-event derivative the stored gradient to
rounding error.

\section{The reference}\label{app:reference}

\paragraph{The quiet start} Against a random start, with independent pseudo-random draws, the quiet start
raises the luminosity at the size of the gradient runs by 0.07--1.75\%, the most at ILC 250, and leaves the central differences 3.3--17.9 times less noisy on the
total luminosity and 1.1--4.2 times on the peak.

\paragraph{The step on the collider} For each design the central differences were drawn at
$h \in \{0.005, 0.01, 0.02, 0.05, 0.1\}$ on a separate set of seeds (10 at \Ccube\ 250 and CLIC 3000,
5 elsewhere). For a step $b$ and the next smaller step $a$, the truncation error of $b$ is estimated
from the paired differences as $(g_b - g_a)/(1 - (a/b)^2)$, which is Richardson's estimate for an error
proportional to $h^2$. A step is rejected when, on some parameter, that estimate exceeds 1\% of the
gradient's norm and is resolved at the 95\% level with the ten parameters tested together. The largest
step not rejected is used. At every design this was $h = 0.1$; at CLIC 3000, for example, the gradients
at $h = 0.05$ and $0.1$ agree within 0.12\% of the norm on every parameter of the peak luminosity,
while at $h = 0.005$ the reference's standard error over ten seeds is 1\% of the norm against 0.2\% at
$h = 0.1$. Drawn again at twice that step on ten seeds of every design, the truncation error of $h = 0.1$
on the peak luminosity is about 0.1\% of the norm at most. That is Richardson's estimate; on a single beam's
focusing and emittances, where the differences settle more slowly than $h^2$ (Section~\ref{app:total}),
an error of first order would be 0.2\% at most by the same two draws.

The grid stopped at 0.1, so that the rule could not choose a larger step. At ILC~250 a second sweep on
12 seeds, five of them the first sweep's, offered 0.2, and the rule accepted it for all three tallies. On the
plain runs' tally of the peak luminosity, against whose differences Table~4 compares, the
error per gradient there is 0.81\% of the norm at $h = 0.1$ and
0.70\% at 0.2, of which 0.37\,$\pm$\,0.23\%
is truncation; on the total luminosity, which the quiet start makes nearly noiseless, it is
0.30\% at 0.1 and 1.05\% at 0.2. Table~\ref{tab:step02}
gives the plain runs' differences at 0.2 on the first ten seeds of every design, drawn with the records'
code, and Table~4's ratios against them. The truncation at 0.2 is Richardson's estimate
against 0.1, $\tfrac{4}{3}(g_{0.2} - g_{0.1})$, its square less its sampling variance, per parameter and floored at zero; the
step is the same for every parameter.

\begin{table}[htbp]
\centering
\caption{The step behind Table~4: the plain runs' central differences of the peak
luminosity on the first ten seeds of each design. Their error per gradient, in \% of the norm of their
mean: at $h = 0.1$ their noise; at $h = 0.2$ their noise, their truncation and the two together. Then
the error at 0.1 over that at 0.2, with its 95\% jackknife interval, and the errors at equal time of
Table~4 against the differences at 0.1 (the table's) and at 0.2 (the table's times that
factor).}
\label{tab:step02}
\small
\setlength{\tabcolsep}{4pt}
\fitwidth{%
\begin{tabular}{lrrrrrlrrrr}
\toprule
 & $h = 0.1$ & \multicolumn{3}{c}{$h = 0.2$} & \multicolumn{2}{c}{0.1 over 0.2}
 & \multicolumn{2}{c}{MF-PH-rev} & \multicolumn{2}{c}{MF-SF-rev} \\
\cmidrule(lr){2-2}\cmidrule(lr){3-5}\cmidrule(lr){6-7}\cmidrule(lr){8-9}\cmidrule(lr){10-11}
 & noise & noise & trunc. & error & & & 0.1 & 0.2 & 0.1 & 0.2 \\
\midrule
ILC 250 & 0.80 & 0.56 & 0.31 & 0.64 & 1.24 & [0.95, 1.61] & 1.16 & 1.44 & 1.33 & 1.65 \\
\Ccube\ 250 & 0.75 & 0.48 & 0.03 & 0.48 & 1.56 & [1.24, 1.97] & 0.65 & 1.01 & 0.90 & 1.41 \\
ILC 500 & 1.11 & 0.77 & 0.55 & 0.94 & 1.18 & [0.98, 1.41] & 0.77 & 0.91 & 0.90 & 1.06 \\
CLIC 380 & 0.82 & 0.73 & 0.31 & 0.80 & 1.02 & [0.79, 1.33] & 0.79 & 0.81 & 0.61 & 0.62 \\
\Ccube\ 550 & 1.41 & 0.93 & 0.12 & 0.94 & 1.49 & [1.23, 1.81] & 0.46 & 0.68 & 0.53 & 0.80 \\
ILC 1000 & 1.58 & 1.09 & 0.48 & 1.19 & 1.33 & [0.96, 1.84] & 0.71 & 0.94 & 0.78 & 1.03 \\
CLIC 3000 & 1.54 & 1.26 & 0.37 & 1.32 & 1.17 & [0.98, 1.40] & 0.55 & 0.65 & 0.47 & 0.55 \\
\Ccube\ 250, finer mesh & 0.44 & 0.27 & 0.14 & 0.30 & 1.48 & [1.10, 1.99] & 1.25 & 1.84 & 1.36 & 2.01 \\
\bottomrule
\end{tabular}}
\end{table}

Table~4 compares the estimators with the plain runs' differences. The reference of
Section~5.4 differences the conditioned tally instead, in twenty runs that take
72--88\,s together and whose differences are 18--30\% less noisy; against it the estimator's error at equal time would be 0.48--1.31,
but the conditioned tally is what the estimator needs, not what finite differences need.

\paragraph{The step on the epidemic} The same rule chose the step of the attack rate and of $\Phi_2$
among $h \in \{0.00625, 0.0125, 0.025, 0.05\}$ on separate batches; a step that would take the
reproduction number of a perturbed design across one is not admitted. It accepted $h = 0.05$, the largest step
offered, for the attack rate at every setting and for $\Phi_2$ away from the threshold. Near the threshold it
took smaller steps for $\Phi_2$, $0.025$ at $10^5$ agents and over 250 steps, and
$0.0125$ at $10^4$ agents, where the sweep did not decide and the step was not confirmed
(Section~6.2). One step, the smaller of the two, serves both observables of a setting. Near
the threshold the differences of the attack rate are therefore noisier than at their own step,
2.2 times at $10^4$ agents, 1.5 times at $10^5$ and
1.6 times over 250 steps, and the errors at equal time there are smaller by about that
factor. The overflow has its own pair of steps
(Section~6.2); at the main setting it is $0.0125$ and half of that.

\paragraph{The error at equal time and its interval} On the collider the ratio~\textup{(11)} of
Table~4 is taken against the central differences of the plain run's tally and is given
without an interval. On the epidemic it is computed on the batches that hold both the estimator and the
reference, and its interval is the
bias-corrected percentile interval of a paired bootstrap over the batches (2000 resamples), widened
about the estimate: the logarithm of each bound's ratio to the estimate is multiplied by $\big(t_{S-1}/z\,\sqrt{S/(S-1)}\big)^3$, with $t_{S-1}$ and $z$ the 97.5\% Student and normal
quantiles, because a bootstrap of variances is too narrow on a finite number of draws (the factor is 1.05 at $S = 100$ and 1.01 at $S = 500$).

In the epidemic's scan in the number of parameters (Section~6.8) that interval can be too short, its upper end
above all: the mean difference of a resample scatters about the measured one as that does about the true one, so
that one subtraction of the sampling variance leaves the resampled ratios above the estimate, and the bias
correction of the percentiles then moves the interval too low. The intervals of Section~6.8 and Figure~4, and those
at $10^4$ and $10^5$ agents in Figure~\ref{fig:sir-size}, are therefore those of a parametric bootstrap: 40\,000 sets of
$S$ normal batches with the run's mean differences, the variances of the estimator, of the reference and of their
paired difference, parameter by parameter, and the correlations between the parameters that the central differences
of its step sweep show, shrunk to take out the sampling noise of that sweep's batches. Twice the bias's sampling variance is subtracted in each set, and the 2.5\% and 97.5\%
quantiles, without the bias correction, are widened as above.

In the collider's scan in the number of parameters (Section~5.6) the ratio is
taken against the plain runs' differences, as in Table~4, but with the bias's sampling
variance subtracted as on the epidemic, and its interval is a jackknife over the seeds: with $r_{-s}$
the ratio computed without seed $s$, the standard error of $\log r$ is
$\big[\tfrac{S-1}{S}\sum_s (\log r_{-s} - \overline{\log r_{-\cdot}})^2\big]^{1/2}$ and the interval is
$r\,e^{\pm t_{S-1}\,\mathrm{se}}$. Both intervals were tried on synthetic seeds of known ratio: per
parameter a draw of the estimator and of the differences, correlated, Gaussian or with a Student-$t$
scale of four degrees of freedom per seed, one parameter carrying half of the variance. At the
scan's sizes (10 and 30 seeds; 10, 22 and 64 parameters; no bias, or a squared bias of a quarter of the
differences' variance) the jackknife covered the true ratio in
92--97\% of 1000 replications a case and the
widened bootstrap in 73--99\%, the latter
83--84\% with 64 parameters, 30 seeds and the
bias, where the jackknife covered 92\%: with a bias, the scan's intervals at
$d = 64$ may be a little short. At the epidemic's sizes (100 and 500 batches; 10 and 64 parameters; no
bias; ratios near the floor of the subtraction) the widened bootstrap covered
92--99\% in 200 or more replications a case and the
jackknife 88--98\%, which is why each domain keeps its own interval.
With the variances and correlations of the epidemic's scan (30 points, 500 replications each) the widened bootstrap
covered the true ratio in 88--99\% without a bias, but in only 57--96\% with a bias as large as its own sampling
error; the interval used for that scan covered it in 93--99\% and 96--100\%.
The interval of the fall between two values of $d$, a jackknife that leaves the same seed out at both,
was not tried on synthetic seeds, nor were those with the differences' truncation counted
(Sections~\ref{app:total} and~\ref{app:scan}), nor the scan's own reading, in which the bias is taken
against the conditioned tally's differences and the comparison is with the plain runs' (the synthetic
seeds had one set of differences for both).

\section{The smoothed derivative and straight-through on the collider}\label{app:rules}

We applied the two rules to every emission of the unmodified program and drew them on the stored seeds
of every design, after drawing the simulation of a stored seed again at two designs and finding it
unchanged (Section~\ref{app:impl}). Table~\ref{tab:smoothed} gives, at each design, the largest component
of each rule's mean difference to the reference on the peak luminosity, and the share of the events' part
of the gradient that each rule carries.

\paragraph{The total luminosity} On the total luminosity they agree with the
reference at every design, within 0.13--0.69\% of the norm, as the fixed-event
derivative does (within 0.28--1.76\%); on the same seeds, though, they stand closer than the fixed-event derivative to MF-PH-rev's
gradient: within 0.04\% of the norm at the six designs up to 1\,TeV, where the fixed-event
derivative stands 0.15--0.44\% from it, and
0.53--0.55\% at CLIC 3000, where it stands
1.59\%.

\paragraph{The bunch lengths at CLIC 3000} On the two bunch lengths, where the fixed-event derivative's
sign is wrong, the smoothed derivative's components are $-2.3\%$ and $-2.2\%$ of
the norm and straight-through's $-7.4\%$ on both (standard errors at most
0.07\%, the reference's included).

\paragraph{The share of the events' part} How much of the events' part of
the gradient, the gradient less the fixed-event derivative, a rule carries can be read on the same seeds. With
$\bar g$ the rule's mean gradient, $\bar g_{\mathrm{E2}}$ and $\bar g_{\mathrm{PH}}$ those of the fixed-event
derivative and of MF-PH-rev, and $\Delta = \bar g_{\mathrm{PH}} - \bar g_{\mathrm{E2}}$ the events' part as
MF-PH-rev estimates it, the rule's share of it is
\begin{equation}\label{eq:share}
  s = \frac{(\bar g - \bar g_{\mathrm{E2}}) \cdot \Delta}{|\Delta|^2},
\end{equation}
zero for the fixed-event derivative and one for MF-PH-rev. On the total luminosity the smoothed derivative's
share does not differ resolvably from one at the six designs up to 1\,TeV (standard errors
0.011--0.032), and straight-through's is
92--98\%; at CLIC 3000 the two are
133\% and 67\%. On the peak luminosity the two carry
20--91\% of the events' part, straight-through more than the smoothed derivative at every design (Table~\ref{tab:smoothed}).

\paragraph{What the outcome selects} One difference between the two observables is what the sampled outcome selects. In the conditioned
tally~\textup{(14)} it selects each particle's last photon, and whether the particle has radiated at all, and the
selection carries no derivative: a particle's weight depends on its emissions only through its energy and $\Ups$
before its last photon, so that the rules see neither that photon nor, in a particle that has not radiated, any of
its sub-steps, other than through the particle's later path. A phantom of MF-PH-rev has a last photon and a weight
of its own, and carries these changes. The total luminosity makes no selection, yet the rules differ there too, by
far the most at CLIC 3000, where the smoothed derivative's share exceeds one by as much as straight-through's falls
short of it. Both rules are exact where the rest of the program is linear over an event's two outcomes, and the
smoothed derivative also where it is quadratic (Section~3); where their means differ, as on the
peak luminosity at every design and on the total luminosity at CLIC 3000, the program is therefore not linear. Why
the two differ as they do we did not analyse. The conditioned tally is non-linear in an emission's outcome through
the selection, the conditioned weight and the later emissions, and these runs do not separate the part of the
shortfall that the selection causes from the rest. A tally rewritten to express the selection arithmetically in the
outcome would let the rules see it, but it would still not be linear, so it would not guarantee that they are
exact; we did not try one.

\begin{table}[htbp]
\centering
\caption{The smoothed derivative and straight-through (E3) on the collider, applied to each emission of
the unmodified program. Left: the largest component of each rule's mean
difference to central differences on common random numbers for the peak luminosity $\Lpk$, in \% of the norm of
the reference gradient, with its standard error (for the fixed-event derivative, E2, and MF-PH-rev see
Table~3);
$\dagger$: biased. Right: the share~\eqref{eq:share} of the events' part of the gradient that each rule carries, on
$\Lpk$ and on the total luminosity $\Ltot$; zero is E2 and one MF-PH-rev. Over the seeds of
Table~3 the standard errors of $s$ are 0.001--0.005
on $\Lpk$ and 0.003--0.032 on $\Ltot$.}
\label{tab:smoothed}
\small
\setlength{\tabcolsep}{4pt}
\fitwidth{%
\begin{tabular}{lrrrrrr}
\toprule
 & \multicolumn{2}{c}{$\Lpk$, difference} & \multicolumn{2}{c}{share $s$ on $\Lpk$}
 & \multicolumn{2}{c}{share $s$ on $\Ltot$} \\
\cmidrule(lr){2-3}\cmidrule(lr){4-5}\cmidrule(lr){6-7}
 & smoothed & E3 & smoothed & E3 & smoothed & E3 \\
\midrule
ILC 250 & $9.89 \pm 0.09^{\dagger}$ & $8.46 \pm 0.09^{\dagger}$ & 0.31 & 0.41 & 0.99 & 0.97 \\
\Ccube\ 250 & $9.57 \pm 0.03^{\dagger}$ & $8.30 \pm 0.03^{\dagger}$ & 0.20 & 0.31 & 1.00 & 0.97 \\
ILC 500 & $13.16 \pm 0.16^{\dagger}$ & $10.77 \pm 0.15^{\dagger}$ & 0.26 & 0.40 & 1.02 & 0.98 \\
CLIC 380 & $13.70 \pm 0.08^{\dagger}$ & $10.54 \pm 0.05^{\dagger}$ & 0.24 & 0.41 & 0.99 & 0.93 \\
\Ccube\ 550 & $17.26 \pm 0.09^{\dagger}$ & $11.74 \pm 0.09^{\dagger}$ & 0.29 & 0.52 & 0.99 & 0.92 \\
ILC 1000 & $19.34 \pm 0.14^{\dagger}$ & $12.92 \pm 0.13^{\dagger}$ & 0.31 & 0.54 & 0.98 & 0.93 \\
CLIC 3000 & $19.02 \pm 0.05^{\dagger}$ & $3.45 \pm 0.06^{\dagger}$ & 0.46 & 0.91 & 1.33 & 0.67 \\
\bottomrule
\end{tabular}}
\end{table}

\section{The total luminosity}\label{app:total}

Table~\ref{tab:total} is the analogue of Table~3 for the total luminosity. The events'
part of this gradient is at most 0.61\% at the six designs up to 1\,TeV and every estimator agrees with
the reference there; the coupling term carries 0.08--0.23\% of the gradient. The noise is low enough
here to resolve the remaining difference between MF-PH-rev and the reference (the largest $t$-value
is 7--15 at these designs). On the two population components, where it is largest, it is the
reference's truncation error: there the reference exceeds the estimator by 0.13--0.21\% of the norm, and Richardson's estimate
of the truncation of $h = 0.1$ from the step sweep, on separate seeds, is 0.10--0.20\% of the norm on
the same components, with the same sign. At CLIC 3000, with the push sub-cycled
(Section~\ref{app:push}), the events' part is 1.76\%, the coupling term carries 0.87\%, and every
estimator agrees with the reference but the expected-value program, which is biased (2.85\% of the norm). Its gradient
is the same with either push; with one kick and one drift per step it was 0.92\% from the reference:
what moved is the reference, by up to 2.0\% of its norm on the populations, and at half the push's
tolerance by another 0.3\%, where the program is 3.2\% off (twenty seeds).

\begin{table}[htbp]
\centering
\caption{Gradient of the total luminosity $\Ltot$: the largest component of each estimator's mean
difference to the reference, in \% of the norm of the reference gradient, with its standard
error. Seeds as in Table~3. $\dagger$: biased against the reference.}
\label{tab:total}
\small
\fitwidth{%
\begin{tabular}{lrrrr}
\toprule
 & MF-PH-rev & MF-SF-rev & fixed events (E2) & expected value (E1) \\
\midrule
ILC 250 & $0.21 \pm 0.04$ & $0.37 \pm 0.11$ & $0.36 \pm 0.04$ & $0.20 \pm 0.03$ \\
\Ccube\ 250 & $0.13 \pm 0.01$ & $0.16 \pm 0.04$ & $0.28 \pm 0.01$ & $0.20 \pm 0.01$ \\
ILC 500 & $0.13 \pm 0.02$ & $0.15 \pm 0.05$ & $0.32 \pm 0.01$ & $0.18 \pm 0.02$ \\
CLIC 380 & $0.15 \pm 0.01$ & $0.14 \pm 0.05$ & $0.44 \pm 0.01$ & $0.23 \pm 0.01$ \\
\Ccube\ 550 & $0.17 \pm 0.02$ & $0.18 \pm 0.09$ & $0.61 \pm 0.02$ & $0.32 \pm 0.03$ \\
ILC 1000 & $0.15 \pm 0.02$ & $0.11 \pm 0.04$ & $0.58 \pm 0.02$ & $0.23 \pm 0.02$ \\
CLIC 3000 & $0.17 \pm 0.01$ & $0.16 \pm 0.03$ & $1.76 \pm 0.01$ & $2.85 \pm 0.01^{\dagger}$ \\
\bottomrule
\end{tabular}}
\end{table}

At ILC~250 the one-slice rung of the scan of Section~5.6, 30 seeds
with differences at $h = 0.1$ and at 0.2 on the same seeds, takes the remaining difference apart. On the populations
Richardson's truncation of $h = 0.1$ is 0.17\% of the norm, and with it taken out of the
reference MF-PH-rev's difference is unresolved ($|t| \le 1.1$). On the focusing $\beta^*$ and
the emittance $\varepsilon_x$ a difference of 0.06--0.08\% of the norm remains
($|t|$ of 5--9), but there the differences do not settle as $h^2$: on
5 seeds of the step sweep they move by 0.06--0.08\% of the norm
from $h = 0.1$ to 0.05, where an error in $h^2$ would move them by 0.02--0.04\%,
a departure resolved on 3 of the four ($|t|$ of 5.7--10.3, and
2.6 on the fourth), so that the reference is not settled there to better than that
difference. On the rung's thirty seeds, drawn at $h = 0.05$ as well, the three steps give their truncation the
order 1.13 [0.87, 1.45], against 1.88
[1.75, 2.01] on the populations: on $\beta^*$ and $\varepsilon_x$ the differences settle
more slowly than $h^2$, and Richardson's estimate understates their truncation, which favours them in what
follows. The truncation is most of the differences' error on this
tally, 68\% of its square at $h = 0.1$, and the error at equal time of
Section~5.5 charges it to the estimator and not to them. With Richardson's estimate taken out
of the reference and counted in the differences' error, MF-PH-rev's error at equal time on the total
luminosity at ILC~250 is 0.92 [0.81, 1.05] of theirs,
against 2.47 without that correction (both with the bias's sampling variance, and here
the truncation's, taken out). A smaller step trades the truncation for noise: drawn at $h = 0.05$ on the rung's thirty seeds, the
differences' noise per gradient is 0.25\% of the norm against 0.17\% at
0.1, and their truncation, Richardson's estimate against the next step up, 0.07\% against
0.25\%; over the whole gradient their error, truncation included, is
0.26\% of the norm against 0.30\%.
Table~\ref{tab:total-eq} gives the reading at every design on its first ten seeds, with the differences
at $h = 0.2$ of Table~\ref{tab:step02}. At ILC~250 those ten seeds give 1.00
[0.79, 1.27] (0.92 on thirty), and against the differences at 0.05,
1.09 [0.94, 1.27]. At the six other designs
the truncation is 68--91\% of the differences' squared error at 0.1, and counted on
both sides MF-PH-rev's error is 0.47--0.80 of theirs, below one with its interval at
five; at CLIC~3000 the two are on a par, 0.80 [0.54,
1.20]. On the finer mesh at \Ccube\ 250 the truncation is 97\% and the reading
0.37 [0.29, 0.48], and against the differences at 0.05 it is 1.12
[0.90, 1.40].

Drawn again at $h = 0.05$ on the same seeds, the differences' error per gradient, truncation included,
is smaller by a factor 1.23--2.13 than at 0.1 at the six other designs, resolved at
all but CLIC~3000. Against them, the truncation counted on both sides, MF-PH-rev's error at equal time is
0.81--1.11 of theirs at the six other designs and 0.99 [0.85,
1.14] at ILC~250 on its thirty seeds, its interval holding one at every design, the finer
mesh's included: against a step that serves them, the differences are on a par with the estimator on
the total luminosity (Section~5.5). Noise against noise, without either bias, the differences
at $h = 0.1$ are ahead at every design (1.11--1.74).

\begin{table}[htbp]
\centering
\caption{The total luminosity at equal time: MF-PH-rev's error in the time of one gradient by central
differences of the total with $h = 0.1$, relative to theirs. As Section~5.5 reads it, on the
record's seeds, with the bias as measured; the same noise against noise, with neither bias; and on the
first ten seeds with the differences' truncation at 0.1, Richardson's estimate against 0.2, taken out of
the reference and counted in their error, the sampling variances of the bias and of the truncation
subtracted, with its 95\% jackknife interval and that truncation's share of the differences' squared
error. Last three columns: the differences' error at $h = 0.1$ over that at 0.05, drawn on the same seeds
(gain), and MF-PH-rev's error at equal time against the differences at 0.05, their truncation,
Richardson's estimate against 0.1, counted on both sides, with its 95\% jackknife interval.}
\label{tab:total-eq}
\small
\fitwidth{%
\begin{tabular}{lrrrlrrrl}
\toprule
 & as read & noise alone & \multicolumn{2}{c}{truncation counted} & share (\%) & gain & \multicolumn{2}{c}{against $h = 0.05$} \\
\midrule
ILC 250 & 2.96 & 1.74 & 1.00 & [0.79, 1.27] & 73 & 1.19 & 1.09 & [0.94, 1.27] \\
\Ccube\ 250 & 3.30 & 1.32 & 0.61 & [0.52, 0.71] & 91 & 2.13 & 1.11 & [0.94, 1.31] \\
ILC 500 & 2.27 & 1.23 & 0.67 & [0.54, 0.83] & 74 & 1.25 & 0.81 & [0.64, 1.03] \\
CLIC 380 & 3.32 & 1.11 & 0.47 & [0.36, 0.60] & 91 & 2.10 & 0.89 & [0.76, 1.03] \\
\Ccube\ 550 & 3.33 & 1.40 & 0.51 & [0.38, 0.68] & 88 & 1.99 & 0.98 & [0.77, 1.26] \\
ILC 1000 & 2.39 & 1.20 & 0.53 & [0.42, 0.66] & 82 & 1.63 & 0.86 & [0.68, 1.08] \\
CLIC 3000 & 1.91 & 1.17 & 0.80 & [0.54, 1.20] & 68 & 1.23 & 0.99 & [0.77, 1.26] \\
\Ccube\ 250, finer mesh & 6.59 & 2.15 & 0.37 & [0.29, 0.48] & 97 & 3.00 & 1.12 & [0.90, 1.40] \\
\bottomrule
\end{tabular}}
\end{table}

\section{The collider's scan in the number of parameters}\label{app:scan}

The profiles of Section~5.6 nest: groups of four of the 28 slices are the 7, and
on every seed their gradient components add up to those of the 7 to $1 \cdot 10^{-10}$ of the norm.
On its first ten seeds the case $d = 10$ is the record of Section~5.4 drawn again: values
and gradients are the record's to $3 \cdot 10^{-11}$ of the norm, and read as Table~4
reads that record, with its own timings, it gives the table's errors at equal time, 1.16
for MF-PH-rev and 1.33 for MF-SF-rev. Each ratio of that table rests on the seeds of one
design; at ILC~250, where it gives 1.16 on ten seeds, thirty seeds give 0.89
[0.68, 1.16]. The mesh's longitudinal cells are a quarter of the
bunch length; at $K = 7$ every slice is wider than a cell, the narrowest 0.36 bunch lengths wide.

\paragraph{The steps} The central differences were drawn again on the same seeds with a second step, fixed before the draws:
0.2 on the shape parameters and on the charges at $d = 10$, where it serves the differences (their error
per gradient, the truncation included, 0.72\% of the norm against
0.81\% at $h = 0.1$), and 0.4 on the charges at 22 and 64, where a slice's component is smaller, a step too large:
there their truncation is 3.18\% and 1.69\% of the
norm, most of it on each bunch's head slice (90\% and
81\% of its square), where the rule of Section~4.5 would
not take it. A third step, 0.2 on the charges at $d = 22$ and 64,
was drawn after the second steps were read. Against it the estimators' errors at equal time are
1.06 and 1.37 times those with $h = 0.1$, for every
estimator alike, inside the ranges 1.04--1.18 and
1.17--1.45 that the second steps had given for it with a truncation in
$h^2$; on the head slices, where the charges' truncation is resolved, the three steps give that
truncation the order $p = 1.79$ [1.64, 1.96] at
$d = 22$ and 2.51 [2.04, 3.21] at 64, each
resolved from two. Table~\ref{tab:scan-full} gives every column; at every
$d$ the least favourable for every estimator is the last, $h = 0.2$ on every parameter, which
Table~5 gives.

\begin{table}[htbp]
\centering
\caption{Every column of Table~5: the collider with each bunch's charge in $K$ slices as parameters (ILC~250, $d = 8 + 2K$,
30 seeds at each $d$). The seconds of one gradient of $\Lpk$ and their multiple of a plain
run's; the error that each estimator reaches in the time of one gradient by central differences of the
plain run's tally, relative to that of the central differences, the bias's sampling variance subtracted,
with its 95\% jackknife interval: against differences with $h = 0.1$, and with the second steps of the
text (0.2 for the shape parameters; for the charges 0.2 at $d = 10$ and 0.4 at 22 and 64, a step too
large for them), and with $h = 0.2$ on every parameter (at $d = 10$ the second steps; at 22 and 64 the third
step, drawn after the second were read), their truncation counted. $\dagger$: biased against the reference; unmarked: agrees.}
\label{tab:scan-full}
\small
\setlength{\tabcolsep}{4pt}
\fitwidth{%
\begin{tabular}{rlrrrlrlrl}
\toprule
 & & & & \multicolumn{6}{c}{error at equal time} \\
\cmidrule(lr){5-10}
$d$ & & seconds & plain runs & $h = 0.1$ & & second steps & & $h = 0.2$ & \\
\midrule
10 & MF-PH-rev & 35.6 & 13.3 & $0.86$ & [0.65, 1.13] & $0.95$ & [0.70, 1.29] & $0.95$ & [0.70, 1.29] \\
 & MF-SF-rev & 28.0 & 10.5 & $1.12$ & [0.90, 1.40] & $1.24$ & [0.99, 1.56] & $1.24$ & [0.99, 1.56] \\
 & smoothed & 22.2 & 8.3 & $22.51^{\dagger}$ & [19.87, 25.50] & $24.93^{\dagger}$ & [21.87, 28.42] & $24.93^{\dagger}$ & [21.87, 28.42] \\
 & str.-through (E3) & 21.8 & 8.1 & $19.18^{\dagger}$ & [16.91, 21.74] & $21.24^{\dagger}$ & [18.63, 24.22] & $21.24^{\dagger}$ & [18.63, 24.22] \\
 & central differences & 53 & 20 & 1 & & & & & \\
\midrule
22 & MF-PH-rev & 35.5 & 13.3 & $0.51$ & [0.38, 0.69] & $0.23$ & [0.17, 0.30] & $0.55$ & [0.40, 0.74] \\
 & MF-SF-rev & 28.0 & 10.5 & $0.66$ & [0.54, 0.81] & $0.29$ & [0.25, 0.35] & $0.70$ & [0.57, 0.85] \\
 & smoothed & 22.2 & 8.3 & $15.31^{\dagger}$ & [13.87, 16.89] & $6.81^{\dagger}$ & [6.58, 7.05] & $16.22^{\dagger}$ & [15.10, 17.43] \\
 & str.-through (E3) & 21.7 & 8.2 & $12.94^{\dagger}$ & [11.71, 14.29] & $5.76^{\dagger}$ & [5.57, 5.95] & $13.71^{\dagger}$ & [12.77, 14.72] \\
 & central differences & 117 & 44 & 1 & & & & & \\
\midrule
64 & MF-PH-rev & 35.6 & 13.2 & $0.27$ & [0.20, 0.38] & $0.24$ & [0.17, 0.34] & $0.38$ & [0.27, 0.53] \\
 & MF-SF-rev & 28.0 & 10.4 & $0.35$ & [0.28, 0.44] & $0.31$ & [0.25, 0.38] & $0.48$ & [0.38, 0.61] \\
 & smoothed & 22.2 & 8.3 & $13.64^{\dagger}$ & [12.55, 14.83] & $11.94^{\dagger}$ & [11.31, 12.61] & $18.74^{\dagger}$ & [17.07, 20.56] \\
 & str.-through (E3) & 21.8 & 8.1 & $11.52^{\dagger}$ & [10.59, 12.54] & $10.09^{\dagger}$ & [9.54, 10.66] & $15.83^{\dagger}$ & [14.41, 17.38] \\
 & central differences & 345 & 128 & 1 & & & & & \\
\bottomrule
\end{tabular}}
\end{table}

\paragraph{The fall with the number of parameters} From $d = 10$ to
64 the error with $h = 0.1$ falls by a factor 3.14 [2.63,
3.75] for MF-PH-rev and 3.21 [2.78, 3.70]
for MF-SF-rev, with intervals from a jackknife that leaves the same seed out at both $d$; a fall as
$d^{-1/2}$ would be 2.53. With this step no interval between two of the three $d$ lies below $d^{-1/2}$, but
a faster fall is not shown: with the bias as measured the intervals from 10 to 64 are
[2.46, 3.35] and [2.17,
3.53], and from 22 to 64 they contain $d^{-1/2}$ either way. Against
$h = 0.2$ on every parameter, the column of Table~5, the fall from 22 to 64 is slower
than that: 1.45 (95\% interval 1.26--1.66)
for MF-PH-rev, where the inverse square root gives 1.71. Of the fall, the seconds
give a factor 2.54: the estimators' cost is flat and that of the differences grows as
$d$. Nearly all the rest, 1.21 for MF-PH-rev and 1.26 for MF-SF-rev,
comes from the charges, since on the shape parameters the runs and gradients are the same at every $d$:
summed over the slices, the estimator's variance falls as they narrow (Section~5.6),
while that of the differences rises to 1.71 of its value at $d = 10$. This part of the fall belongs to the way the parameters were added, by cutting one
into pieces, more than to their number; it is there from 10 to 22 already (1.12 and
1.15), where every slice is wider than a cell.

\paragraph{The total luminosity} With the differences' truncation at 0.1, estimated from the draws at 0.2
on every parameter, counted on both sides, MF-PH-rev's error at equal time on the total luminosity is
0.90 [0.76, 1.06] and 0.90
[0.71, 1.13] at $d = 22$ and 64, on a par as at 10
(Section~\ref{app:total}).

\section{Checks of the dynamic part of the coupling term}\label{app:dynamic}

This section gives the four checks of the dynamic part named in Section~5.8, with further draws for the fourth; the dynamic part per design (Table~\ref{tab:fields}); and the side of an inverted emission.

\begin{figure}[htbp]
\centering
\includegraphics[width=\textwidth]{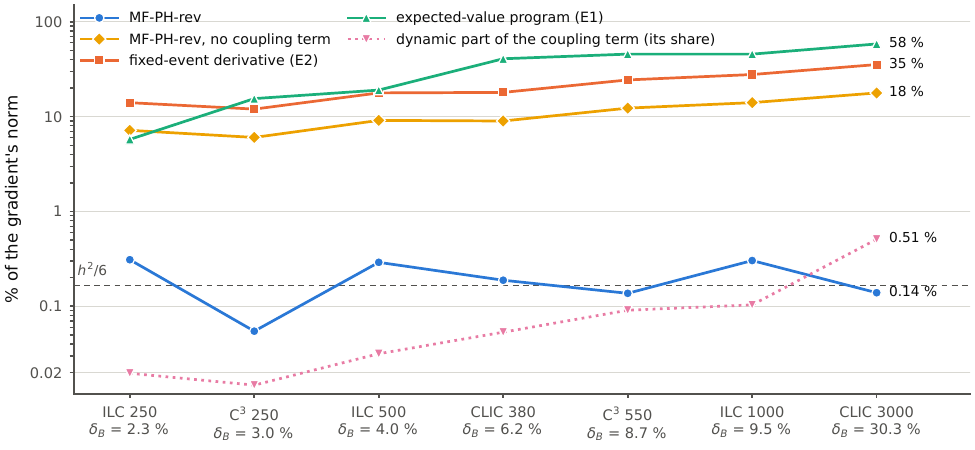}
\caption{The peak luminosity's gradient at the seven designs, ordered by the energy lost to
beamstrahlung ($\dB$). Solid lines: the largest component of each estimator's difference to the
reference, in \% of the gradient's norm (Table~3). Dotted: the
share of the gradient carried by the dynamic part of the coupling term, the part that passes through
the fields, measured between the estimator and its readout-only ablation. Dashed: the truncation error
of the reference, relative to a component proportional to $e^\theta$.}
\label{fig:designs}
\end{figure}

Figure~\ref{fig:designs} shows the accuracy of Table~3 beside the dynamic part's share of
the gradient at each design.

\paragraph{Against exact re-simulation} In a small system (\Ccube\ 550, 480 macro-particles per bunch, on
a mesh of $4 \times 8 \times 12$ cells, 8 steps of 8 sub-steps, without the hourglass effect or an energy
spread, and with the emission probability capped at 0.5, so that it reaches 0.33 where the gradient runs
have 0.014--0.033),
for the derivative of the total luminosity with respect to one bunch's population, we inverted the event of
every particle in every sub-step in turn, held the other particles' events, re-ran the fully coupled
collision, and subtracted
the same inversion in frozen fields. The sum of these differences, weighted as the estimator weights
them, is the exact dynamic part but for the change of the
others' emission probabilities. Of that change we left the part that enters through the own-event terms
out of the estimator's number as well; a part of the same size, at most 0.0003\% of the derivative, stays
in it. The estimator's number is 0.98 of the exact part on a seed where the part is 0.11\% of the derivative, and within 0.001\% of the derivative on a seed
where it is fifty times smaller. The events' direct effect, the own-event term and the readout part together,
is reproduced to six digits.

\paragraph{A control that must give zero} If the kick is computed with each particle's energy before
any emission, an emission changes no trajectory, and the dynamic part must vanish. It does, to below
$10^{-15}$ of the gradient's norm. The term therefore enters only through the rigidity of the radiating
particle.

\paragraph{Plausibility} The same switch on plain runs measures everything that the energy loss
does to the luminosity through the trajectories, the radiating particle's own path and the fields on
all others together (Table~\ref{tab:fields}): $+0.41\%$ of $\Ltot$ at \Ccube\ 250, $+1.3\%$ at \Ccube\
550, $+6.2\%$ at CLIC 3000 with its sub-cycled push ($+5.1\%$ with one kick and one drift per step; the
total luminosity is not settled in the push, Section~\ref{app:push}), and between $+0.02\%$ and
$-1.1\%$ of $\Lpk$. A small change of a value does
not bound its derivative, but a dynamic part of a fraction of a per cent is what an effect of this size
would suggest.

\begin{table}[htbp]
\centering
\caption{What an emission does through the trajectories. Left: the change of the two luminosities when
the kick uses each particle's current energy instead of its energy before any emission (plain runs,
four seeds, the random start at every design, and one kick and one drift per step except at CLIC 3000,
whose push is sub-cycled); this is everything the energy loss does to the luminosity through the
particles' motion. Right: the largest component of the dynamic part of the coupling term, as a share of
each gradient's norm, with its standard error.}
\label{tab:fields}
\small
\begin{tabular}{lrr@{\hspace{1.5em}}rr}
\toprule
 & \multicolumn{2}{c}{change of the value [\%]} & \multicolumn{2}{c}{dynamic part of the gradient [\%]} \\
 & $\Ltot$ & $\Lpk$ & $\nabla\Lpk$ & $\nabla\Ltot$ \\
\midrule
ILC 250     & $+0.33$ & $-0.01$ & $0.020 \pm 0.003$ & $0.017 \pm 0.002$ \\
\Ccube\ 250 & $+0.41$ & $+0.02$ & $0.015 \pm 0.001$ & $0.008 \pm 0.000$ \\
ILC 500     & $+0.52$ & $-0.04$ & $0.032 \pm 0.001$ & $0.010 \pm 0.001$ \\
CLIC 380    & $+0.92$ & $-0.07$ & $0.053 \pm 0.002$ & $0.010 \pm 0.001$ \\
\Ccube\ 550 & $+1.34$ & $-0.15$ & $0.091 \pm 0.002$ & $0.031 \pm 0.002$ \\
ILC 1000    & $+1.27$ & $-0.13$ & $0.104 \pm 0.003$ & $0.021 \pm 0.002$ \\
CLIC 3000   & $+6.22$ & $-1.07$ & $0.509 \pm 0.004$ & $0.156 \pm 0.002$ \\
\bottomrule
\end{tabular}
\end{table}

\paragraph{Against the reference} Where the term is largest, at CLIC 3000, on the 80 seeds of Table~3 (quiet start, sub-cycled push), the term is a vector of 0.947\% of the gradient's norm, known to 0.01\% because the estimator and its readout-only ablation share everything else, and along its direction the estimator differs from the central differences by $0.21 \pm 0.11\%$ and the ablation by $-0.73 \pm 0.10\%$, where $-0.947\%$ is expected if the term is right. The reference sees the term, 7.1 standard errors from the ablation, and stands 2.0 standard errors from the estimator.

\paragraph{Further draws against the reference} Two other draws of 80 seeds at CLIC 3000, both with one kick and one drift per step, give the scale of
those 2.0 standard errors. From a random start the estimator reads $-0.11 \pm 0.15\%$ and the ablation
$-0.98 \pm 0.15\%$, 6.7 standard errors from the reference. From the quiet start they read
$0.45 \pm 0.23\%$ and $-0.43 \pm 0.23\%$ along a term of 0.876\%, with the reference between the two:
five of those seeds carry a tail of that push (Section~\ref{app:push}), and there the test does not
separate the estimator from the ablation. The step sweep does not resolve the reference's own truncation
along the term ($+0.17 \pm 0.29\%$, ten seeds of a random start).

\paragraph{The side of an inverted emission} All collider gradients were drawn with the
unit-weight rule of Section~4.4. A further run at CLIC 3000, at the size of the gradient runs and with their quiet start and sub-cycled
push, on 12 seeds, compares the unit-weight rule with the two-sided rule on the same
seeds. The largest component of their difference is
$0.013 \pm 0.011\%$ of the gradient's norm on the total luminosity and
$0.086 \pm 0.086\%$ on the peak; nothing is resolved, and at two standard errors
no component moves by more than 0.04\% and 0.26\% of the norm. That
bounds the rule's effect on the collider's gradients. It does not show that the rule has no effect
here. On the epidemic near the threshold the two rules differ by 2.4\% and
11.8\% of the length of the coupling term on two observables
(Section~6.5). The dynamic part in this run is a vector of length
0.26\% of the norm on the total luminosity and 0.97\% on the peak (compare
its largest components in Table~\ref{tab:fields}), and the same fractions of it would be
0.006--0.030\% and 0.023--0.114\% of the norm:
below the bounds above, and not excluded by them.

\section{The push at strong beamstrahlung}\label{app:push}

A particle that has radiated most of its energy is bent
by the opposing bunch in inverse proportion to its energy. For a particle that the opposing bunch
attracts, one kick and one drift act on a small change of its path as a linear map with trace $2 - a$,
where $a$ is the length of the step times the derivative of the step's kick with respect to the
transverse position: the map rotates the change for $a < 4$ and multiplies it at every step beyond. The
simulator bounds that derivative over the transverse mesh of each longitudinal cell and interpolates
the bound between the cells as it does the field; with it, $a$ is the particle's \emph{stability
number}. At CLIC 3000 some particles pass the bound of four. Their paths stay bounded, since the field falls off outside
the core, but the derivative of a path grows over the crossing by a factor of up to $5 \cdot 10^8$; in
a crossing about 500 particles meet, at some step, a derivative beyond four at their own position, and about 320 are amplified beyond
$10^4$. A few of them outweigh the rest of the bunch in every gradient that differentiates sampled
paths, while finite differences, which compare two runs, see a particle only through its own share of
the luminosity. Drawn with one kick and one drift per step, the gradient of the total luminosity at
CLIC 3000 is heavy-tailed. At the six other designs the per-seed difference between MF-PH-rev and the
reference has a standard deviation over the seeds of 0.05--0.23\% of the gradient's norm, and the
largest single difference among all seeds and components is 0.4\%. At CLIC 3000 the standard deviation
is 5.0\% and the largest single difference 34\%; the fixed-event derivative alone shows the same (4.6\%
and 32\%), while the central differences themselves vary by 0.1\% from seed to seed. The mean is still
right: with 80 seeds MF-PH-rev agrees with the reference to 0.48\%. But at equal time its error is 27.3
times that of the central differences. The peak luminosity counts few of those particles, and its
gradient is affected less: the standard deviation of the differences is 1.3\% and the largest single
one 7.8\%.

The CLIC 3000 runs behind Tables~3 and~4, Tables~\ref{tab:total}
and~\ref{tab:fields} and behind
the check against the reference in Section~\ref{app:dynamic} therefore push a particle with $a > 4\epsilon$ through the step
in $m = \sqrt{a/\epsilon - 3}$ sub-steps, whose own stability number is $a/m^2$. The tolerance $\epsilon$ falls from one, for a particle near the nominal energy and within
the bound, to 0.25 for a particle below half of the nominal energy or at four times the bound and beyond
($a \ge 16$), so that the
bunch itself keeps one kick and one drift (1.5\% more sub-steps in all, and at most
19 for one particle in a step of the plain runs). A sub-cycled particle is deposited
for the next step after half a step more in the same frozen field, with the share $\min(m - 1, 1)$ of that
half step's kicks, so that the deposit lies on its own path. The length of a particle's sub-steps is a
differentiable function of its stability number and is differentiated with the rest of the run, and a
further sub-step enters with length zero, so that the run has no jump where the number of sub-steps
changes, except one below $2 \cdot 10^{-7}$ of the luminosity, where a particle that was sub-cycled in the
step before has a single sub-step again. Then the standard deviation is 0.13\% and the largest
single difference 0.48\% on the total luminosity, and 0.67\% and 2.1\% on the peak; at equal time
MF-PH-rev's error is 1.9 times that of the central differences on the total luminosity, the least of
the seven designs, and 0.55 of it on the peak. The push moves the values as well: the total luminosity
rises by 1.0\% and the peak luminosity falls by 0.05\%, and the reference's gradient of the total
luminosity moves by up to 2.0\% of its norm, that of the peak by 0.08\%. Neither the total luminosity
nor its gradient is settled even then: halving the push's tolerance twice adds another 0.4\% to the
value, against 0.03\% for the peak, and halving it once moves the reference's gradient by another 0.3\%
of its norm, against 0.02\% for the peak's. With one kick and one drift per step and the quiet start,
five of the 80 seeds also carry a tail of their own on the peak: the length of MF-PH-rev's difference from the
reference is 6.5--10.6\% of the norm on them, against 1.0--1.8\% on five others, and with the push sub-cycled the
five differ by 0.9--2.1\%. They have no more particles beyond the step's stability than the other
seeds, only a larger single amplification. A random start's draw of 80 seeds has none (its largest difference from the reference is 5.35\%), but five in 80 against none is not decisive.

\section{Beyond the published collider designs}\label{app:beyond}

These are exploratory runs, with the estimator, its two ablations and the fixed-event derivative, at
the size of the gradient runs unless stated, from a random start. With one kick and one drift per step, pathwise gradients, ours included, stop being usable where the step is too coarse for the particles, while finite differences with a
finite step stay meaningful; with the sub-steps of Section~\ref{app:push} the estimator is usable again, and where the bunch itself is beyond the stability of the step, more longitudinal cells are needed. The two beams are identical, so the
part of a gradient that is antisymmetric between them is noise. In the experiments of
Section~5 its size relative to the symmetric part is 0.1--0.8\% in the median seed and
at most 2.5\% in any seed.

\paragraph{Raised populations} With one kick and one drift per step, on one or two seeds: at \Ccube\
550 with 1.5 times the bunch population the energy loss is 16\% and the dynamic part of the coupling
term 0.40--0.43\% of the gradient of $\Lpk$ (two seeds); with twice the population, 24\% and 0.9\%. With
three times the population (energy loss 39\%) the antisymmetric part of the total luminosity's gradient
is 1.5 times the symmetric part, and that of the peak luminosity's 16\% of it. At CLIC 3000 with 1.4
times the population (40\%) one of two seeds is already unstable, and with twice the population (51\%)
the antisymmetric part is three times the symmetric part for both observables and the gradient's norm
is 80 times the luminosity; on two seeds the largest component of every
automatic-differentiation gradient's difference from the central differences is 14 to
15 times the reference's norm on the total luminosity and 31 to
76\% of it on the peak. With the push sub-cycled for the particles beyond
the stability of the step, the same case on 25 seeds, with $h = 0.05$ from its own sweep on three seeds: MF-PH-rev's largest difference to the reference
is $+0.45 \pm 0.32\%$ of the norm on the total luminosity and $-0.77 \pm 0.43\%$ on the peak. The
dynamic part of the coupling term is 2.7\% of the gradient of $\Lpk$ and 1.6\% of that of $\Ltot$; on
ten seeds, along it the estimator differs from the reference by $+0.50 \pm 0.90\%$ and the readout-only
ablation by $-4.31 \pm 0.83\%$, where $-4.81\%$ is expected, and the ablation's largest difference,
$+2.77 \pm 0.56\%$, is beyond the margin. At equal time MF-PH-rev's error is 0.53 of the central differences' on the peak and 2.6 on the total. At \Ccube\ 550 with three times the population the bunch
itself, not only its low-energy tail, is beyond the stability of the step on this mesh, which a finer
push does not mend; on four times as many longitudinal cells the paths' derivatives stay bounded.

\paragraph{The mesh} At CLIC 3000 the dynamic part of the gradient of $\Lpk$ is 0.13\% with
$2 \cdot 10^4$ macro-particles on $16 \times 16 \times 32$ cells, 0.48\% at the size of the gradient
runs, and 0.61\% with $3 \cdot 10^5$ on $64 \times 64 \times 128$ (one seed each; the 0.51\% of
Section~5.8 is the mean over the seeds), which is not yet converged. At \Ccube\ 250 the
coupling term is 6.31\% of the gradient's norm on the finer mesh against 6.00\% on the mesh of the
gradient runs.

\paragraph{A wakefield collider} For a 10\,TeV wakefield collider with flat beams we took the
parameters of \citet{he2025analytical}: $5 \cdot 10^9$ particles per bunch, $\sigma_z = 5\,\mu$m,
$\beta^* = 5$ and $0.1$\,mm, normalized emittances of 660 and 20\,nm. On the coarse mesh of the previous
paragraph the simulation gives an energy loss of 31\%, as much as at CLIC 3000, with a disruption of
only $D_y = 1.7$; the dynamic part of the coupling term is 0.05\% of the gradient of $\Lpk$, against
0.13\% for CLIC 3000 on the same mesh. The average $\Ups$ of that design is several hundred; the
emission probability per sub-step reached 0.12 there, so the sub-stepping is coarser than in the other
runs. At the size of the gradient runs, with the push sub-cycled to a tolerance of 0.05, on 40 seeds and
with $h = 0.1$ set without a sweep: the energy loss is 33\%
and the dynamic part $0.457 \pm 0.010\%$ of the gradient of $\Lpk$, a vector of 0.84\%; along it the
estimator differs from the reference by $+0.02 \pm 0.12\%$ and the readout-only ablation by
$-0.82 \pm 0.12\%$, where $-0.84\%$ is expected. MF-PH-rev's error at equal time is 0.55 of the central differences' on the peak and 3.2 on the total. With a fifth of CLIC 3000's disruption, it is the energy loss
that the two designs share.

\section{The ascent and the descent}\label{app:ascent}

At iteration $t$ each estimator's gradient $g$ is taken at its current design on the iteration's seed.
Components of free parameters that sit at a bound of the box and point outward are set to zero; with
$a$ the number of remaining non-zero components, the design moves by $\eta\,\sqrt{a}\,g/\|g\|$ and is
clipped to the box, so that a typical free parameter moves by $\eta$ per iteration. There are 14
iterations.

\paragraph{The collider} Here $\eta = 0.05$. The finite-difference gradient is taken over the four
free parameters only, with $h = 0.1$. Every design is valued by plain runs with a hard energy
threshold on four seeds that are the same for all designs and distinct from the gradient seeds; gains
are paired over those seeds. The landscape of Figure~3(a) uses two of them on a
$7 \times 7$ grid with both beams moved together; with stronger focusing but a longer bunch the peak
luminosity there is 6\% above the published point. In three more climbs on other gradient seeds
MF-PH-rev reaches the same corner each time, and over the four climbs the fixed-event derivative and the
expected-value program end 9.5--11.1\% and 7.8--8.9\% below it.

\paragraph{The epidemic} The objective is an observable $F$, the attack rate or the overflow, plus a price of the intervention, $F + c\,\overline{u^2}$, descended in the nine segment offsets, each within $\pm 0.15$, with $\log\gamma$
held and $c$ set so that the descent has to redistribute the intervention in time rather than change its
amount. Here $\eta = 0.02$ and the design moves against the gradient. The
finite-difference gradient is taken over the nine free parameters with the steps of the main setting.
The price $c$ of the intervention is measured before the descent, by central differences of plain
runs along the same shift of every segment, as $c = -(\partial F/\partial u)/(2u_{\mathrm{base}})$ for the
objective's observable $F$. Every design is valued by plain runs on 16 batches of 100
populations that are the same for all designs and distinct from the gradient batches; gains are paired
over them.

\begin{figure}[htbp]
\centering
\includegraphics[width=0.62\textwidth]{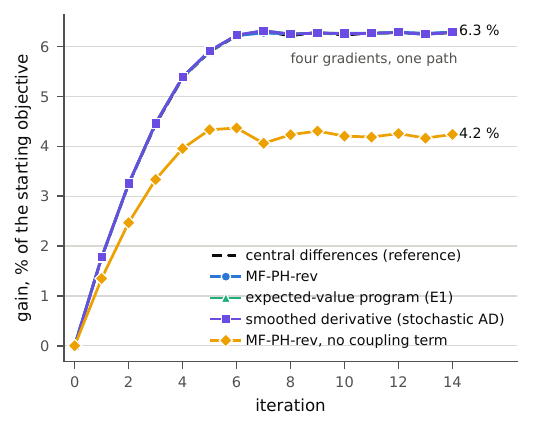}
\caption{Descent of the attack rate plus the price of the intervention at the main setting
($\Rz = 2.5$, $10^4$ agents) in the nine segments of the contact reduction: the gain over the starting
design, valued by plain runs on shared populations, along the path of each gradient. MF-PH-rev, the
central differences, the smoothed derivative and the expected-value program coincide: their final gains
are within 0.02\% of the starting objective of one another.}
\label{fig:sir-descent}
\end{figure}

\paragraph{The descents on the epidemic} On the attack rate, after 14 iterations the result is the same for every gradient
but the one without the coupling term, and we have no design on this model that the estimator reaches
and a simpler program misses. With this price the constant reduction $u_{\mathrm{base}}$ is stationary among
constant reductions, so that a descent gains nothing to first order by changing the amount of the
intervention. On the attack rate, MF-PH-rev, the central differences, the smoothed derivative and the expected-value
program lower the objective by 6.29\%, 6.27\%,
6.29\% and 6.29\% of its starting value (each
$\pm 0.03\%$; Figure~\ref{fig:sir-descent}): they strengthen the reduction in the second
to fourth segments, to its bound or close to it, relax it in the first segment and in the last four, and follow
one path. The estimator without the coupling term ends at 4.24\%. On the overflow plus
its price the expected-value program's final objective is
$2.77 \pm 0.43\%$ \emph{below} MF-PH-rev's, the central
differences' $0.59 \pm 0.35\%$ above it, the smoothed
derivative's $1.64 \pm 0.22\%$ above and that of the
estimator without the coupling term $3.84 \pm 1.29\%$
above (gains of 33.7--37.9\% of the starting objective). The descents on the overflow have not settled: the last step still changes the objective by up to
14.8\% of its starting value, more than the differences between the final designs, so
the order among them may be that of their last steps. A gradient that is far off in its components can still
descend.

\section{Further results on the epidemic}\label{app:sir}

\begin{figure}[htbp]
\centering
\includegraphics[width=\textwidth]{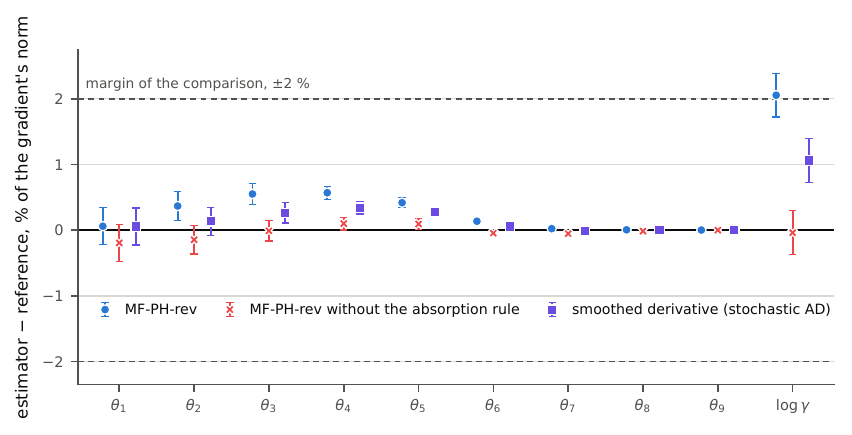}
\caption{Near the threshold ($\Rz = 1.1$, $10^4$ agents): MF-PH-rev with and without the absorption
rule and the smoothed derivative, each less the reference, on the nine segments of the contact
reduction and on $\log\gamma$, in \% of the reference gradient's norm, with standard errors (three of
the columns of Table~8). The estimator with the absorption rule is biased on
$\log\gamma$; without the rule it is not, at this setting.}
\label{fig:sir-near}
\end{figure}

\begin{figure}[htbp]
\centering
\includegraphics[width=0.62\textwidth]{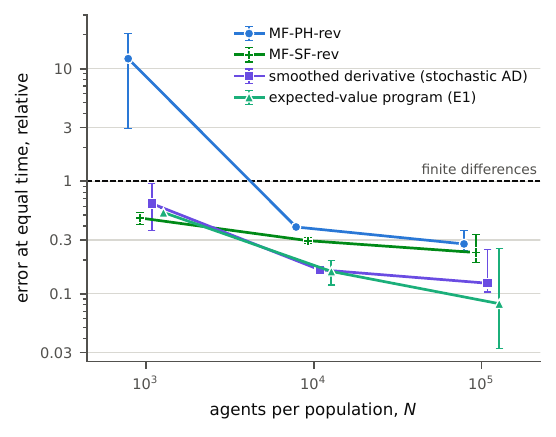}
\caption{The error that each estimator reaches in the time of one finite-difference gradient, relative
to that of the central differences~\textup{(11)}, for the attack rate at $\Rz = 2.5$ and three
population sizes, with 95\% intervals. The points of a size are spread horizontally to keep the
intervals apart. At $10^3$ agents MF-SF-rev and the expected-value program are biased
(Table~7), which their error at equal time includes. Straight-through, which diverges
at $10^3$ agents, is not shown.}
\label{fig:sir-size}
\end{figure}

\paragraph{Near the threshold and by population size} Figure~\ref{fig:sir-near} shows three columns of
Table~8, and Figure~\ref{fig:sir-size} the errors at equal time on the attack rate at
the three population sizes (Sections~6.4 and~6.6).

\paragraph{The overflow} Table~\ref{tab:sir-overflow} gives the gradient of the overflow as
Table~7 gives that of the attack rate (Section~6.3).

\begin{table}[htbp]
\centering
\caption{Gradient of the overflow $(A - \kappa)_+$, as Table~7.}
\label{tab:sir-overflow}
\small
\setlength{\tabcolsep}{4pt}
\fitwidth{%
\begin{tabular}{llrrrrrr}
\toprule
$\Rz$ & $N$ & MF-PH-rev & MF-SF-rev & smoothed & exp.\ value (E1) & str.-through (E3) & no coupling \\
\midrule
$2.5$ & $10^4$ & $0.56 \pm 0.51$ & $2.01 \pm 0.65^{\dagger}$ & $0.71 \pm 0.65$ & $64.7 \pm 1.2^{\dagger}$ & $2.31 \pm 0.64^{\dagger}$ & $84.6 \pm 1.2^{\dagger}$ \\
$1.5$ & $10^4$ & $1.14 \pm 0.98^{\ddagger}$ & $6.50 \pm 0.99^{\dagger}$ & $0.65 \pm 0.98^{\ddagger}$ & $70.6 \pm 1.3^{\dagger}$ & $3.46 \pm 0.98^{\dagger}$ & $84.5 \pm 1.3^{\dagger}$ \\
$1.1$ & $10^4$ & $0.49 \pm 0.67^{\ddagger}$ & $12.4 \pm 1.5^{\dagger}$ & $0.44 \pm 0.88^{\ddagger}$ & $77.4 \pm 1.8^{\dagger}$ & $7.82 \pm 1.49^{\dagger}$ & $83.6 \pm 1.8^{\dagger}$ \\
$2.5$, equal & $10^4$ & $0.76 \pm 0.56$ & $0.80 \pm 0.77^{\ddagger}$ & $1.20 \pm 0.80^{\ddagger}$ & $84.7 \pm 1.4^{\dagger}$ & $4.11 \pm 0.80^{\dagger}$ & $84.7 \pm 1.4^{\dagger}$ \\
$2.5$, $\mathrm{CV}^2 = 4$ & $10^4$ & $1.07 \pm 0.86^{\ddagger}$ & $3.96 \pm 0.87^{\dagger}$ & $1.39 \pm 0.86^{\ddagger}$ & $52.9 \pm 1.3^{\dagger}$ & $2.16 \pm 0.87^{\dagger}$ & $84.6 \pm 1.4^{\dagger}$ \\
$2.5$ & $10^5$ & $1.83 \pm 1.51^{\ddagger}$ & $2.01 \pm 1.52^{\ddagger}$ & $1.92 \pm 1.51^{\ddagger}$ & $65.0 \pm 4.7^{\dagger}$ & $2.45 \pm 1.51^{\ddagger}$ & $85.3 \pm 4.7^{\dagger}$ \\
$1.1$ & $10^5$ & $3.43 \pm 1.68^{\ddagger}$ & $6.67 \pm 2.25^{\ddagger}$ & $3.33 \pm 1.69^{\ddagger}$ & $79.4 \pm 3.9^{\dagger}$ & $2.86 \pm 0.98^{\ddagger}$ & $82.9 \pm 3.9^{\dagger}$ \\
$2.5$ & $10^3$ & $2.04 \pm 1.26^{\ddagger}$ & $5.50 \pm 0.94^{\dagger}$ & $2.05 \pm 0.94^{\ddagger}$ & $62.0 \pm 1.3^{\dagger}$ & $7.88 \pm 1.90^{\dagger}$ & $84.6 \pm 1.3^{\dagger}$ \\
\bottomrule
\end{tabular}}
\end{table}

\paragraph{The functional of the field} Table~\ref{tab:sir-phi} is the analogue of
Table~7 for $\Phi_2$.

\begin{table}[htbp]
\centering
\caption{Gradient of $\Phi_2 = \Delta t \sum_t (\Phi^t)^2$, as Table~7, except for the
last column: without the coupling term the gradient of $\Phi_2$ is identically zero, and the column
gives MF-PH-rev with the readout part of the coupling term alone.}
\label{tab:sir-phi}
\small
\setlength{\tabcolsep}{4pt}
\fitwidth{%
\begin{tabular}{llrrrrrr}
\toprule
$\Rz$ & $N$ & MF-PH-rev & MF-SF-rev & smoothed & exp.\ value (E1) & str.-through (E3) & readout only \\
\midrule
$2.5$ & $10^4$ & $0.13 \pm 0.06$ & $0.02 \pm 0.05$ & $0.15 \pm 0.06$ & $0.27 \pm 0.05$ & $0.20 \pm 0.06$ & $40.45 \pm 0.06^{\dagger}$ \\
$1.5$ & $10^4$ & $0.37 \pm 0.10$ & $0.43 \pm 0.10$ & $0.34 \pm 0.10$ & $0.54 \pm 0.11$ & $0.89 \pm 0.10$ & $56.21 \pm 0.10^{\dagger}$ \\
$1.1$ & $10^4$ & $0.46 \pm 0.27$ & $3.45 \pm 0.27^{\dagger}$ & $0.28 \pm 0.26$ & $2.59 \pm 0.29^{\dagger}$ & $3.14 \pm 0.26^{\dagger}$ & $56.81 \pm 0.27^{\dagger}$ \\
$2.5$, equal & $10^4$ & $0.04 \pm 0.02$ & $0.04 \pm 0.02$ & $0.04 \pm 0.02$ & $0.19 \pm 0.02$ & $0.04 \pm 0.03$ & $35.76 \pm 0.04^{\dagger}$ \\
$2.5$, $\mathrm{CV}^2 = 4$ & $10^4$ & $0.31 \pm 0.12$ & $0.39 \pm 0.12$ & $0.30 \pm 0.12$ & $0.48 \pm 0.13$ & $0.43 \pm 0.11$ & $40.33 \pm 0.12^{\dagger}$ \\
$2.5$ & $10^5$ & $0.25 \pm 0.07$ & $0.25 \pm 0.07$ & $0.25 \pm 0.07$ & $0.32 \pm 0.07$ & $0.26 \pm 0.07$ & $40.49 \pm 0.07^{\dagger}$ \\
$1.1$ & $10^5$ & $0.40 \pm 0.16$ & $0.27 \pm 0.14$ & $0.41 \pm 0.15$ & $0.66 \pm 0.19$ & $0.68 \pm 0.16$ & $57.06 \pm 0.18^{\dagger}$ \\
$2.5$ & $10^3$ & $0.64 \pm 0.35^{\ddagger}$ & $0.69 \pm 0.19$ & $0.26 \pm 0.28$ & $2.37 \pm 0.15^{\dagger}$ & $2.74 \pm 2.42^{\ddagger}$ & $40.81 \pm 0.19^{\dagger}$ \\
\bottomrule
\end{tabular}}
\end{table}

\paragraph{Cost at ten parameters} Table~\ref{tab:sir-cost} gives the cost of one gradient and the error at
equal time at the eight settings with ten parameters (Section~6.7).

\begin{table}[htbp]
\centering
\caption{Cost of one gradient of the attack rate with respect to ten parameters. Left: a plain run in
milliseconds, and each gradient in plain runs: the expected-value program, the smoothed derivative,
MF-SF-rev, MF-PH-rev with the two-sided rule (both passes), and central differences (the measured time
of their 20 simulations; near the threshold with the smaller step of $\Phi_2$, Section~\ref{app:reference}).
Right: the error at equal time~\textup{(11)} of the smoothed
derivative, MF-SF-rev and MF-PH-rev, relative to the central differences; $\dagger$: biased on the attack rate,
$\ddagger$: unresolved, unmarked: agrees (Table~7).}
\label{tab:sir-cost}
\small
\setlength{\tabcolsep}{4pt}
\fitwidth{%
\begin{tabular}{llrrrrrr@{\hspace{1.2em}}rrr}
\toprule
 & & plain & \multicolumn{5}{c}{gradient, in plain runs} & \multicolumn{3}{c}{error at equal time} \\
$\Rz$ & $N$ & run [ms] & E1 & smoothed & MF-SF-rev & MF-PH-rev & centr.\ diff. & smoothed & MF-SF-rev & MF-PH-rev \\
\midrule
$2.5$ & $10^4$ & 15.8 & 2.5 & 5.1 & 8.8 & 16.7 & 18.7 & $0.16$ & $0.30$ & $0.39$ \\
$1.5$ & $10^4$ & 25.3 & 2.6 & 5.3 & 9.3 & 17.4 & 19.2 & $0.16$ & $0.32$ & $0.39$ \\
$1.1$ & $10^4$ & 33.0 & 2.6 & 5.4 & 9.5 & 17.7 & 19.4 & $0.14$ & $0.30^{\dagger}$ & $0.27^{\dagger}$ \\
$2.5$, equal & $10^4$ & 13.9 & 2.5 & 5.0 & 8.6 & 16.4 & 18.4 & $0.16$ & $0.24$ & $0.41$ \\
$2.5$, $\mathrm{CV}^2 = 4$ & $10^4$ & 15.9 & 2.5 & 5.1 & 8.8 & 16.6 & 18.7 & $0.15$ & $0.35$ & $0.37$ \\
$2.5$ & $10^5$ & 110.8 & 1.6 & 2.9 & 5.7 & 9.5 & 19.9 & $0.12$ & $0.23$ & $0.28$ \\
$1.1$ & $10^5$ & 246.0 & 1.7 & 2.9 & 6.2 & 9.4 & 20.0 & $0.09$ & $0.21$ & $0.20$ \\
$2.5$ & $10^3$ & 4.4 & 2.3 & 4.6 & 8.0 & 15.0 & 16.7 & $0.63$ & $0.47^{\dagger}$ & $12.28^{\ddagger}$ \\
\bottomrule
\end{tabular}}
\end{table}

\paragraph{More parameters} Table~\ref{tab:sir-scan} gives the cost and the error at equal time of every estimator
with 10, 22 and 64 parameters at both population sizes (Section~6.8).

\begin{table}[htbp]
\centering
\caption{The epidemic at $\Rz = 2.5$ with 10, 22 and 64 parameters, at $10^4$ agents (the main
setting) and $10^5$ (Section~6.8): each
estimator's cost of one gradient of the attack rate in plain runs, and its error at equal
time~\textup{(11)} relative to the central differences on the three observables. $\dagger$: biased;
$\ddagger$: unresolved; unmarked: agrees.}
\label{tab:sir-scan}
\footnotesize
\setlength{\tabcolsep}{4pt}
\begin{tabular}{rrlrrrr}
\toprule
 & & & plain & \multicolumn{3}{c}{error at equal time} \\
\cmidrule(lr){5-7}
$N$ & $d$ & estimator & runs & attack rate & overflow & $\Phi_2$ \\
\midrule
$10^4$ & 10 & MF-PH-rev & 16.7 & $0.392$ & $0.557$ & $0.453$ \\
 &  & MF-SF-rev & 8.8 & $0.296$ & $0.418^{\dagger}$ & $0.357$ \\
 &  & smoothed & 5.1 & $0.164$ & $0.308$ & $0.217$ \\
 &  & str.-through (E3) & 3.0 & $0.175$ & $0.251^{\dagger}$ & $0.201$ \\
 &  & exp.\ value (E1) & 2.5 & $0.158$ & $2.11^{\dagger}$ & $0.192$ \\
 &  & central differences & 18.7 & 1 & 1 & 1 \\
$10^4$ & 22 & MF-PH-rev & 16.5 & $0.209$ & $0.363$ & $0.270$ \\
 &  & MF-SF-rev & 8.8 & $0.159$ & $0.277^{\dagger}$ & $0.208$ \\
 &  & smoothed & 5.0 & $0.0842$ & $0.201^{\ddagger}$ & $0.137$ \\
 &  & str.-through (E3) & 3.0 & $0.0845$ & $0.171^{\dagger}$ & $0.141$ \\
 &  & exp.\ value (E1) & 2.5 & $0.108$ & $2.03^{\dagger}$ & $0.140$ \\
 &  & central differences & 40.4 & 1 & 1 & 1 \\
$10^4$ & 64 & MF-PH-rev & 16.6 & $0.100$ & $0.203$ & $0.146$ \\
 &  & MF-SF-rev & 8.8 & $0.0926$ & $0.162^{\dagger}$ & $0.107$ \\
 &  & smoothed & 5.1 & $0.0426$ & $0.114^{\ddagger}$ & $0.0878$ \\
 &  & str.-through (E3) & 3.0 & $0.0393$ & $0.110^{\dagger}$ & $0.102$ \\
 &  & exp.\ value (E1) & 2.5 & $0.0843$ & $1.93^{\dagger}$ & $0.101$ \\
 &  & central differences & 118.5 & 1 & 1 & 1 \\
\midrule
$10^5$ & 10 & MF-PH-rev & 9.5 & $0.277$ & $0.448^{\ddagger}$ & $0.385$ \\
 &  & MF-SF-rev & 5.7 & $0.232$ & $0.349^{\ddagger}$ & $0.328$ \\
 &  & smoothed & 2.9 & $0.124$ & $0.247^{\ddagger}$ & $0.241$ \\
 &  & str.-through (E3) & 1.8 & $0.116$ & $0.194^{\ddagger}$ & $0.232$ \\
 &  & exp.\ value (E1) & 1.6 & $0.0816$ & $1.28^{\dagger}$ & $0.251$ \\
 &  & central differences & 19.9 & 1 & 1 & 1 \\
$10^5$ & 22 & MF-PH-rev & 9.4 & $0.164$ & $0.297^{\ddagger}$ & $0.284$ \\
 &  & MF-SF-rev & 5.6 & $0.149$ & $0.232^{\ddagger}$ & $0.254$ \\
 &  & smoothed & 2.9 & $0.0894$ & $0.164^{\ddagger}$ & $0.222$ \\
 &  & str.-through (E3) & 1.8 & $0.0767$ & $0.128^{\ddagger}$ & $0.217$ \\
 &  & exp.\ value (E1) & 1.6 & $0.0630$ & $1.26^{\dagger}$ & $0.256$ \\
 &  & central differences & 43.8 & 1 & 1 & 1 \\
$10^5$ & 64 & MF-PH-rev & 9.4 & $0.0822$ & $0.173^{\ddagger}$ & $0.226$ \\
 &  & MF-SF-rev & 5.6 & $0.101$ & $0.134^{\ddagger}$ & $0.215$ \\
 &  & smoothed & 2.9 & $0.0432$ & $0.0976^{\ddagger}$ & $0.202$ \\
 &  & str.-through (E3) & 1.8 & $0.0299$ & $0.0804^{\ddagger}$ & $0.207$ \\
 &  & exp.\ value (E1) & 1.6 & $0.0505$ & $1.24^{\dagger}$ & $0.256$ \\
 &  & central differences & 127.4 & 1 & 1 & 1 \\
\bottomrule
\end{tabular}
\end{table}

\paragraph{Two parameters and a second reference} For the three settings with one segment and
$\log\gamma$ over 250 steps there is a second reference: central differences with Richardson
extrapolation, drawn on other populations with a separate implementation of the model, written in
another array library with its own random numbers; the standard errors of this paragraph's differences
to it include its own. At
$\Rz = 2.5$ and $10^4$ agents the central differences of this paper stand
$0.20 \pm 0.07\%$ of the norm from that reference on the attack
rate, $0.18 \pm 0.27\%$ at $\Rz = 1.1$, and $0.76 \pm 0.28\%$ at $10^3$ agents: the two references agree. At
$\Rz = 2.5$ and $10^4$ agents MF-PH-rev agrees with the central differences
($0.08 \pm 0.07\%$) and with the second reference
($0.12 \pm 0.05\%$), and the coupling term has
66.9\% of the gradient's length. With two parameters a finite-difference gradient
costs 3.9 plain runs against 18.1 for MF-PH-rev. The
estimator's error at equal time is 1.14 times that of the central differences at
$\Rz = 2.5$ (95\% interval 1.02--1.28), where it has no
advantage, 0.80 at $\Rz = 1.1$
(0.70--0.90) against differences at the smaller step of $\Phi_2$
(about 1.2 at the attack rate's own step, Section~\ref{app:reference}), where it stands
$1.66 \pm 0.10\%$ from the second reference
(Section~6.4), and 19.7 at $10^3$ agents
(Section~6.6).

\paragraph{Devices} The gradients of this paper were drawn on a GPU. The same populations on a CPU
give the same gradients to rounding: over two batches of the main setting the largest difference of any
estimator on any observable is $2.3 \cdot 10^{-15}$ of the gradient's norm.

\clearpage   %
\section{List of symbols of Sections 5 and 6}\label{app:symbols}

Tables~\ref{tab:symbols-collider} to~\ref{tab:symbols-epidemic} list the symbols of Sections~5 and~6, the collider and the epidemic, each with the section, or in parentheses the equation, in which it is defined; Appendix~A of the article lists those of Sections~3 and~4. Sections~5 and~6 use the symbols of their fields, so that a letter listed in two of these tables, or here and in Appendix~A, can have a different meaning in each.

\begingroup\small
\begin{longtable}{@{}l p{0.58\textwidth} l@{}}
\caption{The symbols of Section~5.1: the collision and the simulator, those of Table~1 first, in its order. Units in brackets are those of Table~1.}\label{tab:symbols-collider}\\
\toprule
Symbol & Meaning & Defined in \\
\midrule
\endfirsthead
\multicolumn{3}{@{}l}{Table~\thetable\ (continued)} \\
\toprule
Symbol & Meaning & Defined in \\
\midrule
\endhead
\bottomrule
\endlastfoot
$E_0$ & nominal beam energy [GeV] & 5.1 \\
$N$ & bunch population, a design parameter [$10^9$] & 5.1 \\
$\sigma_z$ & bunch length [$\mu$m] & 5.1 \\
$\sigma_x,\ \sigma_y$ & rms sizes at the interaction point [nm] & 5.1 \\
$D_y,\ r_e$ & disruption parameter, and the classical electron radius in it & 5.1 \\
$\Upsilon,\ \alpha$ & beamstrahlung parameter, proportional to $\gamma$ times the local field in units of the critical field, and the fine-structure constant in its average, which Table~1 gives & 5.1 \\
$n_\gamma$ & photons that a particle emits in a crossing, on average & 5.1 \\
$\delta_B$ & fraction of its energy that a particle loses in a crossing, on average [\%] & 5.1 \\
$H_D$ & enhancement factor: the luminosity over its geometric value & 5.1 \\
$L,\ L_{0.01}$ & luminosity per crossing, and the peak luminosity: the part of $L$ from pairs with $s'/s > 0.99^2$; $L_{0.01}/L$ is the peak fraction & 5.1 \\
$s,\ s'$ & nominal and actual squared centre-of-mass energy of a pair & 5.1 \\
$E,\ e$ & energy of a particle, $E = \gamma m c^2$, with $\gamma$ its Lorentz factor, $m$ the electron mass and $c$ the speed of light; $e = E/E_0$ & 5.1 \\
$x$ & fraction of a particle's energy that a photon takes & 5.1 \\
$\Delta t,\ \dot N(\Upsilon, E)$ & duration of an emission sub-step, and the photon rate & 5.1 \\
$G,\ G^{-1}$ & cumulative distribution of the photon spectrum, and its inverse & \textup{(12)} \\
$\beta^*$ & focusing (the beta function at the interaction point), both planes together & 5.1 \\
$\varepsilon_x,\ \varepsilon_y$ & the two geometric emittances, the normalized ones divided by $\gamma$; $\sigma_u = \sqrt{\varepsilon_u \beta^*_u}$ for $u = x, y$, with $\beta^*_u$ the focusing of plane $u$ & 5.1 \\
\end{longtable}
\endgroup

\begingroup\small
\begin{longtable}{@{}l p{0.58\textwidth} l@{}}
\caption{The symbols of Sections~5.2 to~5.6: the estimator in the beam--beam code.}\label{tab:symbols-estimator}\\
\toprule
Symbol & Meaning & Defined in \\
\midrule
\endfirsthead
\multicolumn{3}{@{}l}{Table~\thetable\ (continued)} \\
\toprule
Symbol & Meaning & Defined in \\
\midrule
\endhead
\bottomrule
\endlastfoot
$\bar x(\Upsilon)$ & mean photon fraction & 5.2 \\
$a,\ \mathbf{r}$ & a bunch, 1 or 2, and a particle's position & \textup{(13)} \\
$\hat\rho_a(\mathbf{r})$ & augmented mesh density of bunch $a$ at $\mathbf{r}$, per unit area & \textup{(13)} \\
$\rho_{a,k},\ \bar e_k$ & density of bunch $a$ in energy bin $k$, and the bin's mean energy & \textup{(14)} \\
$\chi_i(k)$ & weight of bin $k$ for particle $i$: whether the pair is in the peak; for a particle that has radiated, the probability that its last photon leaves the pair in the peak (the conditioned tally) & \textup{(14)} \\
$x^*$ & photon fraction at which the pair leaves the peak & 5.2 \\
$e_i^{\mathrm{before}},\ \Upsilon_{\mathrm{last}}$ & the particle's energy before its last photon, and $\Upsilon$ at that photon & 5.2 \\
$K,\ \theta_k$ & number of slices of a bunch's charge, and the logarithmic charge of slice $k$; $d = 8 + 2K$ & 5.6 \\
\end{longtable}
\endgroup

\begingroup\small
\begin{longtable}{@{}l p{0.58\textwidth} l@{}}
\caption{The symbols of Section~6: the epidemic. Units in brackets are those of Table~6.}\label{tab:symbols-epidemic}\\
\toprule
Symbol & Meaning & Defined in \\
\midrule
\endfirsthead
\multicolumn{3}{@{}l}{Table~\thetable\ (continued)} \\
\toprule
Symbol & Meaning & Defined in \\
\midrule
\endhead
\bottomrule
\endlastfoot
$N$ & agents in a population & 6.1 \\
$\mathrm{S},\ \mathrm{I},\ \mathrm{R}$ & susceptible, infective, recovered & 6.1 \\
$a_i$ & contact activity of agent $i$, drawn once: lognormal with mean one & 6.1 \\
$\mathrm{CV}^2$ & squared coefficient of variation of the activities, 1 unless stated & 6.1 \\
$\Phi^t$ & field: the activity-weighted prevalence & \textup{(15)} \\
$h_j^t$ & health of agent $j$ at step $t$: S, I or R & \textup{(15)} \\
$\Delta t$ & length of a step, 0.2 & 6.1 \\
$p_i^t$ & probability that a susceptible agent is infected in a step & \textup{(16)} \\
$q,\ q_0$ & probability that an infective agent recovers in a step, and its value at $\gamma_0$ & \textup{(16)} \\
$u_t,\ u_{\mathrm{base}}$ & reduction of contacts at step $t$, and its base value 0.2 & \textup{(16)} \\
$\gamma,\ \gamma_0$ & recovery rate, and its base value 1 & \textup{(16)} \\
$\beta$ & transmission rate, fixed by $R_0$ & \textup{(16)} \\
$R_0$ & basic reproduction number & 6.1 \\
$\theta_k$ & offset of the contact reduction on the $k$-th of nine segments of the horizon, $u_t = u_{\mathrm{base}} + \theta_k$; the tenth parameter is the offset of $\log\gamma$ & 6.1 \\
$A$ & attack rate: the fraction of a population no longer susceptible at the end [\%] & 6.1 \\
$\kappa,\ (A - \kappa)_+$ & capacity [\%], and the overflow, the attack rate's excess over it & 6.1 \\
$\Phi_2$ & $\Delta t \sum_t (\Phi^t)^2$, a smooth functional of the field & 6.1 \\
$h_{\mathrm{ov}}$ & step of the overflow's reference, a Richardson combination of central differences at $h_{\mathrm{ov}}$ and $h_{\mathrm{ov}}/2$ & 6.2 \\
\end{longtable}
\endgroup

\clearpage   %
\bibliographystyle{elsarticle-num-names}
\bibliography{supplementary}